\documentclass[lettersize,journal]{IEEEtran}
\usepackage{amsmath,amsfonts}
\usepackage{algorithm}
\usepackage{algpseudocode}

\usepackage{subeqnarray}
\usepackage{array}
\usepackage[caption=false,font=normalsize,labelfont=sf,textfont=sf]{subfig}
\usepackage{tabularx}      
\usepackage{textcomp}
\usepackage{stfloats}
\usepackage{url}
\usepackage{verbatim}
\usepackage{graphicx}
\usepackage{cite}
\usepackage{bm}
\usepackage{dsfont}
\usepackage{pifont}
\usepackage{amssymb}
\usepackage{caption} 
\usepackage{comment} 
\usepackage{makecell}  
\usepackage{xcolor} 
\usepackage{colortbl} 
\usepackage{booktabs} 
\usepackage{cellspace}  
\usepackage{multirow}
\usepackage{diagbox}
\newtheorem{theorem}{Theorem}

\newtheorem{lemma}{Lemma}

\newcommand{\RNum}[1]{\uppercase\expandafter{\romannumeral #1\relax}}	

\begin{document}

\title{Tensor Decomposition in Wireless Communications: From Mathematical Foundations to Practical Implementation for 6G MIMO-OFDM Systems}

\author{Boyu Ning, Xiao-Feng Gong, Peilan Wang, Songjie Yang, Lipeng Zhu, Weidong Mei,\\ Ruoyu Zhang,~\IEEEmembership{Senior Member,~IEEE}, Jun Fang,~\IEEEmembership{Fellow,~IEEE},  Zhi Chen,~\IEEEmembership{Fellow,~IEEE}, \\
Emil Bj{\"o}rnson,~\IEEEmembership{Fellow,~IEEE}, Rui Zhang,~\IEEEmembership{Fellow,~IEEE}, and Lieven De Lathauwer,~\IEEEmembership{Fellow,~IEEE}

\thanks{Boyu Ning and Emil Bj{\"o}rnson are with the Department of Communication Systems, KTH Royal Institute of Technology, 100 44 Stockholm, Sweden (email: boydning@outlook.com; emilbjo@kth.se). }  

\thanks{Peilan Wang, Songjie Yang, Weidong Mei, Jun Fang, and Zhi Chen are with National Key Laboratory of Science and Technology on Communications, University of Electronic Science and Technology of China, Chengdu 611731, China (e-mails:  peilan\_wangle@uestc.edu.cn; yangsongjie@std.uestc.edu.cn; wmei@uestc.edu.cn; JunFang@uestc.edu.cn; chenzhi@uestc.edu.cn).}

\thanks{Xiao-Feng Gong is with the School of Information and Communication Engineering, Dalian University of Technology, Dalian 116024, China (e-mail: xfgong@dlut.edu.cn).}

\thanks{Ruoyu Zhang is with the Key Laboratory of Near-Range RF Sensing ICs and Microsystems (NJUST), Ministry of Education, School of Electronic and Optical Engineering, Nanjing University of Science and Technology, Nanjing 210094, China (e-mail: 
ryzhang19@njust.edu.cn).}

\thanks{Lipeng Zhu is with the State Key Laboratory of CNS/ATM and the School
of Interdisciplinary Science, Beijing Institute of Technology, Beijing 100081,
China (e-mail: zhulp@bit.edu.cn).}

\thanks{Rui Zhang is with the Department of Electrical and Computer Engineering, National University of Singapore, Singapore 117583 (e-mail: elezhang@nus.edu.sg).}
 
\thanks{Lieven De Lathauwer is with the Department of Electrical Engineering (ESAT), KU Leuven, 8500 Kortrijk, Belgium (e-mail:
lieven.delathauwer@kuleuven.be).}

}

\maketitle

\begin{abstract}
Tensor decomposition extends matrix factorization to multi-way arrays, enabling low-rank representations of high-dimensional data while preserving their inherent multilinear structure. Orthogonal frequency-division multiplexing (OFDM)-based waveforms remain a basis for ongoing 3rd Generation Partnership Project studies of sixth-generation (6G) radio systems. Combining OFDM with multiple-input multiple-output (MIMO) transmission provides a relevant framework for investigating 6G signal processing. In particular, larger antenna arrays, wider bandwidths, Doppler effects, and integrated sensing motivate tensor methods that exploit coupled spatial, frequency, and temporal structures. This paper provides comprehensive guidance on these methods, connecting mathematical foundations with practical implementation in MIMO-OFDM scenarios relevant to 6G. We begin with the fundamental definitions and operations of tensors. Five fundamental decomposition models are presented: canonical polyadic decomposition, Tucker decomposition, Paratuck decomposition, block term decomposition, and tensor train decomposition. For each model, we discuss its mathematical formulation, matrix/vectorized representations, uniqueness conditions, and theoretical properties. Building on this foundation, we demonstrate the practical implementation of tensor decompositions for addressing key challenges in MIMO-OFDM systems, including channel modeling, denoising, estimation, prediction, precoding compression, space-time-frequency blind estimation, and integrated sensing and communications. Finally, we review practical tensor decomposition algorithms and their structured variants. A representative numerical example illustrates how decomposition models and physical structure guide channel estimation and sensing. We also introduce software tools available in the MATLAB and Python ecosystems. This paper serves as a self-contained reference for researchers and practitioners seeking to understand and apply tensor decompositions in next-generation wireless communication systems.
\end{abstract}

\section{Introduction}

Multiple-input multiple-output (MIMO) technology has been studied for decades, with continuing development toward sixth-generation (6G) wireless systems. Early work by Jack Winters in the 1980s explored how a multi-antenna base station (BS) can support simultaneous data transmission from multiple users over the same time/frequency channel using beamforming \cite{Winters1987a}, while Foschini and others explored scenarios with multiple antennas at both the transmitter and receiver in the 1990s \cite{Foschini1996a}. Today, MIMO finds applications in digital television (TV), wireless local area networks (WLANs), metro networks, and mobile communications \cite{Heath2018mimo,rawat2021overview,5GATutorial}. Massive MIMO employs large antenna arrays at BSs to serve multiple users simultaneously over the same time--frequency resources through spatial multiplexing \cite{Marzetta2010TDD,lu2014overview,New5G,WangZheMag}. Its ability to improve spectral efficiency and network capacity has made it a key enabling technology for fifth-generation (5G) New Radio (NR) systems \cite{Emilmimo,rappaportmmWavebook,emilten}.

\subsection{From MIMO to 6G MIMO-OFDM Systems}
Parallel to the development of MIMO, orthogonal frequency-division multiplexing (OFDM) was introduced by Robert W. Chang in 1966 \cite{chang1966synthesis,weinstein2009history} to combat frequency-selective fading by dividing a wideband channel into parallel flat-fading subchannels. A key milestone occurred in 1971, when Weinstein and Ebert \cite{weinstein2003data} employed the discrete Fourier transform (DFT) for baseband modulation and demodulation, following Darlington's 1970 proposal of applying DFT to frequency-division multiplexing (FDM) systems \cite{darlington2003digital}. This digital implementation eliminated banks of subcarrier oscillators, paving the way for modern low-cost OFDM systems. The combination of MIMO and OFDM yields MIMO-OFDM \cite{li2002mimo}, a technology that overcomes frequency-selective fading and inter-symbol interference and provides both bandwidth efficiency and performance improvements \cite{hammed2021massive}. MIMO-OFDM has been widely adopted in Wi-Fi (802.11n/ac/ax) \cite{hanzo2010mimo}, fourth-generation (4G) long-term evolution (LTE) \cite{haustein2007mimo}, and 5G NR \cite{PMIning}. Looking ahead, next-generation MIMO-OFDM systems are expected to employ even larger-scale multi-antenna technologies, such as Gigantic MIMO in the upper mid-band \cite{GiganticMIMO} and ultra-massive MIMO in millimeter-wave (mmWave) and terahertz bands \cite{ningmimo}, in conjunction with advanced wireless techniques for extremely large-scale MIMO (XL-MIMO) \cite{WangzheSuv}.

OFDM-based waveforms remain a basis for ongoing 6G radio studies in the 3rd Generation Partnership Project (3GPP) \cite{baker2026road6g}, providing a practical motivation for studying MIMO-OFDM signal processing toward 6G. In this setting, larger antenna arrays, wider bandwidths, and Doppler effects give rise to coupled spatial, frequency, and temporal structures \cite{xu2026near}. In integrated sensing and communications (ISAC), the same observations also encode target parameters, linking channel acquisition with sensing \cite{ruoyu1,isac6,isac8}. Together with multi-user transmission and polarization diversity, these structures motivate tensor representations that preserve the couplings among signal dimensions \cite{PMIning}. Low-rank decompositions further exploit dominant propagation components and physical constraints such as Vandermonde structure \cite{sidiropoulos2017tensor,cichocki2015tensor}. This provides a common framework for channel estimation and prediction, precoding compression, and joint communication and sensing parameter extraction in 6G MIMO-OFDM systems.

\subsection{A Brief History of Tensor Decompositions}
The origins of tensor analysis can be traced back to 19th-century work on homogeneous polynomials by Gauss, Kronecker, Cayley, Weyl, and Hilbert. Research on decompositions for unsymmetrical tensors has been ongoing since the 1920s~\cite{hitchcock1928multiple}, and the benefits of using more than two matrices in factor analysis have been acknowledged across multiple disciplines since the 1940s~\cite{cattell1944parallel}. The Tucker decomposition (TKD) was first introduced in the 1960s~\cite{tucker1964extension}, while the canonical polyadic decomposition (CPD) was independently rediscovered under two different names: canonical decomposition (CANDECOMP) in psychometrics~\cite{carroll1970analysis} and parallel factor analysis (PARAFAC) in linguistics~\cite{harshman1970foundations}. During the 1980s and 1990s, combinations of TKD and CPD attracted substantial research interest, often referred to as the PARAFAC-TUCKER model~\cite{kroonenberg1983three}. A rapidly developing variant known as PARATUCK2~\cite{HARSHMAN199439} is referred to in this paper as the paratuck decomposition (PTD). Around the year 2000, De Lathauwer made a key observation that TKD represents a multilinear singular value decomposition (MLSVD)\cite{de2000multilinear}, which generalizes the matrix singular value decomposition (SVD), the workhorse of numerical linear algebra. This important insight spurred growing interest in tensor methods within applied mathematics and scientific computing\cite{beylkin2005algorithms}. Around the same time, a parallel line of work by Sidiropoulos, Bro, and Giannakis introduced tensor decompositions (particularly PARAFAC) in array signal processing\cite{sidiropoulos2002blind,sidiropoulos2002parallel}. In 2008, De Lathauwer further introduced the block term decomposition (BTD), which decomposes a tensor into several blocks, with both CPD and TKD emerging as special cases of this more general framework~\cite{LievenBTD}.  During the 2010s, Oseledets formalized the tensor train decomposition (TTD), which factorizes a higher-order tensor into a chain of low-rank core tensors, offering an efficient representation for high-dimensional data~\cite{oseledets2011tensor,hackbusch2012tensor}. This decomposition is equivalent to the matrix product states (MPS) from quantum physics \cite{verstraete2008matrix}. Now, research on tensor decompositions has increasingly focused on imposing structured constraints such as minimum norm, sparsity, orthogonality, Vandermonde structure, and others to enhance model identifiability, interpretability, and estimation performance under these decomposition frameworks\cite{tokcan2025tensor}.

\subsection{Recent Works and Scope of This Paper}
Tensor decomposition has been successfully adopted for signal processing in wireless communications \cite{de2007tensor}. In 2021, Chen et al. \cite{chen2021tensor} provided a detailed survey of CPD and TKD applications in wireless communications, covering blind symbol recovery, time-varying channel modeling, and parameter estimation for code-division multiple-access (CDMA), cooperative/relay systems, and mmWave communications. In recent years, research interest in this area has grown substantially, producing numerous works applying tensor decomposition to MIMO-OFDM systems across a diverse range of applications, including channel modeling\cite{JIRAFE}, channel denoising\cite{denoise1,denoise2,denoise3}, channel estimation\cite{zhouChannelEstimationMillimeterWave2016,zhouLowRankTensorDecompositionAided2017,zhang2022Tensor,cheng2025TensorBased}, channel prediction\cite{predict1,predict2,predict3}, precoding compression\cite{PMIning,ecpri}, and ISAC\cite{ruoyu1,isac6,isac8}.

These studies demonstrate the value of tensor decompositions for signal processing in large-scale MIMO-OFDM systems. A unified treatment linking their mathematical foundations, model selection, and computational methods to practical wireless tasks can help readers translate these advances into implementations. With this aim, this paper connects tensor theory with MIMO-OFDM applications relevant to 6G through three main topics:

\begin{enumerate}
    \item \emph{Tensor Fundamentals and Decomposition Models}: We introduce tensor notation and essential operations, including inner and outer products, mode-$n$ products, Kronecker and Khatri-Rao products, vectorization, matricization, and slicing. We then present CPD, TKD, PTD, BTD, and TTD through their mathematical formulations, matrix/vectorized representations, and theoretical properties. Particular attention is given to CPD uniqueness and ill-posedness, MLSVD approximation bounds and TKD transformation ambiguity, the structured core of PTD, BTD identifiability, and sequential TTD compression. Kruskal's condition is presented as a sufficient criterion for CPD uniqueness, while TKD retains invertible factor transformations. We also distinguish essential uniqueness from numerical stability. These properties provide a basis for choosing suitable models and interpreting their limitations.

    \item \emph{Tensor-Based Signal Processing for MIMO-OFDM}: We examine seven tasks: channel modeling, denoising, estimation, prediction, precoding compression, space-time-frequency blind estimation, and ISAC. A fifth-order CPD captures spatial and polarization structure, while TKD- and TTD-based denoising incorporate the minimum description length (MDL) criterion for rank selection. Channel estimation covers point-to-point, time-varying, near-field, and multi-user settings, highlighting CPD identifiability and the use of BTD for shared user pilots. Channel prediction combines rank-controlling CPD with auto-regressive (AR) modeling. For precoding compression, we interpret the 3GPP Type II codebook through TKD and review sparse TKD for evolved common public radio interface (eCPRI) fronthaul transmission. We also explain the fourth-order PTD representation of space-time-frequency blind estimation and the common CPD structure underlying communication and sensing parameter estimation. Throughout these applications, we explain how antenna geometry, multipath delays, temporal variation, and pilot reuse determine tensor dimensions, factor constraints, and the appropriate decomposition model.

    \item \emph{Algorithms, Numerical Results, and Software Tools}: We review alternating least squares (ALS) for CPD, PTD, and BTD, together with MLSVD and higher-order orthogonal iteration (HOOI) for TKD. Vandermonde-structured CPD exploits spatial smoothing and estimation of signal parameters via rotational invariance techniques (ESPRIT), while structured BTD combines Hankelization, algebraic CPD, and joint eigenvalue decomposition (EVD). For TTD, we present tensor train singular value decomposition (TT-SVD) with adaptive rank selection and briefly discuss density matrix renormalization group (DMRG) and alternating minimal energy (AMEn) methods. Algorithm descriptions include factor updates, initialization, and stopping criteria where applicable, with pseudocode to support implementation. A representative near-field multi-user example with hybrid combining links CPD, BTD, and Vandermonde structure to channel estimation and user localization. Numerical comparisons illustrate channel reconstruction accuracy with limited training and spatial observations. For learning purposes, we recommend implementing these algorithms from scratch in MATLAB or Python.
\end{enumerate}

The remainder of this paper is organized as follows. Section~\ref{fundamentals} introduces tensor fundamentals and decomposition models. Section~\ref{application} develops their applications to MIMO-OFDM signal processing. Section~\ref{Optimization} presents practical algorithms, numerical results for integrated channel estimation and sensing, and software tools. Section~\ref{conclusion} concludes the paper and discusses challenges in rank estimation, model mismatch, numerical conditioning, and computational efficiency.

\begingroup
\allowdisplaybreaks

\section{Tensor Decomposition Fundamentals for MIMO-OFDM Signal Processing}\label{fundamentals}

This section introduces the fundamental concepts and notations of tensor algebra, which form the basis for understanding various tensor decomposition models. We begin by defining the basic mathematical representation of tensors as multidimensional numerical arrays and establishing the core operations that extend linear algebra to higher-order structures. The subsequent sections will detail several prominent decomposition frameworks, including TKD, CPD, PTD, BTD, and TTD. Each model offers a distinct approach to representing high-dimensional data through factorized components, balancing expressiveness, uniqueness, and computational feasibility. 

\subsection{Basic Notations and Definitions}

\subsubsection{Tensor as a Multidimensional Array}
In numerical computations and signal processing, the term tensor has become synonymous with a multidimensional array.\footnote{This usage reflects a broader shift in the literature: the emphasis in the term ``higher-order tensor" has gradually moved from transformation rules (i.e., how an object changes under basis transformations in a covariant, contravariant, or mixed manner\cite{lim2021tensors}) to the connotation of higher order. Nowadays, the term tensor is widely used similarly to matrix, the difference being the order.}  The order of a tensor (also called number of modes or ways) is defined by the number of its indices. We denote an $N$-th order tensor by a calligraphic uppercase letter as
\begin{equation}
\mathcal{X} \in \mathbb{C}^{I_1 \times I_2 \times \cdots \times I_N},
\end{equation}
where $I_n$ ($n = 1,\dots,N$) represents the dimension of the $n$-th mode. An individual element is accessed via $N$ indices, i.e.,
\begin{equation}
x_{i_1, i_2, \ldots, i_N} = [\mathcal{X}]_{i_1, i_2, \ldots, i_N}.
\end{equation}

\subsubsection{Inner Product and Orthogonality}
The \textit{inner product} of two tensors $\mathcal{X}$ and $\mathcal{Y}$ of identical dimensions is defined as the sum of the element-wise product of their entries as
\begin{equation}
\langle \mathcal{X}, \mathcal{Y} \rangle = \sum_{i_1=1}^{I_1} \sum_{i_2=1}^{I_2} \cdots \sum_{i_N=1}^{I_N} x_{i_1, i_2, \ldots, i_N} \; \overline{y_{i_1, i_2, \ldots, i_N}},
\end{equation}
where the bar denotes complex conjugation. In the real-valued case, the conjugation is omitted. 

Two tensors are said to be \textit{orthogonal} if their inner product equals zero. This concept generalizes the notion of orthogonality for vectors and matrices.

\subsubsection{Outer Product and Rank-1 Tensors}
The \textit{outer product} of two tensors $\mathcal{X} \in \mathbb{C}^{I_1 \times \cdots \times I_N}$ and $\mathcal{Y} \in \mathbb{C}^{J_1 \times \cdots \times J_M}$ yields a tensor of order $N+M$. For real-valued tensors, the operation is defined elementwise as standard multiplication. \emph{For complex-valued tensors, the outer product in the tensor field typically employs standard multiplication without conjugation, distinguishing it from inner products that require conjugate transposition.} Formally,
\begin{equation}
\left[ \mathcal{X} \circ \mathcal{Y} \right]_{i_1,\ldots,i_N, j_1,\ldots,j_M} = x_{i_1,\ldots,i_N} \; y_{j_1,\ldots,j_M},
\end{equation}
where the multiplication on the right-hand side is the usual product of complex numbers (no conjugation applied).

A special and fundamental building block is the \textit{rank-1 tensor}. An $N$-th order tensor $\mathcal{X}$ is rank-1 if it can be expressed as the outer product of $N$ nonzero vectors, i.e.,
\begin{equation}
\mathcal{X} = \mathbf{u}^{(1)} \circ \mathbf{u}^{(2)} \circ \cdots \circ \mathbf{u}^{(N)},
\end{equation}
where $\mathbf{u}^{(n)} \in \mathbb{C}^{I_n}$ is the $n$-th factor vector and $\circ$ represents the vector outer product. Equivalently, in element-wise form, each entry $x_{i_1, i_2, \ldots, i_N}$ is the product of the corresponding elements from each factor vector as
\begin{equation}
x_{i_1,i_2,\ldots,i_N} = u^{(1)}_{i_1} \; u^{(2)}_{i_2} \; \cdots \; u^{(N)}_{i_N},
\end{equation}
with $u^{(n)}_{i_n}$ denoting the $i_n$-th element of the vector $\mathbf{u}^{(n)}$. For complex-valued factor vectors, these products are also standard complex multiplications without conjugation.

\subsubsection{Tensor Rank}
The \textit{rank} of a tensor $\mathcal{X}$, denoted by $R = \mathrm{rank}(\mathcal{X})$, is the smallest nonnegative integer such that $\mathcal{X}$ can be written as a sum of $R$ rank-1 tensors, i.e.,
\begin{equation}
\mathcal{X} = \sum_{r=1}^{R} \mathbf{u}_r^{(1)} \circ \mathbf{u}_r^{(2)} \circ \cdots \circ \mathbf{u}_r^{(N)}.
\end{equation}
The zero tensor has rank zero, with the empty sum interpreted as zero. Unlike the matrix rank, which can be determined efficiently, computing the tensor rank is NP-hard in general.\footnote{NP denotes the class of decision problems solvable in nondeterministic polynomial time.} The minimal decomposition into rank-1 terms is known as the CPD.

\subsubsection{Frobenius Norm}
The \textit{Frobenius norm} of a tensor $\mathcal{X}$ is the square root of the sum of the squared moduli of its elements as
\begin{equation}
\| \mathcal{X} \|_F = \sqrt{ \langle \mathcal{X}, \mathcal{X} \rangle } = \left( \sum_{i_1=1}^{I_1} \sum_{i_2=1}^{I_2} \cdots \sum_{i_N=1}^{I_N} |x_{i_1,i_2,\ldots,i_N}|^2 \right)^{1/2}.
\end{equation}
Its square is commonly used to represent tensor energy.

\subsubsection{Kronecker Product}
For two matrices $\mathbf{A} \in \mathbb{C}^{I_1 \times I_2}$ and $\mathbf{B} \in \mathbb{C}^{J_1 \times J_2}$, their \textit{Kronecker product} $\mathbf{A} \otimes \mathbf{B}$ yields a block matrix of size $(I_1 J_1) \times (I_2 J_2)$, defined as
\begin{equation}
\mathbf{A} \otimes \mathbf{B} =
\begin{bmatrix}
a_{11} \mathbf{B} & a_{12} \mathbf{B} & \cdots & a_{1I_2} \mathbf{B} \\
a_{21} \mathbf{B} & a_{22} \mathbf{B} & \cdots & a_{2I_2} \mathbf{B} \\
\vdots & \vdots & \ddots & \vdots \\
a_{I_1 1} \mathbf{B} & a_{I_1 2} \mathbf{B} & \cdots & a_{I_1 I_2} \mathbf{B}
\end{bmatrix}.
\end{equation}
Element-wise, it is given by
\begin{equation}
(\mathbf{A} \otimes \mathbf{B})_{(i_1-1)J_1 + j_1,\; (i_2-1)J_2 + j_2} = a_{i_1 i_2} \; b_{j_1 j_2}.
\end{equation}

\subsubsection{Khatri-Rao Product}
The \textit{Khatri-Rao product} was originally defined in a block-wise sense.  
Specifically, suppose $\mathbf{A}$ and $\mathbf{B}$ are partitioned into block columns with compatible block sizes:
\begin{equation}
\mathbf{A} = [\mathbf{A}_1, \mathbf{A}_2, \dots, \mathbf{A}_R], \quad 
\mathbf{B} = [\mathbf{B}_1, \mathbf{B}_2, \dots, \mathbf{B}_R],
\end{equation}
where $\mathbf{A}_r \in \mathbb{C}^{I \times K_r}$ and $\mathbf{B}_r \in \mathbb{C}^{J \times L_r}$ are submatrices (blocks). Corresponding blocks need not have the same number of columns; only the number of blocks must agree.  
The \textit{block-wise Khatri-Rao product} is then defined as
\begin{equation}
\mathbf{A} \diamond \mathbf{B} = [\mathbf{A}_1 \otimes \mathbf{B}_1, \;
\mathbf{A}_2 \otimes \mathbf{B}_2, \; \dots, \; \mathbf{A}_R \otimes \mathbf{B}_R].
\end{equation}
In the special case where each block reduces to a single column, i.e., $K_r = L_r = 1$ for all $r$, the block-wise Khatri-Rao product reduces to the standard \textit{column-wise Khatri-Rao product}:
\begin{equation}
\mathbf{A} \odot \mathbf{B} = [\mathbf{a}_1 \otimes \mathbf{b}_1, 
\mathbf{a}_2 \otimes \mathbf{b}_2, \dots, \mathbf{a}_R \otimes \mathbf{b}_R],
\end{equation}
where $\mathbf{A} = [\mathbf{a}_1, \dots, \mathbf{a}_R]$ and $\mathbf{B} = [\mathbf{b}_1, \dots, \mathbf{b}_R]$.  

The column-wise Khatri-Rao product appears in the mode-$n$ unfolding of the CPD, whereas the block-wise Khatri-Rao product plays a key role in the context of the BTD, since the factor matrices in BTD naturally exhibit a block structure.

\subsubsection{Mode-$n$ Unfolding}
To apply matrix algebra tools to tensors, a basic operation is \textit{unfolding}. The mode-$n$ unfolding of a tensor $\mathcal{X}$, denoted by $\mathbf{X}_{(n)}$, rearranges the elements of $\mathcal{X}$ into a matrix. The columns of $\mathbf{X}_{(n)}$ are the mode-$n$ fibers (vectors obtained by fixing all indices except the $n$-th). Formally, the resulting matrix has dimensions
\begin{equation}
\mathbf{X}_{(n)} \in \mathbb{C}^{I_n \times (I_1 \cdots I_{n-1} I_{n+1} \cdots I_N)}.
\end{equation}
The mapping of the multi-index $(i_1,\ldots,i_N)$ to a column index in $\mathbf{X}_{(n)}$ follows a lexicographic order of the remaining modes.

When a tensor admits a CPD with diagonal weight matrix $\boldsymbol{\Lambda}$ and factor matrices $\{\mathbf{B}^{(n)}\}_{n=1}^N$, the mode-$n$ unfolding can be expressed in matrix form as follows:
\begin{multline}
\mathbf{X}_{(n)} =  \mathbf{B}^{(n)} \boldsymbol{\Lambda} \bigl( \mathbf{B}^{(N)} \odot \cdots \odot \mathbf{B}^{(n+1)} \\
\odot \mathbf{B}^{(n-1)} \odot \cdots \odot \mathbf{B}^{(1)} \bigr)^T,
\label{eq:cpd_khatrirao}
\end{multline}
where $\odot$ denotes the Khatri-Rao product. 

\subsubsection{Matricization}
More generally, \emph{matricization} is tensor reshaping in which modes are grouped into two sets to form a matrix. For a tensor $\mathcal{X} \in \mathbb{C}^{I_1 \times I_2 \times \cdots \times I_N}$ with rank $R$, the matricization representation partitions the modes into two groups: the first $P$ modes and the remaining $N-P$ modes. The resulting matrix, denoted by $\mathbf{X}^{[P]}$, arranges the tensor entries such that the row index varies over the first $P$ modes and the column index varies over the last $N-P$ modes, following a lexicographic order. Formally, the matricization $\mathbf{X}^{[P]}$ is defined as
{\small
\[
\mathbf{X}^{[P]} \triangleq 
\left[
\begin{matrix}
 x_{1,\ldots,1,1,\ldots,1} \; x_{1,\ldots,1,1,\ldots,2} \; \cdots \; x_{1,\ldots,1,I_{P+1},\ldots,I_N} \; \\[2pt]
 x_{1,\ldots,2,1,\ldots,1} \; x_{1,\ldots,2,1,\ldots,2} \; \cdots \; x_{1,\ldots,2,I_{P+1},\ldots,I_N} \; \\[2pt]
 \vdots \qquad \qquad \vdots \qquad \quad\ddots \qquad \quad \vdots \quad\; \\[2pt]
 x_{I_1,\ldots,I_P,1,\ldots,1} \; x_{I_1,\ldots,I_P,1,\ldots,2} \; \cdots \; x_{I_1,\ldots,I_P,I_{P+1},\ldots,I_N} 
\end{matrix}
\right],
\]
}
which yields a matrix of size $(I_1 \cdots I_P) \times (I_{P+1} \cdots I_N)$. Specifically, $[\mathbf{X}^{[P]}]_{u,v}=x_{i_1,\ldots,i_N}$ with
\begin{align*}
u&=1+\sum_{n=1}^{P}(i_n-1)\prod_{m=n+1}^{P}I_m,\\
v&=1+\sum_{n=P+1}^{N}(i_n-1)\prod_{m=n+1}^{N}I_m,
\end{align*}
where an empty product equals one. Thus, the last index in each mode group varies fastest. This grouped matricization uses a different ordering from the column-major convention adopted for mode-$n$ unfoldings and vectorization; conversion to a column-major reshape requires the corresponding index permutation.

When the tensor admits a CPD with factor matrices $\{\mathbf{B}^{(n)}\}_{n=1}^N$ and diagonal weight matrix $\boldsymbol{\Lambda} = \operatorname{diag}(\lambda_1, \dots, \lambda_R)$, the matricization can be expressed in factorized form as
\begin{equation}
\mathbf{X}^{[P]} = \bigl( \mathbf{B}^{(1)} \odot \cdots \odot \mathbf{B}^{(P)} \bigr) \boldsymbol{\Lambda} \bigl( \mathbf{B}^{(P+1)} \odot \cdots \odot \mathbf{B}^{(N)} \bigr)^T.
\label{eq:matricization_cpd}
\end{equation}

\subsubsection{Vandermonde  Matrix}\label{def:vandermonde} Vandermonde matrices play a pivotal role in tensor decomposition problems for MIMO-OFDM systems due to their close connection with exponential signals, harmonic retrieval, and angle-of-arrival (AoA) estimation. Incorporating such structural constraints into tensor decompositions often leads to more parsimonious models, enhanced uniqueness properties, and physically meaningful interpretations. A factor matrix $\mathbf{A} \in \mathbb{C}^{I \times R}$ is said to be a \textit{Vandermonde matrix} if its columns are defined by a set of $R$ generators $\{z_r\}_{r=1}^R$ as follows:
\begin{equation}
\mathbf{A} = \begin{bmatrix}
1 & 1 & \cdots & 1 \\
z_1 & z_2 & \cdots & z_R \\
z_1^2 & z_2^2 & \cdots & z_R^2 \\
\vdots & \vdots & \ddots & \vdots \\
z_1^{I-1} & z_2^{I-1} & \cdots & z_R^{I-1}
\end{bmatrix},
\label{eq:vandermonde}
\end{equation}
in which the $r$-th column is given by 
\begin{equation}
 \mathbf{a}_r = \begin{bmatrix} 1, & z_r, & z_r^2, & \dots, & z_r^{I-1} \end{bmatrix}^T .
\end{equation}
A Vandermonde matrix $\mathbf{A}\in\mathbb{C}^{I\times R}$ has full column rank if and only if $I\geq R$ and the generators $\{z_r\}_{r=1}^R$ are pairwise distinct. This property is fundamental for establishing the uniqueness of structured tensor decompositions.

\subsection{Tensor Operation Properties}\label{top}

\subsubsection{Tensor Slicing and Subtensors}
Slicing is a basic operation for accessing and manipulating parts of a tensor. It involves fixing one or more indices to obtain a lower-order tensor, called a \textit{subtensor} or \textit{slice}. Given an $N$-th order tensor $\mathcal{X} \in \mathbb{C}^{I_1 \times I_2 \times \cdots \times I_N}$, a slice is obtained by fixing a subset of its indices, resulting in a tensor of order $M < N$, where $M$ is the number of free indices. A common notation for slicing uses colons to denote indices that remain free; for example, $\mathcal{X}(:, :, :, i_4, \dots, i_N)$ represents a third-order subtensor obtained by fixing indices $i_4, \dots, i_N$ while letting the first three indices vary. Fixing a single index yields an $(N-1)$-order slice, such as 
\begin{equation}
    \mathcal{X}(p, :, \dots, :) \in \mathbb{C}^{I_2 \times \cdots \times I_N},
\end{equation}
which is obtained by fixing the index of the first mode $i_1 = p$, analogous to selecting a specific row from a matrix. Fixing all indices except one yields a \textit{mode-$n$ fiber} (a vector), for instance, the mode-1 fiber is given by
\begin{equation}
\mathcal{X}(:, i_2, \dots, i_N) \in \mathbb{C}^{I_1}.
\end{equation}
Similarly, a mode-2 fiber for a third-order tensor would be $\mathcal{X}(i_1, :, i_3)$. When all indices are fixed, the result is a scalar element $x_{i_1, i_2, \dots, i_N}$ of the original tensor. Slicing appears in many tensor algorithms as it provides structured access to subtensors; in third-order tensors, for example, frontal slices (matrices obtained by fixing the third index) are frequently used in alternating optimization schemes such as the ALS algorithm.

\subsubsection{Mode-$n$ Product}
The \textit{mode-$n$ product} of a tensor $\mathcal{A} \in \mathbb{C}^{I_1 \times I_2 \times \cdots \times I_N}$ with a matrix $\mathbf{B} \in \mathbb{C}^{J \times I_n}$ is denoted by 
\begin{equation}
 \mathcal{A} \times_n \mathbf{B}=\mathcal{C} \in \mathbb{C}^{I_1 \times \cdots \times I_{n-1} \times J \times I_{n+1} \times \cdots \times I_N}.
\end{equation}
The entries of the tensor $\mathcal{C}$ are computed as
\begin{equation}
c_{i_1,\cdots, i_{n-1}, j, i_{n+1},\cdots, i_N} = \sum_{i_n=1}^{I_n} a_{i_1,\cdots, i_N} \; b_{j,i_n}.
\end{equation}
In matrix form, this operation corresponds to
\begin{equation}
\mathbf{C}_{(n)} = \mathbf{B} \mathbf{A}_{(n)}.
\end{equation}
\subsubsection{Full Multilinear Product}
The \textit{full multilinear product} transforms a tensor $\mathcal{A} \in \mathbb{C}^{I_1 \times I_2 \times \cdots \times I_N}$ using a set of factor matrices $\{\mathbf{B}^{(n)} \in \mathbb{C}^{J_n \times I_n}\}_{n=1}^N$. The resulting tensor $\mathcal{C}$ has dimensions $J_1 \times J_2 \times \cdots \times J_N$ and is obtained by applying a mode-$n$ product along each mode, i.e.,
\begin{equation}
\mathcal{C} = \mathcal{A} \times_1 \mathbf{B}^{(1)} \times_2 \mathbf{B}^{(2)} \times_3 \cdots \times_N \mathbf{B}^{(N)}.
\end{equation}
The operation is often written concisely using double-bracket notation as
\begin{equation}
\mathcal{C} = [\![\mathcal{A}; \mathbf{B}^{(1)}, \mathbf{B}^{(2)}, \dots, \mathbf{B}^{(N)}]\!].
\end{equation}
Each factor matrix $\mathbf{B}^{(n)}$ acts on the corresponding mode-$n$ of $\mathcal{A}$, linearly mapping its dimension from $I_n$ to $J_n$. This operation is fundamental to the TKD, where $\mathcal{A}$ represents a core tensor and the $\mathbf{B}^{(n)}$ are the factor matrices.
\subsubsection{Tensor Contraction}

Two tensors can also undergo an operation analogous to matrix multiplication, provided they share a common dimension. Consider two third-order tensors $\mathcal{A} \in \mathbb{C}^{I \times J \times K}$ and $\mathcal{B} \in \mathbb{C}^{K \times M \times N}$, where the third dimension of $\mathcal{A}$ equals the first dimension of $\mathcal{B}$ (both are $K$). Their contraction is defined as
\begin{equation}\label{contraction}
\mathcal{C} = \mathcal{A} \times_{3}^{1} \mathcal{B} \in \mathbb{C}^{I \times J \times M \times N},
\end{equation}
where the notation $\times_{3}^{1}$ denotes the tensor contraction operation, in which the subscript indicates the mode of the first tensor $\mathcal{A}$ to be contracted, and the superscript indicates the mode of the second tensor $\mathcal{B}$ to be contracted. Each entry of the resulting fourth-order tensor $\mathcal{C}$ is computed as
\begin{equation}
c_{i,j,m,n} = \sum_{k=1}^{K} a_{i,j,k} \; b_{k,m,n}.
\end{equation}

Intuitively, for fixed indices $(i,j)$ of $\mathcal{A}$ and $(m,n)$ of $\mathcal{B}$, the operation performs a bilinear pairing between the vector along the third dimension of $\mathcal{A}$ and the vector along the first dimension of $\mathcal{B}$, summing over the common index $k$. 

\begin{table*}[t]
\centering
\caption{Summary of tensor and matrix operations.}
\label{tab:tensor_operations}
\renewcommand{\arraystretch}{1.5}
\begin{tabular}{|c|c|c|}
\hline
\textbf{Operation} & \textbf{Notation} & \textbf{Description} \\
\hline
Scalar element & $x_{i_1,\dots,i_N}$ & Individual element of tensor $\mathcal{X}$ at indices $i_1,\dots,i_N$ \\
\hline
Inner product & $\langle \mathcal{X}, \mathcal{Y} \rangle$ & Sum of element-wise products of two tensors of identical dimensions \\
\hline
Outer product & $\mathcal{X} \circ \mathcal{Y}$ & Tensor of order $N+M$ formed by product of each element from two tensors \\
\hline
Rank-1 tensor & $\mathcal{X} = \mathbf{u}^{(1)} \circ \cdots \circ \mathbf{u}^{(N)}$ & Tensor expressible as outer product of $N$ vectors \\
\hline
Tensor rank & $\mathrm{rank}(\mathcal{X}) = R$ & Minimum number of rank-1 tensors whose sum equals $\mathcal{X}$ \\
\hline
Frobenius norm & $\|\mathcal{X}\|_F$ & Square root of sum of squared absolute values of all elements \\
\hline
Mode-$n$ unfolding & $\mathbf{X}_{(n)}$ & Matrix representation by arranging mode-$n$ fibers as columns \\
\hline
Matricization & $\mathbf{X}^{[P]}$ & Grouping the first $P$ modes as rows and the remaining $N-P$ modes as columns \\
\hline
Tensor slicing & $\mathcal{X}(:,\dots,:,i_k,\dots,i_N)$ & Subtensor obtained by fixing one or more indices, with colons denoting free indices \\
\hline
Mode-$n$ product & $\mathcal{A} \times_n \mathbf{B}$ & Product of tensor $\mathcal{A}$ with matrix $\mathbf{B}$ along mode $n$, equivalent to $\mathbf{B}\mathbf{A}_{(n)}$ \\
\hline
Full multilinear product & $[\![\mathcal{A}; \mathbf{B}^{(1)},\dots,\mathbf{B}^{(N)}]\!]$ & Sequential mode-$n$ products with factor matrices $\mathbf{B}^{(n)}$ on all modes \\
\hline
Kronecker product & $\mathbf{A} \otimes \mathbf{B}$ & Block matrix formed by all possible products of elements from $\mathbf{A}$ and $\mathbf{B}$ \\
\hline
Khatri-Rao product (c)& $\mathbf{A} \odot \mathbf{B}$ & Column-wise Kronecker product of matrices $\mathbf{A}$ and $\mathbf{B}$ with same number of columns \\
\hline
Khatri-Rao product (b)& $\mathbf{A} \diamond \mathbf{B}$ & Block-wise Kronecker product where corresponding blocks of $\mathbf{A}$ and $\mathbf{B}$ are Kronecker products \\
\hline
Tensor Contraction & $\mathcal{A} \times_{p}^{q} \mathcal{B}$ & Mode-$p$ of $\mathcal{A}$ contracted with mode-$q$ of $\mathcal{B}$ via summation over the product of elements \\
\hline
\end{tabular}
\end{table*}

\subsubsection{Mixed-Product Property}
Let $\mathbf{A} \in \mathbb{C}^{I \times R}$, $\mathbf{B} \in \mathbb{C}^{J \times S}$, $\mathbf{C} \in \mathbb{C}^{R \times P}$, and $\mathbf{D} \in \mathbb{C}^{S \times Q}$. Then, we have
\begin{equation}
(\mathbf{A} \otimes \mathbf{B})(\mathbf{C} \otimes \mathbf{D}) = (\mathbf{A} \mathbf{C}) \otimes (\mathbf{B} \mathbf{D}).
\end{equation}

This identity is often referred to as the \textit{mixed-product property} of the Kronecker product. It plays a central role in the manipulation of matrix equations and in the derivation of algorithms involving Kronecker structures.

A similar property holds for the Khatri-Rao product under appropriate column-wise compatibility conditions. Let $\mathbf{A}, \mathbf{C} \in \mathbb{C}^{I \times R}$ and $\mathbf{B}, \mathbf{D} \in \mathbb{C}^{J \times R}$. Then the following identity holds
\begin{equation}
(\mathbf{A} \odot \mathbf{B}) \ast (\mathbf{C} \odot \mathbf{D}) = (\mathbf{A} \ast \mathbf{C}) \odot (\mathbf{B} \ast \mathbf{D}),
\end{equation}
where $\ast$ denotes the Hadamard product (also known as the element-wise product). It can be viewed as an analogue of the mixed-product property, where the Hadamard product replaces the ordinary matrix product on the right-hand side.

Another useful identity concerns the Gram matrix of a Khatri--Rao product:
\begin{equation}
(\mathbf{A} \odot \mathbf{B})^H (\mathbf{A} \odot \mathbf{B}) = (\mathbf{A}^H \mathbf{A}) \ast (\mathbf{B}^H \mathbf{B}).
\end{equation}

This identity is fundamental in the computation of Gram matrices of Khatri-Rao products and plays a central role in ALS algorithms for CPD.

Moreover, the following mixed-product property involving Kronecker and Khatri-Rao products also holds:
\begin{equation}
(\mathbf{A} \otimes \mathbf{B})(\mathbf{C} \odot \mathbf{D}) = (\mathbf{A} \mathbf{C}) \odot (\mathbf{B} \mathbf{D}),
\end{equation}
where $\mathbf{A} \in \mathbb{C}^{I \times R}$, $\mathbf{B} \in \mathbb{C}^{J \times S}$, $\mathbf{C} \in \mathbb{C}^{R \times P}$, and $\mathbf{D} \in \mathbb{C}^{S \times P}$ ensure column-wise compatibility. This identity is particularly useful in the construction of selection matrices employed in spatial smoothing techniques\cite{liu2006eigenvector}.

\subsubsection{Vectorization Operator Properties}\label{vecpro}
The vectorization operator \(\text{vec}(\cdot)\) stacks the columns of a matrix into a column vector. A fundamental identity relates the vectorization of an outer product to the Kronecker product. For vectors \(\mathbf{a} \in \mathbb{C}^{I}\) and \(\mathbf{b} \in \mathbb{C}^{J}\), we have
\begin{equation}
\text{vec}(\mathbf{a} \mathbf{b}^T) = \mathbf{b} \otimes \mathbf{a}.
\end{equation}
For vectors $\mathbf{a}^{(n)} \in \mathbb{C}^{I_n}$ with $n = 1, \ldots, N$, the vectorization of their outer product satisfies
\begin{equation}
\operatorname{vec}\!\left( \mathbf{a}^{(1)} \circ \cdots \circ \mathbf{a}^{(N)} \right) = \mathbf{a}^{(N)} \otimes \cdots \otimes \mathbf{a}^{(1)},
\end{equation}
where  the Kronecker products on the right-hand side appear in reverse order relative to the left-hand side. More generally, for matrices \(\mathbf{A} \in \mathbb{C}^{I \times R}\) and \(\mathbf{B} \in \mathbb{C}^{J \times R}\), the following identity connects the vectorization operator with the Khatri-Rao product
\begin{equation}
\text{vec}(\mathbf{A} \operatorname{Diag}(\mathbf{d}) \mathbf{B}^T) = (\mathbf{B} \odot \mathbf{A}) \mathbf{d},
\end{equation}
where \(\mathbf{d} \in \mathbb{C}^{R}\) is an arbitrary vector. This identity is particularly useful in the context of tensor decompositions, as it allows the conversion between matrix factorizations and vectorized representations. A special case of practical importance arises when \(\mathbf{d} = \mathbf{1}\) (a vector of all ones), yielding
\begin{equation}
\text{vec}(\mathbf{A} \mathbf{B}^T) = \left( \mathbf{B} \odot \mathbf{A} \right) \mathbf{1} = \sum_{r=1}^{R} \mathbf{b}_r \otimes \mathbf{a}_r,
\end{equation}
where \(\mathbf{a}_r\) and \(\mathbf{b}_r\) denote the \(r\)-th columns of \(\mathbf{A}\) and \(\mathbf{B}\), respectively. These properties play a central role in the derivation of ALS algorithms and in establishing the equivalence between different formulations of tensor decomposition models.

\subsubsection{Summary of Operations}
Table~\ref{tab:tensor_operations} provides a concise summary of all the tensor and matrix operations introduced above, which will be frequently used throughout this paper.

\subsection{Canonical Polyadic Decomposition (CPD)}
\label{sec:CPD}
\subsubsection{Definition and Representation}
The CPD, also known as PARAFAC or CANDECOMP, expresses a tensor as a sum of rank-1 tensors. In MIMO-OFDM systems, it is commonly used for channel modeling, channel prediction and parameter estimation, including both channel parameters and sensing parameters. For an $N$-th order tensor $\mathcal{X} \in \mathbb{C}^{I_1 \times I_2 \times \cdots \times I_N}$, the CPD with $R$ components is given by\footnote{In practice, the decomposition is often an approximation due to noise, model misspecification, or numerical truncation. Therefore, we uniformly adopt the approximation symbol throughout this paper.}
\begin{equation}
\mathcal{X} \approx \sum_{r=1}^{R} \lambda_r \, \mathbf{b}_r^{(1)} \circ \mathbf{b}_r^{(2)} \circ \cdots \circ \mathbf{b}_r^{(N)},
\end{equation}
where $\lambda_r \in \mathbb{C}$ is a scalar weight (sometimes absorbed into one of the factor vectors), and $\mathbf{b}_r^{(n)} \in \mathbb{C}^{I_n}$  for $r=1,2,...,R$  are the factor vectors, as shown in Fig.~\ref{figcpd}. Collecting the factor vectors into factor matrices $\mathbf{B}^{(n)} = [\mathbf{b}_1^{(n)}, \mathbf{b}_2^{(n)}, \dots, \mathbf{b}_R^{(n)}]$, we can write the CPD model in matrix form for each mode-$n$ unfolding as
\begin{align}\label{eq:cpd_sum_vec_kron}
\mathbf{X}_{(n)} &\approx \sum_{r=1}^{R} \lambda_r \, \mathbf{b}_r^{(n)} \notag\\
& \qquad \times \notag
\operatorname{vec}\bigl( \mathbf{b}_r^{(1)} \circ \cdots \circ \mathbf{b}_r^{(n-1)} \circ  \mathbf{b}_r^{(n+1)} \circ \cdots \circ \mathbf{b}_r^{(N)} \bigr)^T \\
&= \sum_{r=1}^{R} \lambda_r \, \mathbf{b}_r^{(n)} \\
& \qquad \times \bigl( \mathbf{b}_r^{(N)} \otimes \cdots \otimes \mathbf{b}_r^{(n+1)} \otimes  \mathbf{b}_r^{(n-1)} \otimes \cdots \otimes \mathbf{b}_r^{(1)} \bigr)^T, \notag
\end{align}
or equivalently
\begin{multline}
\mathbf{X}_{(n)} \approx \mathbf{B}^{(n)} \boldsymbol{\Lambda} \bigl( \mathbf{B}^{(N)} \odot \cdots \odot \mathbf{B}^{(n+1)} \\
\odot \mathbf{B}^{(n-1)} \odot \cdots \odot \mathbf{B}^{(1)} \bigr)^T,
\end{multline}
where $\boldsymbol{\Lambda} = \operatorname{diag}(\lambda_1, \dots, \lambda_R)$ and $\odot$ denotes the Khatri-Rao product. The vectorized representation is given by
\begin{equation}
\operatorname{vec}(\mathcal{X}) \approx \bigl( \mathbf{B}^{(N)} \odot \mathbf{B}^{(N-1)} \odot \cdots \odot \mathbf{B}^{(1)} \bigr) \boldsymbol{\lambda},
\label{eq:cpd_vec}
\end{equation}
where $\boldsymbol{\lambda} = [\lambda_1, \lambda_2, \dots, \lambda_R]^T \in \mathbb{C}^{R}$ is the vector of weights. 

\begin{figure}[t]
\centering
\includegraphics[width=3.5in]{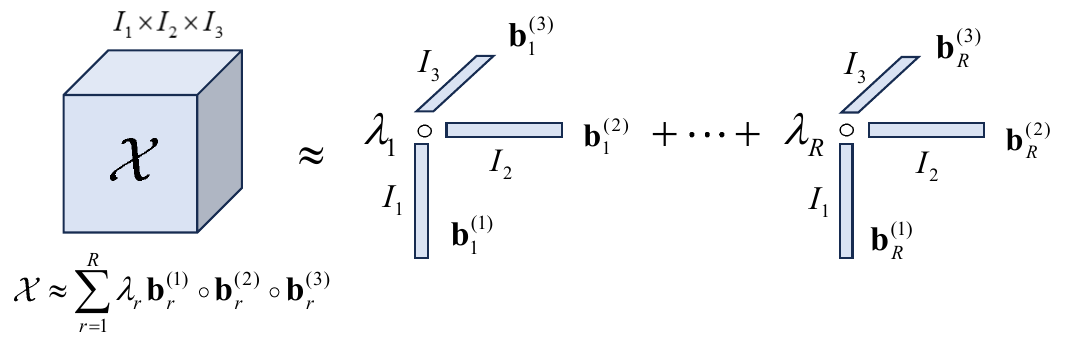}
\caption{The CPD of a third-order tensor $\mathcal{X} \in \mathbb{C}^{I_1 \times I_2 \times I_3}$ with $R$ components. $\lambda_r \in \mathbb{C}$ is a scalar weight and $\mathbf{b}_r^{(n)} \in \mathbb{C}^{I_n}$ for $r=1,2,...,R$ are the factor vectors.}\label{figcpd}
\vspace{-8pt}
\end{figure}

\subsubsection{Uniqueness Conditions}
A major advantage of the CPD is its strong uniqueness properties. Under mild conditions, the factor matrices are unique up to permutation and scaling/counterscaling of the columns within the same rank-1 term. Specifically, if the sum of the Kruskal ranks of the factor matrices is at least $2R + (N-1)$, then the CPD is essentially unique. For third-order tensors, Kruskal's condition states that if \cite{kruskal1977three}
\begin{equation}\label{cpdunik}
\text{k-rank}(\mathbf{B}^{(1)}) + \text{k-rank}(\mathbf{B}^{(2)}) + \text{k-rank}(\mathbf{B}^{(3)}) \geq 2R + 2,
\end{equation}
then the decomposition is unique. The Kruskal rank (or k-rank) of a matrix is the largest integer $k$ such that every set of $k$ columns is linearly independent. If the factor matrices are drawn from absolutely continuous probability density functions, the generic uniqueness condition becomes \cite{stegeman2007kruskal}
\begin{equation}
 \min (I_1,R)+\min (I_2,R)+\min (I_3,R) \geq 2R +2.   
\end{equation}
These uniqueness conditions are significantly less restrictive than those for matrix factorization, making CPD a powerful tool for blind source separation and multi-way data analysis. For tensors that have different dimensions, some of the conditions are much more relaxed\cite{domanov2017canonical}.


\subsubsection{Rank Determination and Ill-Posedness}
Determining the tensor rank $R$ can be a difficult problem. Unlike matrices, the rank of a tensor can exceed its dimensions, and there is no straightforward algorithm to compute it. In many signal processing applications, $R$ is assumed to be small, and practical strategies often start from a lower bound (e.g., the multilinear rank) and test a few increasing values using heuristics such as the core consistency diagnostic or model fit comparisons.

A more fundamental issue is that the optimal rank-$R$ CPD approximation may not exist: a sequence of rank-$R$ tensors can converge to a tensor of rank higher than $R$, meaning the set of rank-$\le R$ tensors is not closed \cite{deSilva}. This leads to numerical instabilities, where factor entries grow unbounded while canceling each other, producing a meaningless decomposition. This ill-posedness distinguishes CPD from the well-behaved MLSVD \cite{Nonnegative}. Recent results, however, show that for noisy low-rank tensors, a best approximation does exist and can be computed reliably (even via eigenvalue-based methods), provided the noise is below a threshold \cite{evert2022guarantees,evert2023best,evert2022recursive}. Hence, the ill-posedness is mitigated under meaningful conditions.

\subsection{Tucker Decomposition (TKD)}

\subsubsection{Definition and Representation}
The TKD is also known as the Tucker model in the context of third-order tensors, decomposing a tensor into a core tensor multiplied (via the full multilinear product) by a factor matrix along each mode. In MIMO-OFDM systems, it is typically used for channel denoising, codebook design, compressed feedback, and compressed fronthaul. Given an $N$-th order tensor $\mathcal{X} \in \mathbb{C}^{I_1 \times I_2 \times \cdots \times I_N}$, its TKD is expressed as 
\begin{equation}
\begin{aligned}
\mathcal{X} &\approx [\![\mathcal{G}; \mathbf{B}^{(1)}, \mathbf{B}^{(2)}, \dots, \mathbf{B}^{(N)}]\!] \\
&= \mathcal{G} \times_1 \mathbf{B}^{(1)} \times_2 \mathbf{B}^{(2)} \times_3 \cdots \times_N \mathbf{B}^{(N)},
\end{aligned}
\end{equation}
where $\mathcal{G} \in \mathbb{C}^{R_1 \times R_2 \times \cdots \times R_N}$ is the core tensor and $\mathbf{B}^{(n)} \in \mathbb{C}^{I_n \times R_n}$ for $n=1,2,...,N$ are the factor matrices (typically assumed to have orthonormal columns), as shown in Fig.~\ref{figtkd}. Equivalently, the decomposition can be written as a weighted sum of rank-1 tensors, i.e.,
\begin{equation}
\mathcal{X} \approx \sum_{r_1=1}^{R_1} \sum_{r_2=1}^{R_2} \!\cdots\! \sum_{r_N=1}^{R_N} g_{r_1,r_2, \!\cdots\!, r_N}  \mathbf{b}_{r_1}^{(1)} \!\circ\! \mathbf{b}_{r_2}^{(2)} \!\circ\! \cdots\! \circ\! \mathbf{b}_{r_N}^{(N)},
\label{eq:tkd_sum}
\end{equation}
where $\mathbf{b}_{r_n}^{(n)} \in \mathbb{C}^{I_n}$ denotes the $r_n$-th column of $\mathbf{B}^{(n)}$. Via the Kronecker product, the TKD can also be expressed in matrix and vector forms. The mode-$n$ unfolding of $\mathcal{X}$ is given by
\begin{align}\label{eq:tkd_matricization}  
\mathbf{X}_{(n)} &\approx  \mathbf{B}^{(n)} \mathbf{G}_{(n)} \\
&\quad\times\bigl( \mathbf{B}^{(N)} \otimes \cdots \otimes \mathbf{B}^{(n+1)} \otimes \mathbf{B}^{(n-1)} \otimes \cdots \otimes \mathbf{B}^{(1)} \bigr)^T, \notag
\end{align}
where $\mathbf{G}_{(n)}$ is the mode-$n$ unfolding of the core tensor $\mathcal{G}$. Furthermore, the vectorized representation takes the form of
\begin{equation}\label{eq:tkd_vec}
\operatorname{vec}(\mathcal{X}) \approx \bigl( \mathbf{B}^{(N)} \otimes \mathbf{B}^{(N-1)} \otimes \cdots \otimes \mathbf{B}^{(1)} \bigr) \operatorname{vec}(\mathcal{G}).
\end{equation}

\subsubsection{Multilinear Rank}
The multilinear rank of a tensor $\mathcal{X}$, denoted by $\text{rank}_{\text{ML}}(\mathcal{X}) = (R_1, R_2, \dots, R_N)$, is defined as the tuple of the ranks of the mode-$n$ unfolding matrices, i.e., $R_n = \text{rank}(\mathbf{X}_{(n)})$. This notion of rank is well-defined and can be computed, for instance, via the MLSVD. The core tensor $\mathcal{G}$ captures the interactions between different modes, while the factor matrices $\mathbf{B}^{(n)}$ form orthonormal bases for the column spaces of the mode-$n$ unfoldings.

\begin{figure}[t]
\centering
\includegraphics[width=3.4in]{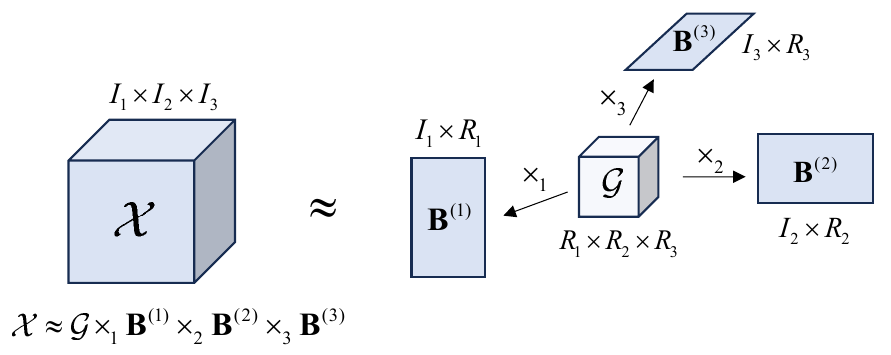}
\caption{The TKD of a third-order tensor $\mathcal{X} \in \mathbb{C}^{I_1 \times I_2 \times I_3}$. $\mathcal{G} \in \mathbb{C}^{R_1 \times R_2 \times R_3}$ is the core tensor and $\mathbf{B}^{(n)} \in \mathbb{C}^{I_n \times R_n}$ for $n=1,2,3$ are the factor matrices with orthonormal columns.}\label{figtkd}
\vspace{-8pt}
\end{figure}

\subsubsection{MLSVD}
The MLSVD, also known as the higher-order singular value decomposition (HOSVD)\cite{Ahmadi-Asl}, is a specific form of the TKD where the factor matrices are column-wise orthonormal matrices obtained from the SVD of each mode-$n$ unfolding. In addition, the MLSVD imposes constraints on the core tensor: it is all-orthogonal (subtensors along any mode are mutually orthogonal) and ordered (the Frobenius norms of subtensors are non-increasing along each mode), making the MLSVD a natural generalization of the matrix SVD to higher-order tensors. Truncating the factor matrices and the core tensor yields a low multilinear rank approximation \cite{de2000multilinear}.                                     

\subsubsection{Low-Rank Approximation and Optimality}
Given a target multilinear rank $(R_1, R_2, \dots, R_N)$, a good multilinear-rank approximation of a tensor $\mathcal{X}$ is obtained by truncating the MLSVD. Specifically, the factor matrices are taken as the first $R_n$ left singular vectors of each mode-$n$ unfolding, and the core tensor is computed as 
\begin{equation}
\mathcal{G} \approx  \mathcal{X} \times_1 (\mathbf{U}^{(1)})^H \times_2 (\mathbf{U}^{(2)})^H \cdots \times_N (\mathbf{U}^{(N)})^H, 
\end{equation}
where $\mathbf{U}^{(n)}$ is the truncated left singular matrix of size $I_n \times R_n$, whose columns consist of the first $R_n$ left singular vectors corresponding to the $R_n$ largest singular values of the mode-$n$ unfolding matrix $\mathbf{X}_{(n)}$. By multiplying $\mathcal{X}$ with $(\mathbf{U}^{(n)})^H$ along each mode, the original tensor $\mathcal{X}$ is orthogonally projected onto the space of these low-dimensional subspaces, yielding the compressed core tensor $\mathcal{G}$ of size $R_1 \times R_2 \times \cdots \times R_N$.

\subsubsection{Uniqueness and Transformation Indeterminacy}
This truncated MLSVD yields the approximation under the constraint of column-wise orthonormal factor matrices. However, for a fixed multilinear rank, the TKD is generally not unique; the core tensor can be transformed by non-singular matrices without changing the reconstructed tensor, leading to the so-called \emph{transformation indeterminacy}. For any set of non-singular matrices $\{\mathbf{T}^{(n)} \in \mathbb{C}^{R_n \times R_n}\}_{n=1}^N$, we have
\begin{equation}
[\![\mathcal{G}; \mathbf{B}^{(1)}, \dots, \mathbf{B}^{(N)}]\!] = [\![\tilde{\mathcal{G}}; \tilde{\mathbf{B}}^{(1)}, \dots, \tilde{\mathbf{B}}^{(N)}]\!],
\end{equation}
where 
\begin{equation}
\begin{aligned}
&\tilde{\mathcal{G}} = \mathcal{G} \times_1 \mathbf{T}^{(1)} \times_2 \mathbf{T}^{(2)} \cdots \times_N \mathbf{T}^{(N)},\\
&\tilde{\mathbf{B}}^{(n)} = \mathbf{B}^{(n)} (\mathbf{T}^{(n)})^{-1},\;n=1,...,N.
\end{aligned}
\end{equation}
This indeterminacy can generically be resolved by imposing constraints such as orthogonality on the factor matrices and all-orthogonality and ordering on the core tensor, as done in the MLSVD. Under these constraints, for each mode $n$, the unfolding $\mathbf{G}_{(n)}$ satisfies that $\mathbf{G}_{(n)} \mathbf{G}_{(n)}^H$ is diagonal with the squared mode-$n$ singular values on the diagonal. This distinguishes the structured core of the MLSVD from the unconstrained core in a general TKD, and contrasts with the CPD, where the core is diagonal.

\begin{figure}[t]
\centering
\includegraphics[width=3.4in]{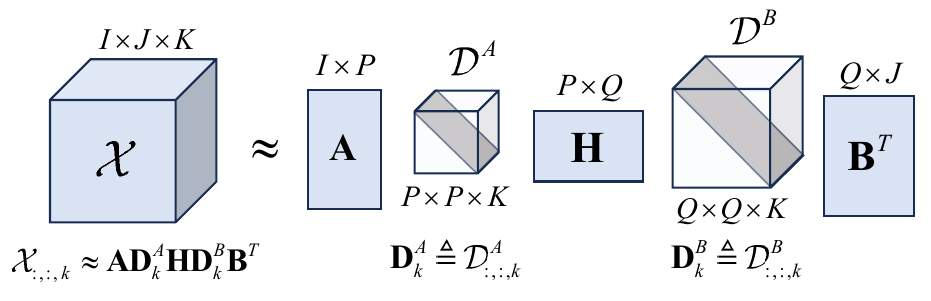}
\caption{The PTD of a third-order tensor $\mathcal{X} \in \mathbb{C}^{I \times J \times K}$. $\mathbf{H} \in \mathbb{C}^{P \times Q}$ is an interaction matrix. $\mathcal{D}^A \in \mathbb{C}^{P \times P \times K}$ and $\mathcal{D}^B \in \mathbb{C}^{Q \times Q \times K}$ are tensors formed by stacking diagonal matrices.}\label{figptd}
\vspace{-8pt}
\end{figure}
\subsection{Paratuck Decomposition (PTD)}
\subsubsection{Definition and Representation}
The PTD, also known as the PARATUCK2 model \cite{HARSHMAN199439}, is a constrained form of the TKD that explicitly models interactions between modes via a structured core tensor. In MIMO-OFDM systems, it is typically used for blindly estimating the symbol, channel, and spatial coding matrices.  For a third-order tensor $\mathcal{X} \in \mathbb{C}^{I \times J \times K}$, the PTD is expressed as
\begin{equation}
\mathcal{X} \approx \sum_{p=1}^{P} \sum_{q=1}^{Q} \sum_{r=1}^{R} g_{p,q,r} \, \mathbf{a}_p \circ \mathbf{b}_q \circ \mathbf{c}_r,
\end{equation}
where $\mathbf{A} = [\mathbf{a}_1, \ldots, \mathbf{a}_P] \in \mathbb{C}^{I \times P}$, $\mathbf{B} = [\mathbf{b}_1, \ldots, \mathbf{b}_Q] \in \mathbb{C}^{J \times Q}$, and $\mathbf{C} = [\mathbf{c}_1, \ldots, \mathbf{c}_R] \in \mathbb{C}^{K \times R}$ are the factor matrices for the first, second, and third modes respectively. The core tensor $\mathcal{G}$ with entries $g_{p,q,r}$ is not fully free; instead, it is structured to capture specific interaction patterns. A common and powerful formulation parameterizes the core using two interaction matrices $\mathbf{\Phi} \in \mathbb{C}^{P \times R}$ and $\mathbf{\Psi} \in \mathbb{C}^{Q \times R}$, yielding
\begin{equation}
\mathcal{X} \approx \sum_{r=1}^{R} \left( \sum_{p=1}^{P} \phi_{p,r} \mathbf{a}_p \right) \circ \left( \sum_{q=1}^{Q} \psi_{q,r} \mathbf{b}_q \right) \circ \mathbf{c}_r,
\label{eq:paratuck_outer}
\end{equation}
where $\phi_{p,r}$ denotes the $(p,r)$-th entry of $\mathbf{\Phi}$, and $\psi_{q,r}$ denotes the $(q,r)$-th entry of $\mathbf{\Psi}$. This formulation reveals that for each third-mode component $r$, the first-mode profile is a linear combination of the $P$ basis vectors in $\mathbf{A}$ weighted by the $r$-th column of $\mathbf{\Phi}$, i.e., $\mathbf{\Phi}_{:,r} = [\phi_{1,r}, \ldots, \phi_{P,r}]^T$; similarly, the second-mode profile is a combination of the $Q$ basis vectors in $\mathbf{B}$ weighted by the $r$-th column of $\mathbf{\Psi}$, i.e., $\mathbf{\Psi}_{:,r} = [\psi_{1,r}, \ldots, \psi_{Q,r}]^T$. The third-mode factor $\mathbf{c}_r$ then modulates the contribution of this combined component.

Let $\mathcal{X}_{:,:,k} \in \mathbb{C}^{I \times J}$ denote the $k$-th frontal slice. As shown in Fig.~\ref{figptd}, an alternative representation can be written as \cite{Harshman_Lundy_1996}
\begin{equation}\label{eq:paratuck_slice}
\mathcal{X}_{:,:,k} \approx \mathbf{A}  \mathbf{D}_k^A  \mathbf{H}  \mathbf{D}_k^B  \mathbf{B}^T, \quad k = 1, \ldots, K,
\end{equation}
where $\mathbf{H} \in \mathbb{C}^{P \times Q}$ is an interaction matrix that captures the core interactions between the first and second modes. The matrices $\mathbf{D}_k^A \in \mathbb{C}^{P \times P}$ and $\mathbf{D}_k^B \in \mathbb{C}^{Q \times Q}$ are diagonal, i.e.,
\begin{equation}
\mathbf{D}_k^A = \operatorname{diag}(\mathbf{c}_k^A), \quad \mathbf{D}_k^B = \operatorname{diag}(\mathbf{c}_k^B),
\end{equation}
with vectors $\mathbf{c}_k^A$ and $\mathbf{c}_k^B$ being the $k$-th rows of matrices $\mathbf{C}^A \in \mathbb{C}^{K \times P}$ and $\mathbf{C}^B \in \mathbb{C}^{K \times Q}$, respectively.\footnote{ $\mathbf{C}^A$ associates the $P$ first-mode factors with the $K$ slices, and $\mathbf{C}^B$ associates the $Q$ second-mode factors with the slices.} The formulations in \eqref{eq:paratuck_outer} and \eqref{eq:paratuck_slice} represent two different parameterizations of the PARATUCK2 model. While they are equivalent under specific parameter correspondences, they are not mathematically identical in their most general forms.

\begin{figure}[t]
\centering
\includegraphics[width=3.5in]{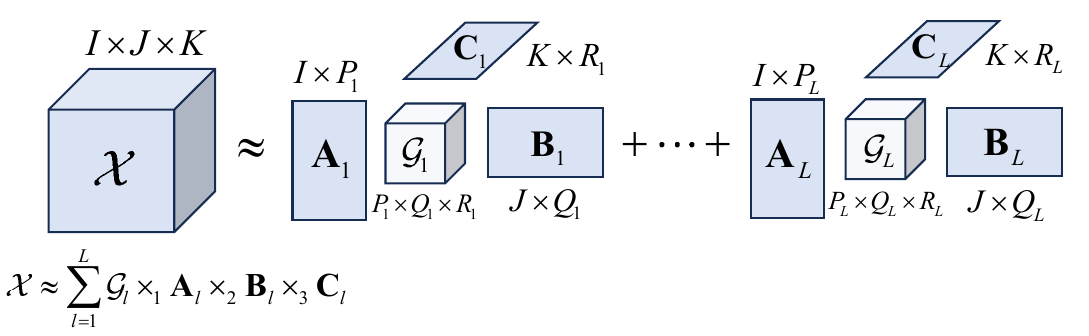}
\caption{The general BTD of a third-order tensor $\mathcal{X} \in \mathbb{C}^{I \times J \times K}$ with $L$ components. For $l \in\{1,2,...,L\}$, $\mathcal{G}_l \in \mathbb{C}^{P_l \times Q_l \times R_l}$ is the core tensor of the $l$-th block, and $\mathbf{A}_l \in \mathbb{C}^{I \times P_l}$, $\mathbf{B}_l \in \mathbb{C}^{J \times Q_l}$, $\mathbf{C}_l \in \mathbb{C}^{K \times R_l}$ are the corresponding factor matrices.}\label{figbtd}
\vspace{-8pt}
\end{figure}

\subsubsection{Motivation and Conceptual Foundation}
The PTD includes CPD as a special case and can be interpreted through a structured Tucker core. In \eqref{eq:paratuck_outer}, choosing identity interaction matrices with compatible dimensions recovers CPD. Allowing $\mathbf{\Phi}$ and $\mathbf{\Psi}$ to be unrestricted can yield a dense core, but its mode-3 slices remain constrained to the form $\boldsymbol{\Phi}_{:,r}\boldsymbol{\Psi}_{:,r}^{T}$; it therefore does not represent an arbitrary Tucker core of the same dimensions. The structured core allows for more interpretable models compared to the fully general TKD, while offering greater flexibility than CPD. Estimation algorithms for PTD typically involve ALS with additional constraints on the interaction matrices.

\subsection{Block Term Decomposition (BTD)}

\subsubsection{Definition and Representation}
The general BTD allows each block to have a low multilinear rank\cite{LievenBTD}. In MIMO-OFDM systems, it is typically used for parameter estimation in multi-user uplink scenarios, such as AoA and distance estimation. For a third-order tensor $\mathcal{X} \in \mathbb{C}^{I \times J \times K}$, the decomposition takes the form of
\begin{equation}\label{eq:btd_general}
\mathcal{X} \approx \sum_{l=1}^{L} \mathcal{G}_l \times_1 \mathbf{A}_l \times_2 \mathbf{B}_l \times_3 \mathbf{C}_l,
\end{equation}
where $\mathcal{G}_l \in \mathbb{C}^{P_l \times Q_l \times R_l}$ is the core tensor of the $l$th block, and $\mathbf{A}_l \in \mathbb{C}^{I \times P_l}$, $\mathbf{B}_l \in \mathbb{C}^{J \times Q_l}$, $\mathbf{C}_l \in \mathbb{C}^{K \times R_l}$ are the corresponding factor matrices, as shown in Fig.~\ref{figbtd}. Each block is thus a TKD with multilinear rank-$(P_l, Q_l, R_l)$. The vectorized representation of \eqref{eq:btd_general} follows directly from the vectorization property of the TKD as
\begin{align}\label{eq:btd_general_vec}
\operatorname{vec}(\mathcal{X}) &\approx\! \sum_{l=1}^{L} (\mathbf{C}_l \otimes \mathbf{B}_l \otimes \mathbf{A}_l) \operatorname{vec}(\mathcal{G}_l) \\
&=\! \bigl[ \mathbf{C}_1 \otimes \mathbf{B}_1 \otimes \mathbf{A}_1, \dots, \mathbf{C}_L \otimes \mathbf{B}_L \otimes \mathbf{A}_L \bigr] 
\!\!\begin{bmatrix}
\operatorname{vec}(\mathcal{G}_1) \\
\vdots \\
\operatorname{vec}(\mathcal{G}_L)
\end{bmatrix}\!.\notag
\end{align}

For the $N$-th order tensor case, consider the BTD of $\mathcal{X} \in \mathbb{C}^{I_1 \times I_2 \times \cdots \times I_N}$ consisting of $L$ rank-$(P_{l,1}, P_{l,2}, \ldots, P_{l,N})$ terms. The $l$-th block is composed of a core tensor $\mathcal{G}_l \in \mathbb{C}^{P_{l,1} \times P_{l,2} \times \cdots \times P_{l,N}}$ and factor matrices $\mathbf{M}_l^{(n)} \in \mathbb{C}^{I_n \times P_{l,n}}$ ($n=1,\ldots,N$). The mode-$n$ unfolding can be expressed as
\begin{equation}
\mathbf{X}_{(n)} \approx\sum_{l=1}^{L} \mathbf{M}_l^{(n)} \cdot \mathbf{G}_{l(n)} \cdot \bigl( \otimes_{\substack{m=N \\ m \neq n}}^{1} \mathbf{M}_l^{(m)} \bigr)^{\mathsf{T}},
\label{eq:btd_nd_unfolding}
\end{equation}
where $\mathbf{G}_{l(n)}$ denotes the mode-$n$ unfolding of the core tensor $\mathcal{G}_l$. The notation $\otimes_{\substack{m=N \\ m \neq n}}^{1}$ represents the Kronecker product taken in reverse order while skipping the $n$-th mode.

\begin{figure}[t]
\centering
\includegraphics[width=3.2in]{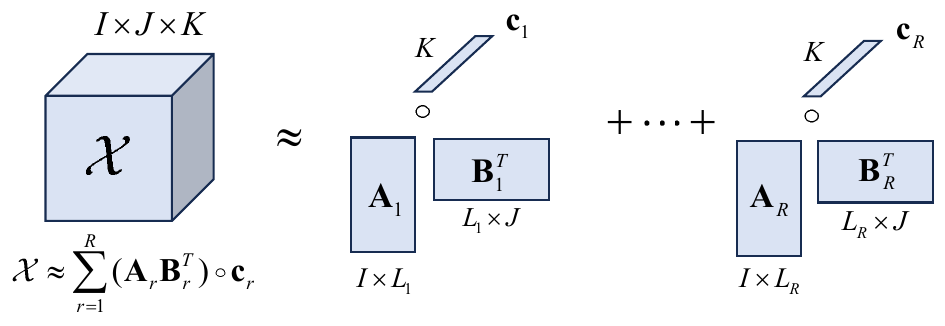}
\caption{The rank-$(L_r, L_r, 1)$ BTD of a third-order tensor $\mathcal{X} \in \mathbb{C}^{I \times J \times K}$ with $R$ components. For $r \in\{1,2,...,R\}$, $\mathbf{A}_r \in \mathbb{C}^{I \times L_r}$ and $\mathbf{B}_r \in \mathbb{C}^{J \times L_r}$ are the corresponding factor matrices both of full column rank, and $\mathbf{c}_r \in \mathbb{C}^{K}$ is a nonzero vector. }\label{figbtdl1}
\vspace{-8pt}
\end{figure}
\subsubsection{Rank-$(L_r, L_r, 1)$ BTD}
Although the general BTD framework allows each block to have arbitrary multilinear rank, the special case of \textit{rank-$(L_r, L_r, 1)$ decomposition} has received considerable attention due to its prevalence in applications and the existence of more concrete uniqueness conditions \cite{btd1,domanov2020uniqueness,govindarajan2022l_r}. For a third-order tensor $\mathcal{X} \in \mathbb{C}^{I \times J \times K}$, this model is expressed as
\begin{equation}
\mathcal{X} \approx \sum_{r=1}^{R} \mathbf{E}_r \circ \mathbf{c}_r,
\label{eq:btd_lr1}
\end{equation}
where $\mathbf{E}_r \in \mathbb{C}^{I \times J}$ is a matrix of rank $L_r$ and $\mathbf{c}_r \in \mathbb{C}^{K}$ is a nonzero vector. Since $\mathbf{E}_r$ has rank $L_r$, it admits a factorization $\mathbf{E}_r = \mathbf{A}_r \mathbf{B}_r^T$ with $\mathbf{A}_r \in \mathbb{C}^{I \times L_r}$ and $\mathbf{B}_r \in \mathbb{C}^{J \times L_r}$ both of full column rank. Substituting this into \eqref{eq:btd_lr1} yields the equivalent form\cite{btd2}
\begin{equation}
\mathcal{X} \approx \sum_{r=1}^{R} (\mathbf{A}_r \mathbf{B}_r^T) \circ \mathbf{c}_r,
\label{eq:btd_lr1_factor}
\end{equation}
where the $r$-th term in \eqref{eq:btd_lr1_factor} is a tensor whose frontal slices are scalar multiples (scaled by the entries of $\mathbf{c}_r$) of the low-rank matrix $\mathbf{A}_r \mathbf{B}_r^T$, as shown in Fig.~\ref{figbtdl1}. Let $\mathbf{C} = [\mathbf{c}_1, \mathbf{c}_2, \dots, \mathbf{c}_R] \in \mathbb{C}^{K \times R}$. The vectorized representation is given by
\begin{equation}
\operatorname{vec}(\mathcal{X}) \approx \sum_{r=1}^{R} \mathbf{c}_r \otimes \operatorname{vec}(\mathbf{A}_r \mathbf{B}_r^T).
\label{eq:btd_vec}
\end{equation}
When $L_r = 1$ for all $r$, each block matrix becomes the rank-1 matrix $\mathbf{a}_r\mathbf{b}_r^T$. Using $\operatorname{vec}(\mathbf{a}_r\mathbf{b}_r^T) = \mathbf{b}_r\otimes\mathbf{a}_r$, the vectorized model reduces to the familiar CPD form $\operatorname{vec}(\mathcal{X}) \approx (\mathbf{C} \odot \mathbf{B} \odot \mathbf{A}) \mathbf{1}_R$, where $\mathbf{A}=[\mathbf{a}_1,\ldots,\mathbf{a}_R]$ and $\mathbf{B}=[\mathbf{b}_1,\ldots,\mathbf{b}_R]$.

\subsubsection{Uniqueness Conditions}
One of the most attractive features of BTD is its ability to yield essentially unique decompositions under mild conditions. Here, \emph{uniqueness} allows for two trivial ambiguities: blocks can be permuted, and the factors within each block can be jointly transformed by an invertible matrix that leaves the block's multilinear rank unchanged.

Let the factor matrices be partitioned as $\mathbf{A} = [\mathbf{A}_1, \ldots, \mathbf{A}_R]$, where $\mathbf{A}_r \in \mathbb{R}^{I \times L_r}$, and $\mathbf{B} = [\mathbf{B}_1, \ldots, \mathbf{B}_R]$, where $\mathbf{B}_r \in \mathbb{R}^{J \times L_r}$. For the third mode, define $\mathbf{C} = [\mathbf{c}_1, \ldots, \mathbf{c}_R] \in \mathbb{R}^{K \times R}$, where $\mathbf{c}_r \in \mathbb{R}^{K}$ is the vector associated with the $r$-th block. A sufficient condition for essential uniqueness is that 
\begin{itemize}
    \item $\mathbf{A}$ and $\mathbf{B}$ have full column rank and that $\mathbf{C}$ does not have proportional columns \cite{LievenBTD}.
\end{itemize}

In the special case where all blocks share the same multilinear rank, i.e., rank-$(L, L, 1)$ terms, a more refined condition can be derived using the $k'$-rank (a generalization of the Kruskal rank for block-partitioned matrices). For a concatenated matrix $\mathbf{A} = [\mathbf{A}_1, \ldots, \mathbf{A}_R]$, its $k'$-rank, denoted $k'_{\mathbf{A}}$, is defined as the maximal number such that \textit{any} set of $k'_{\mathbf{A}}$ submatrices yields a set of linearly independent columns. Let $k'_{\mathbf{A}}$, $k'_{\mathbf{B}}$, and $k_{\mathbf{C}}$ denote the $k'$-ranks of $\mathbf{A}$, $\mathbf{B}$, and the ordinary Kruskal rank of $\mathbf{C}$, respectively. If the condition
\begin{equation}\label{eq:btd_uniqueness_kruskal}
k'_{\mathbf{A}} + k'_{\mathbf{B}} + k_{\mathbf{C}} \geq 2R + 2
\end{equation}
holds, the third-mode vectors are uniquely identifiable up to permutation and scaling. The authors in \cite{domanov2020uniqueness} derived conditions on the terms that guarantee uniqueness and can be computed via the EVD of a matrix, even when none of the factor matrices has full column rank.

\subsubsection{Motivation and Conceptual Foundation}
The BTD bridges the CPD and the TKD by representing a tensor as a sum of \textit{block terms}, each having low multilinear rank but not necessarily rank-1. As remarked in \cite{LievenBTD}, ``the rank of a higher-order tensor is actually a combination of the two aspects: one should specify the number of blocks and their size". This perspective reveals that BTD can be interpreted in two complementary ways:
\begin{itemize}
    \item As a \textit{constrained TKD}, where the core tensor is block diagonal;
    \item As a \textit{constrained CPD}, where the factor matrices contain (some) collinear columns.
\end{itemize}
Thus, BTD occupies the middle ground between CPD and TKD, offering a principled trade-off between model flexibility, uniqueness, and parameter efficiency.

\subsection{Tensor Train Decomposition (TTD)}\label{sec:ttd}
\begin{figure}[t]
\centering
\includegraphics[width=3.5in]{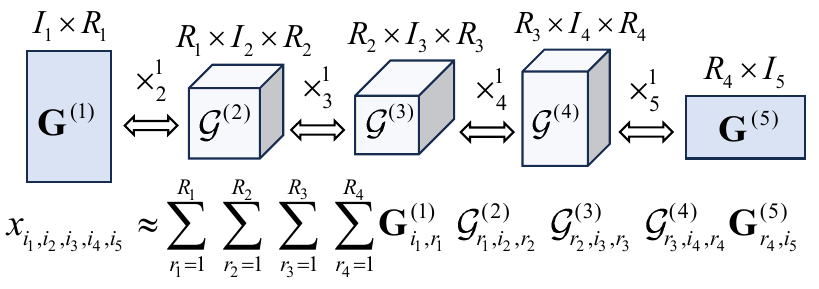}
\caption{The TTD of a fifth-order tensor $\mathcal{X} \in \mathbb{C}^{I_1 \times I_2 \times \cdots \times I_5}$. $\mathbf{G}^{(1)} \in \mathbb{C}^{I_1 \times R_1}$ and $\mathbf{G}^{(5)} \in \mathbb{C}^{R_4 \times I_5}$ are matrix cores (the first and last carriages). $\mathcal{G}^{(2)} \in \mathbb{C}^{R_1 \times I_2 \times R_2}$, $\mathcal{G}^{(3)} \in \mathbb{C}^{R_2 \times I_3 \times R_3}$, and $\mathcal{G}^{(4)} \in \mathbb{C}^{R_3 \times I_4 \times R_4}$ are third-order tensor cores. }\label{figttd}
\vspace{-8pt}
\end{figure}

\subsubsection{Definition and Representation}
The TTD  factorizes a higher-order tensor into a chain of core tensors, typically including two matrix cores and several third-order tensor cores\cite{oseledets2011tensor}. In MIMO-OFDM systems, it is typically used for channel denoising. For a fifth-order tensor $\mathcal{X} \in \mathbb{C}^{I_1 \times I_2 \times \cdots \times I_5}$, the TTD can be expressed element-wise as
\begin{align}\label{eq:ttd_5th_order}    
x_{i_1, i_2, i_3, i_4, i_5} \approx \sum_{r_1=1}^{R_1} \sum_{r_2=1}^{R_2} \sum_{r_3=1}^{R_3} \sum_{r_4=1}^{R_4} & \mathbf{G}^{(1)}_{i_1, r_1} \mathcal{G}^{(2)}_{r_1, i_2, r_2} \\ 
&\times\mathcal{G}^{(3)}_{r_2, i_3, r_3} \mathcal{G}^{(4)}_{r_3, i_4, r_4} \mathbf{G}^{(5)}_{r_4, i_5},\notag
\end{align}
where $\mathbf{G}^{(1)} \in \mathbb{C}^{I_1 \times R_1}$ and $\mathbf{G}^{(5)} \in \mathbb{C}^{R_4 \times I_5}$ are matrix cores (the first and last carriages), while $\mathcal{G}^{(2)} \in \mathbb{C}^{R_1 \times I_2 \times R_2}$, $\mathcal{G}^{(3)} \in \mathbb{C}^{R_2 \times I_3 \times R_3}$, and $\mathcal{G}^{(4)} \in \mathbb{C}^{R_3 \times I_4 \times R_4}$ are third-order tensor cores. The indices $R_1, R_2, R_3, R_4$ are the TT-ranks that control the compression and connectivity between cores.

Using the tensor contraction operation defined in \eqref{contraction}, \eqref{eq:ttd_5th_order} can be rewritten more compactly as a sequence of contractions\cite{JIRAFE}, also shown in Fig.~\ref{figttd}, i.e., 
\begin{align}\label{eq:ttd_contraction}
\mathcal{X} \approx \bigl( \bigl( \bigl( \bigl( \mathbf{G}^{(1)} \times_{2}^{1} \mathcal{G}^{(2)} \bigr) \times_{3}^{1} \mathcal{G}^{(3)} \bigr) \times_{4}^{1} \mathcal{G}^{(4)} \bigr) \times_{5}^{1} \mathbf{G}^{(5)} \bigr).
\end{align}
This formulation reveals the underlying tensor network structure: each core is connected to its neighbors through shared rank indices, and the full tensor is recovered by summing over all internal connections.

For a general $N$-th order tensor $\mathcal{X} \in \mathbb{C}^{I_1 \times I_2 \times \cdots \times I_N}$, the TTD generalizes naturally to a chain of $N$ cores. The decomposition is given by \cite{TTDgen}
\begin{equation}
\mathcal{X} \approx \sum_{r_1=1}^{R_1} \sum_{r_2=1}^{R_2} \cdots \sum_{r_{N-1}=1}^{R_{N-1}} \mathbf{G}^{(1)}_{:, r_1} \circ \mathcal{G}^{(2)}_{r_1, :, r_2} \circ \cdots \circ \mathbf{G}^{(N)}_{r_{N-1}, :},
\label{eq:ttd_general}
\end{equation}
where $\mathcal{G}^{(1)} \in \mathbb{C}^{I_1 \times R_1}$, $\mathcal{G}^{(n)} \in \mathbb{C}^{R_{n-1} \times I_n \times R_n}$ for $n=2,\dots,N-1$, and $\mathcal{G}^{(N)} \in \mathbb{C}^{R_{N-1} \times I_N}$ are the TTD cores. The tuple $(R_1, R_2, \dots, R_{N-1})$ is called the TT-rank. This representation can also be written compactly in element-wise form as a product of vectors and matrices
\begin{equation}
x_{i_1, i_2, \cdots, i_N} \approx \mathbf{g}^{(1)}_{i_1} \mathbf{G}^{(2)}_{i_2} \cdots \mathbf{G}^{(N-1)}_{i_{N-1}}\mathbf{g}^{(N)}_{i_N},
\label{eq:ttd_matrix_product}
\end{equation}
where $\mathbf{g}^{(1)}_{i_1} \in \mathbb{C}^{1 \times R_1}$, $\mathbf{G}^{(n)}_{i_n} \in \mathbb{C}^{R_{n-1} \times R_n}$ for $n=2,\dots,N-1$, and $\mathbf{g}^{(N)}_{i_N} \in \mathbb{C}^{R_{N-1} \times 1}$ are slices of the TTD cores corresponding to the $n$-th mode index $i_n$. This formulation reveals the underlying matrix product structure that gives the tensor train its name and computational efficiency.

\subsubsection{Properties and Advantages}
The TTD provides a compact representation for higher-order tensors, with the number of parameters scaling linearly in $N$ (assuming bounded TT-ranks), making it suitable for high-dimensional problems where the full tensor is infeasible to store. The TTD can be computed via sequential SVDs, yielding a quasi-optimal approximation in the Frobenius norm for a given TT-rank. Unlike the TKD, whose core still suffers from the curse of dimensionality (even though TKD/MLSVD can be computed reliably), TTD refines the representation by exploiting more of the underlying rank structure when available. This allows TTD to break the curse of dimensionality while preserving SVD-based computability.

\section{Implementations of Tensor Decomposition in MIMO-OFDM Systems}\label{application}

In MIMO-OFDM systems, the propagation channel inherently exhibits a multidimensional structure across spatial, spectral, and temporal dimensions. The spatial dimension itself can be further decomposed into transmit/receive domains, vertical/horizontal elements in planar arrays, and dual-polarized components. This rich multilinear structure naturally lends itself to representation and analysis via tensor decomposition. By preserving the intrinsic couplings among these diverse dimensions, tensor-based methods offer significant advantages over conventional matrix-based approaches in terms of accuracy, robustness, and parameter identifiability. This section systematically examines the role of tensor decomposition in key MIMO-OFDM tasks, including channel modeling, parameter estimation, channel denoising, channel prediction, precoding compression, and ISAC. Simulation results for representative scenarios will be presented in the next section.

\subsection{Channel Modeling}
We consider a point-to-point MIMO communication system equipped with uniform planar arrays (UPAs) at both the transmitter and the receiver. The use of planar arrays at both ends introduces a tensor structure that naturally captures the multidimensional nature of the propagation channel\cite{JIRAFE}.

Let the transmitter be equipped with a UPA having \(N_{t,v}\) vertical elements and \(N_{t,h}\) horizontal elements, resulting in a total of \(N_t = N_{t,v} \cdot N_{t,h}\) antennas. Similarly, the receiver employs a UPA with \(N_{r,v}\) vertical elements and \(N_{r,h}\) horizontal elements, yielding a total of \(N_r = N_{r,v} \cdot N_{r,h}\) antennas. The indices \(v\) and \(h\) denote the vertical and horizontal dimensions of the arrays, respectively. The channel is assumed to consist of \(K\) distinct far-field propagation paths, each characterized by its AoA, angle of departure (AoD), and a complex path gain. For the \(k\)-th path (\(k = 1,\dots,K\)), the steering vectors at the transmitter and receiver are given by the Kronecker product of the steering vectors along the two array dimensions as
\begin{align}
\mathbf{a}_T(k) &= \mathbf{a}_{t,v}(k) \otimes \mathbf{a}_{t,h}(k) \in \mathbb{C}^{N_t}, \\
\mathbf{a}_R(k) &= \mathbf{a}_{r,v}(k) \otimes \mathbf{a}_{r,h}(k) \in \mathbb{C}^{N_r},
\end{align}
where \(\mathbf{a}_{t,v}(k) \in \mathbb{C}^{N_{t,v}}\) and \(\mathbf{a}_{t,h}(k) \in \mathbb{C}^{N_{t,h}}\) are the steering vectors along the vertical and horizontal dimensions at the transmitter, respectively. The steering vectors along each dimension exhibit a Vandermonde structure characteristic of uniform linear arrays. For example, the steering vector along the vertical dimension at the transmitter is
\begin{equation}
\mathbf{a}_{t,v}(k) = \left[1, e^{jd_v\omega_{t,v}(k)},\dots, e^{j(N_{t,v}-1)d_v\omega_{t,v}(k)}\right]^T,
\end{equation}
where $d_v$ is the antenna spacing along the vertical dimension; $\omega_{t,v}(k)$ is the spatial frequency given by
\begin{equation}
\omega_{t,v}(k) = \frac{2\pi }{\lambda} \sin(\theta_{t,v}(k));
\end{equation}
$\lambda$ is the carrier wavelength, and $\theta_{t,v}(k)$ is the angle of departure along the vertical direction (measured from the boresight).  Analogous expressions hold for \(\mathbf{a}_{t,h}(k)\), \(\mathbf{a}_{r,v}(k)\), and \(\mathbf{a}_{r,h}(k)\) with their respective spatial frequencies \(\omega_{t,h}(k)\), \(\omega_{r,v}(k)\), and \(\omega_{r,h}(k)\).

Collecting the steering vectors for all \(K\) paths, we obtain the steering matrices
\begin{align}
\mathbf{A}_{t,v} &= [\mathbf{a}_{t,v}(1), \mathbf{a}_{t,v}(2), \dots, \mathbf{a}_{t,v}(K)] \in \mathbb{C}^{N_{t,v} \times K}, \label{str0} \\
\mathbf{A}_{t,h} &= [\mathbf{a}_{t,h}(1), \mathbf{a}_{t,h}(2), \dots, \mathbf{a}_{t,h}(K)] \in \mathbb{C}^{N_{t,h} \times K}, \\
\mathbf{A}_{r,v} &= [\mathbf{a}_{r,v}(1), \mathbf{a}_{r,v}(2), \dots, \mathbf{a}_{r,v}(K)] \in \mathbb{C}^{N_{r,v} \times K}, \\
\mathbf{A}_{r,h} &= [\mathbf{a}_{r,h}(1), \mathbf{a}_{r,h}(2), \dots, \mathbf{a}_{r,h}(K)] \in \mathbb{C}^{N_{r,h} \times K}.\label{str1} 
\end{align}
The overall transmit and receive steering matrices are then given by the Khatri-Rao products
\begin{align}
\mathbf{A}_T &= \mathbf{A}_{t,v} \odot \mathbf{A}_{t,h} \in \mathbb{C}^{N_t \times K}, \\
\mathbf{A}_R &= \mathbf{A}_{r,v} \odot \mathbf{A}_{r,h} \in \mathbb{C}^{N_r \times K},
\end{align}
where the Khatri-Rao product combines the two spatial dimensions column-wise, preserving the path association.

The channel is further characterized by polarization diversity. Modern MIMO systems often employ dual-polarized antennas to exploit both spatial and polarization domains. Let \(p \in \{V_r, H_r\}\) denote the polarization of the receive antenna (vertical or horizontal), and \(q \in \{V_t, H_t\}\) denote the polarization of the transmit antenna. For each combination of transmit and receive polarizations, we define a vector \(\boldsymbol{\beta}^{(p,q)} \in \mathbb{C}^K\) whose \(k\)-th entry \(\beta_k^{(p,q)}\) represents the complex path gain for the \(k\)-th path under the given polarization pair. 
\subsubsection{Matrix Form 1}
When the two polarization ports are independently excited and observed, the full dual-polarized channel is a $2N_r\times 2N_t$ block matrix whose $(p,q)$ block is $\mathbf{H}^{(p,q)}$. Here, we instead consider an aggregated effective channel obtained by transmitting the same signal through both transmit polarizations and summing both receive polarization outputs, using unit weights without power normalization. In the noise-free scenario, this effective channel \(\mathbf{H}^{(1)} \in \mathbb{C}^{N_r \times N_t}\) can be expressed as
\begin{multline}
\mathbf{H}^{(1)} = \sum_{q \in \{V_t,H_t\}} \sum_{p \in \{V_r,H_r\}} (\mathbf{A}_{r,v} \odot \mathbf{A}_{r,h}) \\
\times \operatorname{diag}(\boldsymbol{\beta}^{(p,q)}) (\mathbf{A}_{t,v} \odot \mathbf{A}_{t,h})^H,
\end{multline}
or equivalently in element-wise form as
\begin{multline}
[\mathbf{H}]_{i_r,j_t}^{(1)} = \sum_{k=1}^{K} \sum_{q \in \{V_t,H_t\}} \sum_{p \in \{V_r,H_r\}} \beta_k^{(p,q)} \\
\times [\mathbf{a}_{r,v}(k) \otimes \mathbf{a}_{r,h}(k)]_{i_r} \; [\mathbf{a}_{t,v}(k) \otimes \mathbf{a}_{t,h}(k)]_{j_t}^*,
\end{multline}
where \(i_r = 1,\dots,N_r\) and \(j_t = 1,\dots,N_t\) are indices for the receive and transmit antennas, respectively. Under this specific polarization transmission and combining convention, the four polarization combinations are aggregated into a single effective complex gain per path, defined as
\begin{equation}
\beta_k^{\text{(total)}} = \sum_{p,q} \beta_k^{(p,q)}.
\end{equation}

\subsubsection{Matrix Form 2}
To preserve the polarization information while maintaining a matrix representation, we can vectorize the channel matrices corresponding to each polarization combination to form a channel matrix \(\mathbf{H}^{(2)} \in \mathbb{C}^{N_tN_r \times 4}\). For each combination of transmit polarization \(q\) and receive polarization \(p\), define a channel matrix \(\mathbf{H}^{(p,q)} \in \mathbb{C}^{N_r \times N_t}\) as
\begin{equation}
\mathbf{H}^{(p,q)} = (\mathbf{A}_{r,v} \odot \mathbf{A}_{r,h}) \operatorname{diag}(\boldsymbol{\beta}^{(p,q)}) (\mathbf{A}_{t,v} \odot \mathbf{A}_{t,h})^H.
\end{equation}
Applying the vectorization operator to each polarization-specific channel matrix and using the operator properties from Section \ref{top} that $\operatorname{vec}(\mathbf{A} \operatorname{diag}(\mathbf{d}) \mathbf{B}^T) = (\mathbf{B} \odot \mathbf{A}) \mathbf{d}$, we obtain
\begin{align}
\operatorname{vec}(\mathbf{H}^{(p,q)}) \!=\! \left[(\mathbf{A}_{t,v} \!\odot\! \mathbf{A}_{t,h})^* \!\odot\! (\mathbf{A}_{r,v} \!\odot\! \mathbf{A}_{r,h})\right] \boldsymbol{\beta}^{(p,q)}.
\end{align}

Define a polarization matrix \(\mathbf{B} \in \mathbb{C}^{K \times 4}\) as
\begin{equation}\label{B4}
\mathbf{B} = \left[\boldsymbol{\beta}^{(V_r,V_t)}, \boldsymbol{\beta}^{(V_r,H_t)}, \boldsymbol{\beta}^{(H_r,V_t)}, \boldsymbol{\beta}^{(H_r,H_t)}\right],
\end{equation}
where each column corresponds to a different polarization combination. Stacking the vectorized channel matrices for all four polarization combinations yields\cite{JIRAFE}
\begin{align}
\mathbf{H}^{(2)}&= \left[\operatorname{vec}(\mathbf{H}^{(V_r,V_t)}), \operatorname{vec}(\mathbf{H}^{(V_r,H_t)}),\right.  \notag\\
& \qquad \qquad\qquad\qquad\left. \operatorname{vec}(\mathbf{H}^{(H_r,V_t)}), \operatorname{vec}(\mathbf{H}^{(H_r,H_t)})\right] \notag\\
&= \left[(\mathbf{A}_{t,v} \odot \mathbf{A}_{t,h})^* \odot (\mathbf{A}_{r,v} \odot \mathbf{A}_{r,h})\right] \mathbf{B}.
\label{eq:vectorized_matrix_form}
\end{align}

\subsubsection{Tensor Form}

The matrix representations described above compress different dimensions and fail to fully preserve the inherent five-dimensional structure of the channel. To fully exploit this structure, we construct a channel tensor $\boldsymbol{\mathcal{H}} \in \mathbb{C}^{N_{t,v} \times N_{t,h} \times N_{r,v} \times N_{r,h} \times 4}$. Following the CPD model, the noise-free channel tensor admits a rank-$K$ decomposition as
\begin{equation}
\boldsymbol{\mathcal{H}} = \sum_{k=1}^{K} \mathbf{a}_{t,v}^{*}(k) \circ \mathbf{a}_{t,h}^{*}(k) \circ \mathbf{a}_{r,v}(k) \circ \mathbf{a}_{r,h}(k) \circ \mathbf{b}_k,
\end{equation}
where $\mathbf{b}_k \in \mathbb{C}^4$ contains the complex path gains for the four polarization combinations, defined as
\begin{equation}
\mathbf{b}_k = \left[\beta_k^{(V_r,V_t)}, \beta_k^{(V_r,H_t)}, \beta_k^{(H_r,V_t)}, \beta_k^{(H_r,H_t)}\right]^T.
\end{equation}
Collecting these vectors into factor matrices, we obtain the compact notation
\begin{equation}
\boldsymbol{\mathcal{H}} = \boldsymbol{\mathcal{I}}_{5,K} \times_1 \mathbf{A}_{t,v}^{*} \times_2 \mathbf{A}_{t,h}^{*} \times_3 \mathbf{A}_{r,v} \times_4 \mathbf{A}_{r,h} \times_5 \mathbf{B}^T,
\end{equation}
where $\boldsymbol{\mathcal{I}}_{5,K}$ is a $K \times K \times K \times K \times K$ identity tensor, $\mathbf{A}_{t,v} \in \mathbb{C}^{N_{t,v} \times K}$, $\mathbf{A}_{t,h} \in \mathbb{C}^{N_{t,h} \times K}$, $\mathbf{A}_{r,v} \in \mathbb{C}^{N_{r,v} \times K}$, $\mathbf{A}_{r,h} \in \mathbb{C}^{N_{r,h} \times K}$ are the steering matrices defined in \eqref{str0}-\eqref{str1}, and $\mathbf{B} \in \mathbb{C}^{K \times 4}$ is the polarization matrix defined in \eqref{B4}. The transmit factors are conjugated to match the Hermitian transpose in the matrix channel model. Specifically, let $s=1,\ldots,4$ index the polarization combinations in the order used in \eqref{B4}, and let $\mathbf{H}_s$ denote the corresponding channel matrix. The tensor and matrix entries are related by $[\boldsymbol{\mathcal{H}}]_{i_{t,v},i_{t,h},i_{r,v},i_{r,h},s}=[\mathbf{H}_s]_{(i_{r,v}-1)N_{r,h}+i_{r,h},\,(i_{t,v}-1)N_{t,h}+i_{t,h}}$, consistently with the Kronecker ordering of the array steering vectors. This mapping explicitly specifies the mode permutation required when converting between the tensor and matrix representations.

\subsection{Channel Denoising}

In practical systems, the channel tensor estimated from pilot signals is inevitably corrupted by noise\cite{denoise1,denoise2,denoise3}. Given an observed noisy tensor $\boldsymbol{\mathcal{H}}$, our goal is to recover the underlying clean channel tensor $\hat{\boldsymbol{\mathcal{H}}}$ by exploiting its low-rank structure.

\subsubsection{Problem Formulation}

The tensor denoising problem can be formulated as a low-rank approximation problem
\begin{equation}
\min_{\hat{\boldsymbol{\mathcal{H}}}} \left\| \boldsymbol{\mathcal{H}} - \hat{\boldsymbol{\mathcal{H}}} \right\|_F^2, \quad \text{s.t. } \hat{\boldsymbol{\mathcal{H}}} \in \Omega,
\label{eq:denoising_problem}
\end{equation}
where $\Omega$ denotes the set of tensors that admit a low-rank representation in a chosen tensor format. For MIMO channel tensors, the low-rank structure stems from physical propagation characteristics: limited number of multipath components, Vandermonde structure of steering vectors, and correlations across antenna arrays.

\subsubsection{TKD-Based Denoising}
Recall that the TKD represents a tensor as a core tensor multiplied by factor matrices along each mode. We consider a fourth-order tensor channel denoted by $\boldsymbol{\mathcal{H}}$. For denoising, we approximate the noisy channel by a low multilinear rank TKD model, i.e.,
\begin{equation}
{\boldsymbol{\mathcal{H}}} \approx \boldsymbol{\mathcal{G}} \times_1 \mathbf{U}^{(1)} \times_2 \mathbf{U}^{(2)} \times_3 \mathbf{U}^{(3)} \times_4 \mathbf{U}^{(4)},
\label{eq:tucker_denoising}
\end{equation}
where $\boldsymbol{\mathcal{G}} \in \mathbb{C}^{R_1 \times R_2 \times R_3 \times R_4}$ is the core tensor, and $\mathbf{U}^{(n)} \in \mathbb{C}^{I_n \times R_n}$ are factor matrices with orthonormal columns.

A quasi-optimal low multilinear rank approximation in the Frobenius norm sense is obtained via truncation of the MLSVD. For each mode $n$, we compute the SVD of the mode-$n$ unfolding as
\begin{equation}
\mathbf{H}_{(n)} = \tilde{\mathbf{U}}^{(n)} \boldsymbol{\Sigma}^{(n)} (\tilde{\mathbf{V}}^{(n)})^H,
\end{equation}
and set $\mathbf{U}^{(n)}$ to the first $R_n$ columns of $\tilde{\mathbf{U}}^{(n)}$. The core tensor is then obtained by projection
\begin{equation}
\boldsymbol{\mathcal{G}} = \boldsymbol{\mathcal{H}} \times_1 (\mathbf{U}^{(1)})^H \times_2 (\mathbf{U}^{(2)})^H \times_3 (\mathbf{U}^{(3)})^H \times_4 (\mathbf{U}^{(4)})^H .
\end{equation}
The denoised estimate $\hat{\boldsymbol{\mathcal{H}}}$ is reconstructed via \eqref{eq:tucker_denoising}.

\subsubsection{TTD-Based Denoising}

The TTD offers an alternative low-rank representation with linear scaling in the number of dimensions\cite{TTDletter}. For a fourth-order tensor, the TTD approximation takes the form
\begin{multline}
\hat{\boldsymbol{\mathcal{H}}}(i_1,i_2,i_3,i_4) = \sum_{r_1=1}^{R_1} \sum_{r_2=1}^{R_2} \sum_{r_3=1}^{R_3} \mathcal{G}^{(1)}_{i_1,r_1} \\
\times \mathcal{G}^{(2)}_{r_1,i_2,r_2} \mathcal{G}^{(3)}_{r_2,i_3,r_3} \mathcal{G}^{(4)}_{r_3,i_4},
\label{eq:tt_denoising}
\end{multline}
where the TTD cores $\mathcal{G}^{(n)}$ are third-order tensors (except the first and last, which are matrices), and $(R_1,R_2,R_3)$ denote the TT-ranks.

The TTD-SVD algorithm provides a sequential method to compute a low TT-rank approximation\cite{oseledets2011tensor}. Starting from the noisy channel tensor $\boldsymbol{\mathcal{H}}$, we proceed for $n = 1,\dots,3$:
\begin{enumerate}
    \item Reshape the current working tensor into a matrix $\mathbf{M}$ of size $(\hat{R}_{n-1}I_n) \times (I_{n+1}\cdots I_4)$, where $\hat{R}_0 = 1$.
    \item Compute truncated SVD: $\mathbf{M} \approx \mathbf{U}_n \boldsymbol{\Sigma}_n \mathbf{V}_n^H$ with rank $R_n$.
    \item Set the $n$-th TTD core as $\mathcal{G}^{(n)} = \text{reshape}(\mathbf{U}_n, [\hat{R}_{n-1}, I_n, R_n])$.
    \item Update the working tensor: $\boldsymbol{\mathcal{M}} = \text{reshape}(\boldsymbol{\Sigma}_n \mathbf{V}_n^H, [R_n, I_{n+1}, \ldots, I_4])$.
\end{enumerate}
After processing all internal cores, the final core $\mathcal{G}^{(4)}$ is obtained directly from the remaining working tensor.

\subsubsection{Automatic Rank Selection via MDL}
A critical issue in both approaches is rank selection when the noise variance is unknown. The MDL principle offers a data-driven solution~\cite{mdl}. For a noisy matrix $\mathbf{X} = \mathbf{X}_0 + \mathbf{N} \in \mathbb{C}^{I \times J}$ (assuming $I \leq J$) with i.i.d. complex Gaussian noise, the MDL criterion estimates the rank as
\begin{multline}
\hat{r} = \arg \min_{0 \leq t \leq I-1} \Bigg[ -\log \left( \frac{\prod_{k=t+1}^{I} \lambda_k^{1/(I-t)}}{\frac{1}{I-t}\sum_{k=t+1}^{I} \lambda_k} \right)^{J(I-t)} \\
+ \frac{1}{2}t(2I-t)\log (J) \Bigg],
\label{eq:mdl}
\end{multline}
where $\lambda_1 \geq \cdots \geq \lambda_I$ are the eigenvalues of $\frac{1}{J}\mathbf{X}\mathbf{X}^H$.

In TTD-MDL, the MDL criterion is applied at each TTD-SVD step to estimate $R_n$ automatically using the eigenvalues of $\frac{1}{J}\mathbf{M}\mathbf{M}^H$, where $\mathbf{M}$ denotes the current working matrix. Specifically, for $n = 1,\dots,3$, after forming the matrix $\mathbf{M}$ from the current working tensor, its eigenvalues are computed and the MDL criterion \eqref{eq:mdl} is applied to determine the appropriate rank $\hat{R}_n$. This estimated rank is then used for the truncated SVD in the TTD-SVD procedure.

\subsection{Channel Estimation}\label{subsec:ce}
The physical propagation channel in a MIMO-OFDM system is naturally parameterized along multiple independent dimensions, including transmit and receive spatial domains, frequency domain, and, in mobile environments, the time domain. This multidimensional structure motivates a tensor representation of the received pilot observations, in which each mode directly encodes a distinct physical dimension. In high-frequency scenarios (e.g., millimeter-wave/terahertz), the number of dominant propagation paths is severely limited due to high path loss and poor diffraction, which naturally induces a low-rank structure in the tensor domain. In such cases,  tensor decomposition transforms the channel estimation problem into a factor matrix recovery problem that simultaneously identifies all physical parameters of interest\cite{zhouLowRankTensorDecompositionAided2017,zhang2022Tensor,cheng2025TensorBased}. In what follows, we build the tensor channel estimation framework for several representative scenarios to elucidate the underlying rationale.

\subsubsection{Basic Point-to-Point MIMO-OFDM Systems}
\label{sssec:ce_basic} Low-rank tensor-aided MIMO-OFDM channel estimation was first investigated in \cite{zhouLowRankTensorDecompositionAided2017}. Consider a single-user  MIMO-OFDM system in which the BS is equipped with $N_{\mathrm{BS}}$ antennas, while the mobile station (MS) employs $N_{\mathrm{MS}}$ antennas. The channel is modeled using the clustered multipath model, which captures the sparse multipath structure characteristic of both sub-6\,GHz and mmWave/terahertz propagation. The frequency-domain channel matrix at the $k$-th subcarrier is given by 
\begin{equation}\label{eq:ce_Hk_basic}
    \mathbf{H}_k = \sum_{l=1}^{L} \alpha_l \, e^{-j2\pi\tau_l f_s k / K_0}
    \mathbf{a}_{R}(\vartheta_l^{\mathrm{r}}) \,
    \mathbf{a}_{T}^{H}(\vartheta_l^{\mathrm{t}})
    \in \mathbb{C}^{N_{\mathrm{MS}} \times N_{\mathrm{BS}}},
\end{equation}
where $k = 1,\ldots,K_0$ and $K_0$ is the total number of subcarriers; $L$ is the number of propagation paths; $\alpha_l \in \mathbb{C}$, $\tau_l$, $\vartheta_l^{\mathrm{r}}$, and $\vartheta_l^{\mathrm{t}}$ denote the complex gain, propagation delay, receive angle, and transmit angle of the $l$-th path; $f_s$ is the sampling rate; and $\mathbf{a}_{R}(\vartheta_l^{\mathrm{r}}) \in \mathbb{C}^{N_{\mathrm{MS}}}$, $\mathbf{a}_{T}(\vartheta_l^{\mathrm{t}}) \in \mathbb{C}^{N_{\mathrm{BS}}}$ are the receive and transmit steering vectors, respectively.

The channel estimation procedure employs $T$ time frames. Within each frame $t$, the BS transmits a beamforming vector $\mathbf{p}[t]$ drawn from a precoder matrix $\mathbf{P} = \big[\mathbf{p}[1],\ldots,\mathbf{p}[T]\big] \in \mathbb{C}^{N_{\mathrm{BS}} \times T}$. At the MS, $M$ successive combining vectors, collected into $\mathbf{Q} = [\mathbf{q}_1,\ldots,\mathbf{q}_M] \in \mathbb{C}^{N_{\mathrm{MS}} \times M}$, project the received signal onto scalar measurements. The scalar observation at the $m$-th combining output, $t$-th time frame, and $k$-th subcarrier is
\begin{equation}\label{eq:ce_obs_scalar}
    y_{m,t,k} = \mathbf{q}_m^{H} \mathbf{H}_k \mathbf{p}[t] + w_{m,t,k},
\end{equation}
where $w_{m,t,k} \sim \mathcal{CN}(0,\sigma^2)$ is additive white complex Gaussian noise. Stacking all observations yields a third-order received pilot tensor $\boldsymbol{\mathcal{Y}} \in \mathbb{C}^{M \times T \times K_t}$, where $K_t \leq K_0$ denotes the number of training subcarriers used.

Substituting \eqref{eq:ce_Hk_basic} into \eqref{eq:ce_obs_scalar} and defining the projected steering vectors $\tilde{\mathbf{a}}_l = \mathbf{Q}^{H} \mathbf{a}_{R}(\vartheta_l^{\mathrm{r}}) \in \mathbb{C}^{M}$ and $\tilde{\mathbf{b}}_l = \mathbf{P}^{T} \mathbf{a}_{T}^{*}(\vartheta_l^{\mathrm{t}}) \in \mathbb{C}^{T}$, the noise-free component of $\boldsymbol{\mathcal{Y}}$ admits a rank-$L$ CPD, i.e.,
\begin{equation}\label{eq:ce_basic_cpd}
    \boldsymbol{\mathcal{Y}} \approx \sum_{l=1}^{L} \tilde{\mathbf{a}}_l \circ \tilde{\mathbf{b}}_l \circ \mathbf{c}_l
    = [\![\mathbf{A},\mathbf{B},\mathbf{C}]\!] \in \mathbb{C}^{M \times T \times K_t},
\end{equation}
where the frequency factor vector of the $l$-th path is
\begin{equation}\label{eq:ce_freq_factor}
    \mathbf{c}_l = \alpha_l \Big[
        e^{-j2\pi\tau_l f_s / K_0}, \,
        \ldots, \,
        e^{-j2\pi\tau_l f_s K_t / K_0}
    \Big]^T \in \mathbb{C}^{K_t},
\end{equation}
and $\mathbf{A} = [\tilde{\mathbf{a}}_1,\ldots,\tilde{\mathbf{a}}_L] \in \mathbb{C}^{M \times L}$, $\mathbf{B} = [\tilde{\mathbf{b}}_1,\ldots,\tilde{\mathbf{b}}_L] \in \mathbb{C}^{T \times L}$, $\mathbf{C} = [\mathbf{c}_1,\ldots,\mathbf{c}_L] \in \mathbb{C}^{K_t \times L}$ are the three factor matrices.

Kruskal's uniqueness condition in \eqref{cpdunik} guides the choice of training dimensions according to the number of paths and the Kruskal ranks of the projected factors, without requiring these dimensions to grow proportionally with the antenna counts. The resulting training overhead depends on the training configuration and receiver architecture; in particular, the total number of scalar observations is $MTK_t$. Then, the factor matrices $\hat{\mathbf{A}}$, $\hat{\mathbf{B}}$, and $\hat{\mathbf{C}}$ can be recovered by the CPD algorithm. Note that $\mathbf{c}_l$ absorbs the complex gain $\alpha_l$, so the scaling ambiguity inherent in CPD must be handled during parameter extraction. Once the factor matrices are obtained, the physical channel parameters are estimated via one-dimensional grid searches based on normalized correlation. Specifically, for the receive angle of the $l$-th path,
\begin{equation}\label{eq:ce_aoa_search}
    \hat{\vartheta}_l^{\mathrm{r}} = \operatorname*{arg\,max}_{\vartheta}
    \frac{\bigl|\hat{\mathbf{a}}_l^H \mathbf{Q}^{H} \mathbf{a}_{R}(\vartheta)\bigr|}
         {\|\hat{\mathbf{a}}_l\|_2 \,\|\mathbf{Q}^{H} \mathbf{a}_{R}(\vartheta)\|_2}.
\end{equation}
The transmit angle $\hat{\vartheta}_l^{\mathrm{t}}$ is estimated by the analogous normalized correlation search between $\hat{\mathbf{b}}_l$ and $\mathbf{P}^{T}\mathbf{a}_{T}^{*}(\vartheta)$, while $\hat{\tau}_l$ is estimated from $\hat{\mathbf{c}}_l$ using the corresponding delay-response vector. The complex path gains are subsequently estimated jointly by least squares using the recovered angles and delays and the known training matrices, with the physical steering and delay-response vectors assigned fixed normalization and phase conventions. This resolves the CPD scaling ambiguity and retains both the amplitude and phase of each gain. Because each search is one-dimensional and fully decoupled from the others, the overall complexity scales linearly with the number of candidate grid points. 

\subsubsection{Near-Field XL-MIMO-OFDM Systems}
\label{sssec:ce_nf}
A key novelty in 6G is the use of XL-MIMO with very large array apertures and smaller wavelengths, which extend the Rayleigh distance $d_{\mathrm{Ray}} = 2D^2/\lambda$ to hundreds of meters and consequently bring typical users into the near-field region.\footnote{$D$ denotes the array aperture length and $\lambda$ the carrier wavelength.} In this regime, the planar wavefront assumption underlying the array steering vector $\mathbf{a}(\vartheta)$ is no longer valid. In particular, the phase variation across array elements follows a spherical rather than a linear pattern. Accordingly, the near-field steering vector must be parameterized jointly by angle $\vartheta$ and propagation distance $d$, rendering the purely angular parameter extraction of \eqref{eq:ce_aoa_search} inapplicable.

For a BS equipped with a uniform linear array (ULA) of $N_{\mathrm{BS}}$ elements with inter-element spacing $\tilde{d}$, the distance from the $n$-th element (indexed about the array center as $\delta_n = n - (N_{\mathrm{BS}}-1)/2$) to a scatterer at $(d,\vartheta)$ is \cite{cheng2025TensorBased}
\begin{equation}\label{eq:nf_dn}
    d_n(\vartheta,d) = \sqrt{d^2 + \delta_n^2\tilde{d}^2 - 2d\,\delta_n\tilde{d}\sin\vartheta},
\end{equation}
and the near-field steering vector is defined element-wise as $[\mathbf{a}(\vartheta,d)]_n = e^{-j(2\pi/\lambda)d_n(\vartheta,d)}$. The same construction applies to both the BS and the MS, yielding $\mathbf{a}_{R}(\vartheta,d)$ and $\mathbf{a}_{T}(\vartheta,d)$, respectively. The resulting wideband XL-MIMO-OFDM channel matrix at subcarrier $k$ is
\begin{equation}\label{eq:nf_Hk}
    \mathbf{H}_k \!=\! \sum_{l=1}^{L} \alpha_l e^{-j2\pi\tau_l f_s k/K_0}
    \mathbf{a}_{R}(\vartheta_l^{\mathrm{r}}, d_l^{\mathrm{r}})
    \mathbf{a}_{T}^{H}(\vartheta_l^{\mathrm{t}}, d_l^{\mathrm{t}}),
\end{equation}
where $(\vartheta_l^{\mathrm{r}}, d_l^{\mathrm{r}})$ and $(\vartheta_l^{\mathrm{t}}, d_l^{\mathrm{t}})$ are the angle--distance pairs at the MS and BS for the $l$-th path, and $\alpha_l$ is the complex path gain. Compared to the far-field model \eqref{eq:ce_Hk_basic}, each path is characterized by a six-tuple $(\vartheta_l^{\mathrm{r}}, d_l^{\mathrm{r}}, \vartheta_l^{\mathrm{t}}, d_l^{\mathrm{t}}, \tau_l, \alpha_l)$ rather than a four-tuple. Following the same pilot structure as Section~\ref{sssec:ce_basic}, the MS collects a third-order space--frame--frequency pilot tensor of size $M \times T \times K_t$. With compressed near-field steering vectors $\tilde{\mathbf{a}}_{l} = \mathbf{Q}^{H}\mathbf{a}_{R}(\vartheta_l^{\mathrm{r}}, d_l^{\mathrm{r}})$ and $\tilde{\mathbf{b}}_{l} = \mathbf{P}^{T}\mathbf{a}_{T}^{*}(\vartheta_l^{\mathrm{t}}, d_l^{\mathrm{t}})$, the noise-free tensor admits the rank-$L$ CPD as in \eqref{eq:ce_basic_cpd}.

\subsubsection{Time-Varying MIMO-OFDM Systems}
\label{sssec:ce_tvfs}
In high-mobility scenarios such as high-speed railway networks, each propagation path undergoes a distinct Doppler shift that causes the channel to vary across successive OFDM frames. This time variation introduces a coupled spatial-temporal structure that the static model of Section~\ref{sssec:ce_basic} cannot capture. As demonstrated in~\cite{zhang2022Tensor}, Doppler shifts can be naturally incorporated into the tensor framework by treating the temporal dimension as a dedicated tensor mode. 

Using the notation above, the frequency-domain channel at the $k$-th subcarrier in the $t$-th OFDM frame is
\begin{equation}\label{eq:ce_tvfs_Hkn}
    \mathbf{H}_k[t] = \sum_{l=1}^{L} \alpha_l \,
    e^{-j2\pi\tau_l f_s k / K_0} \,
    e^{j\omega_l t} \,
    \mathbf{a}_{R}(\vartheta_l^{\mathrm{r}}) \,\mathbf{a}_{T}^{H}(\vartheta_l^{\mathrm{t}}),
\end{equation}
where $\omega_l = 2\pi\nu_l(K_0 + N_{\mathrm{CP}})T_s$ is the normalized Doppler shift, with $\nu_l$ the physical Doppler frequency, $N_{\mathrm{CP}}$ the cyclic prefix (CP) length, and $T_s$ the sampling period. The frame-dependent phase rotation $e^{j\omega_l t}$ is the key addition relative to the static model \eqref{eq:ce_Hk_basic}. The compressed observation at the $k$-th subcarrier and $t$-th frame, $\mathbf{y}_k[t] = \mathbf{Q}^{H}\mathbf{H}_k[t]\mathbf{p}[t] + \mathbf{n}_k[t]$, is stacked over $T$ training frames and $K_t$ subcarriers into a third-order tensor $\boldsymbol{\mathcal{Y}} \in \mathbb{C}^{M \times T \times K_t}$ whose noise-free part admits the CPD as in \eqref{eq:ce_basic_cpd}. The receive spatial factor $\tilde{\mathbf{a}}_l = \mathbf{Q}^{H} \mathbf{a}_{R}(\vartheta_l^{\mathrm{r}}) \in \mathbb{C}^{M}$ encodes the compressed receive-angle signature. The temporal factor
\begin{equation}\label{eq:ce_tvfs_bT}
    \tilde{\mathbf{b}}_l =
    \operatorname{Diag}\!\bigl([e^{j\omega_l},\ldots,e^{j\omega_l T}]\bigr)
    \mathbf{P}^{T}\mathbf{a}_{T}^{*}(\vartheta_l^{\mathrm{t}}) \in \mathbb{C}^{T},
\end{equation}
jointly encodes the transmit angle and Doppler shift through element-wise phase modulation. The frequency factor $\mathbf{c}_l = \alpha_l \bigl[e^{-j2\pi\tau_l f_s/K_0},\ldots, e^{-j2\pi\tau_l f_s K_t/K_0}\bigr]^T \in \mathbb{C}^{K_t}$ encodes the multipath delay response.

After recovering the factor matrices $\hat{\mathbf{A}}$, $\hat{\mathbf{B}}$, and $\hat{\mathbf{C}}$ via the CPD algorithm, the receive angle $\vartheta_l^{\mathrm{r}}$ and delay $\tau_l$ are extracted from $\hat{\mathbf{A}}$ and $\hat{\mathbf{C}}$ via the same correlation-based search as in \eqref{eq:ce_aoa_search}. The transmit angle $\vartheta_l^{\mathrm{t}}$ and Doppler shift $\omega_l$, however, are nonlinearly entangled within $\tilde{\mathbf{b}}_l$ and cannot be decoupled by a single one-dimensional search. To address this, the authors in \cite{zhang2022Tensor} proposed the joint AoD and Doppler estimation (JADE) algorithm. In the initialization stage, the transmit-angle support is identified using magnitude-based test statistics that are invariant to the unknown phase offset induced by $\omega_l$. In the iterative refinement stage, $\vartheta_l^{\mathrm{t}}$ and $\omega_l$ are jointly updated via alternating optimization, exploiting both the magnitude and phase of $\hat{\mathbf{b}}_l$ until convergence.

\subsubsection{Multi-user MIMO-OFDM Systems}
\label{sssec:ce_mu}

In multi-user scenarios, although the received signal at the BS still admits a CPD structure when all users' paths are aggregated, the factor matrix formed by the pilot sequences would contain collinear columns because all paths belonging to the same user share an identical pilot sequence. This collinearity violates the Kruskal condition and renders the CPD essentially not unique. To resolve this issue, the paths associated with the same user are aggregated into a block term rather than treated as independent rank-1 components, leading to a BTD formulation\cite{wang2026integrated}.

Consider a multi-user MIMO-OFDM system where the BS is equipped with \(N_{\mathrm{BS}}\) antennas and serves \(P\) single-antenna users. The channel between the \(p\)-th user and the BS at the \(k\)-th subcarrier is modeled as
\begin{equation}\label{eq:mu_Hk}
    \mathbf{h}_{k,p} = \sum_{i=1}^{L_p} \alpha_{p,i} e^{-j2\pi f_k \tau_{p,i}} \mathbf{a}_{R}(\theta_{p,i}) \in \mathbb{C}^{N_{\mathrm{BS}}},
\end{equation}
where \(L_p\) is the number of paths associated with the \(p\)-th user; \(\alpha_{p,i}\), \(\tau_{p,i}\), and \(\theta_{p,i}\) denote the complex gain, propagation delay, and angle of the \(i\)-th path of user \(p\); \(f_k\) is the frequency of the \(k\)-th subcarrier; and \(\mathbf{a}_{R}(\theta) \in \mathbb{C}^{N_{\mathrm{BS}}}\) is the steering vector. For notational convenience, all propagation paths from all users are indexed by a single index \(l = \sum_{j=1}^{p-1} L_j + i\), with the total number of paths \(L = \sum_{p=1}^{P} L_p\).

The BS employs \(M\) combiners \(\mathbf{q}_1, \ldots, \mathbf{q}_M \in \mathbb{C}^{N_{\mathrm{BS}}}\) to process the received signals. After analog combining, cyclic prefix removal, and DFT, the received signal at the \(k\)-th subcarrier, the \(m\)-th combiner output, and the \(t\)-th time instant is given by
\begin{equation}\label{eq:mu_obs_scalar}
    y_{k,m}[t] = \mathbf{q}_m^H \sum_{p=1}^{P} \mathbf{h}_{k,p} s_p[t] + \tilde{n}_{k,m}[t],
\end{equation}
where \(s_p[t]\) is the pilot symbol transmitted by user \(p\) at time \(t\), and \(\tilde{n}_{k,m}[t] \sim \mathcal{CN}(0,\sigma^2)\) is the effective noise. The pilot sequences are common across all subcarriers for each user, i.e., \(s_{k,p}[t] = s_p[t]\), \(\forall k\). Substituting \eqref{eq:mu_Hk} into \eqref{eq:mu_obs_scalar} and collecting all observations yields a third-order received pilot tensor \(\boldsymbol{\mathcal{Y}} \in \mathbb{C}^{K_t \times M \times T}\), where \(K_t \leq K_0\) denotes the number of training subcarriers.

The contribution of the \(l\)-th path can be expressed as the outer product of three vectors as
\begin{align}
    \mathbf{g}(\tau_l) &= \bigl[e^{-j2\pi f_1 \tau_l}, \ldots, e^{-j2\pi f_{K_t} \tau_l}\bigr]^T \in \mathbb{C}^{K_t},\\
    \mathbf{a}(\alpha_l, \theta_l) &= \bigl[\mathbf{q}_1^H \mathbf{a}_{R}(\theta_l), \ldots, \mathbf{q}_M^H \mathbf{a}_{R}(\theta_l)\bigr]^T \alpha_l \in \mathbb{C}^M,\\
    \tilde{\mathbf{s}}_l &= \bigl[\tilde s_l[1], \ldots, \tilde s_l[T]\bigr]^T \in \mathbb{C}^T,
\end{align}
where 
\begin{equation}
\tilde{s}_l[t] = s_p[t], \quad \forall l \in \left[ \sum_{i=1}^{p-1} L_i + 1, \sum_{i=1}^{p} L_i \right].
\end{equation}
If all paths were treated as independent rank-1 components, the noise-free tensor would admit a CPD as
\begin{equation}
 \boldsymbol{\mathcal{Y}} \approx \sum_{l=1}^{L} \mathbf{g}(\tau_l) \circ \mathbf{a}(\alpha_l, \theta_l) \circ \tilde{\mathbf{s}}_l \in \mathbb{C}^{K_t \times M \times T}.   
\end{equation}
However, the pilot sequences of paths belonging to the same user are identical, causing the corresponding columns in the temporal factor matrix to be collinear. This collinearity destroys the uniqueness of the CPD.

To overcome this limitation, we aggregate the \(L_p\) collinear components associated with the \(p\)-th user into a single block term. The received tensor is then reformulated as a BTD by
\begin{equation}\label{eq:mu_btd}
    \boldsymbol{\mathcal{Y}} \approx  \sum_{p=1}^{P} \bigl( \mathbf{G}_p \mathbf{A}_p^T \bigr) \circ \mathbf{s}_p\in \mathbb{C}^{K_t \times M \times T},
\end{equation}
where \(\mathbf{G}_p = [\mathbf{g}(\tau_{p,1}), \ldots, \mathbf{g}(\tau_{p,L_p})] \in \mathbb{C}^{K_t \times L_p}\), \(\mathbf{A}_p = [\mathbf{a}(\alpha_{p,1}, \theta_{p,1}), \ldots, \mathbf{a}(\alpha_{p,L_p}, \theta_{p,L_p})] \in \mathbb{C}^{M \times L_p}\), and \(\mathbf{s}_p \in \mathbb{C}^T\) is the pilot sequence of user \(p\). Each term \((\mathbf{G}_p \mathbf{A}_p^T) \circ \mathbf{s}_p\) represents a rank-\((L_p, L_p, 1)\) block. The factor matrices \(\mathbf{G}_p\) and \(\mathbf{A}_p\) have rank \(L_p\) when the path parameters, training projections, and dimensions support full column rank. Essential uniqueness of the block terms requires appropriate BTD uniqueness conditions; \eqref{eq:btd_uniqueness_kruskal} applies to its stated equal-block-size setting, while unequal path counts require conditions for the corresponding ranks \(\{L_p\}\).

Even when the block terms are essentially unique, their internal factors retain an invertible transformation ambiguity. Physical parameter extraction therefore proceeds by first recovering each user-specific block and then separating its paths using the Vandermonde structure of the delay factor, for example through ESPRIT or a structured factorization. The resulting path factors can then be used to estimate delays, angles, and gains after resolving scaling and permutation ambiguities. Orthogonal pilot sequences are not necessary when the chosen pilot and allocation design satisfies the relevant identifiability conditions.

\subsection{Channel Prediction}
Tensor decomposition also provides a powerful framework for predicting future channel states based on past observations. In time-varying MIMO-OFDM systems, the channel exhibits temporal correlation that can be exploited to anticipate the channel response before it is actually measured, thereby mitigating the effects of feedback delay and enabling proactive resource allocation\cite{predict1,predict2,predict3}.

\subsubsection{Temporal Channel Tensor}
Consider a sequence of estimated channel tensors for the $k$-th user at time instants $i-\delta$ with $\delta = T, T-1, \ldots, 1$, where $T$ denotes the observation window length. Stacking these observations yields a third-order tensor $\boldsymbol{\mathcal{H}}_k \in \mathbb{C}^{T \times N_{\mathrm{bs}} \times K_{\mathrm{t}}}$, with $N_{\mathrm{bs}}$ the number of BS antennas and $K_{\mathrm{t}}$ the number of subcarriers. Following the CPD model, this tensor admits a decomposition into $L_k$ rank-1 components, i.e.,
\begin{equation}
\boldsymbol{\mathcal{H}}_k = \sum_{\ell=1}^{L_k} \mathbf{a}_{k,\ell} \circ \mathbf{b}_{k,\ell} \circ \mathbf{c}_{k,\ell} + \boldsymbol{\mathcal{E}}_k,
\label{eq:pred_cpd}
\end{equation}
with the factor vectors given by
\begin{align}
\mathbf{a}_{k,\ell} &= \big[ \alpha_{k,\ell}(i-T)e^{j2\pi\nu_{k,\ell}(i-T)},\label{eq:factor_a}\\
&\qquad\qquad\quad \ldots, \alpha_{k,\ell}(i-1)e^{j2\pi\nu_{k,\ell}(i-1)} \big]^T \in \mathbb{C}^{T},  \notag \\
\mathbf{b}_{k,\ell} &= \big[ Z_1^v(\varphi_{k,\ell}, \theta_{k,\ell}), \ldots, Z_{N_{\mathrm{bs}}}^v(\varphi_{k,\ell}, \theta_{k,\ell}) \big]^T \in \mathbb{C}^{N_{\mathrm{bs}}}, \label{eq:factor_b} \\
\mathbf{c}_{k,\ell} &= \big[ e^{-j2\pi f_1 \tau_{k,\ell}}, \ldots, e^{-j2\pi f_{K_{\mathrm{t}}} \tau_{k,\ell}} \big]^T \in \mathbb{C}^{K_{\mathrm{t}}}. \label{eq:factor_c}
\end{align}
Here, $\alpha_{k,\ell}$ denotes the complex amplitude of the $\ell$-th path for the $k$-th user. $\mathbf{a}_{k,\ell}$ captures the temporal evolution of the $\ell$-th path including its Doppler shift $\nu_{k,\ell}$, $\mathbf{b}_{k,\ell}$ represents the spatial signature across the BS array with vertical pattern $Z_m^v(\cdot)$ depending on the angle of departure $(\varphi_{k,\ell}, \theta_{k,\ell})$, and $\mathbf{c}_{k,\ell}$ encodes the frequency-domain response determined by the path delay $\tau_{k,\ell}$. The factor matrices are obtained by concatenating these vectors, i.e.,
\begin{align}
\mathbf{A}_k &= [\mathbf{a}_{k,1}, \mathbf{a}_{k,2}, \ldots, \mathbf{a}_{k,L_k}] \in \mathbb{C}^{T \times L_k}, \\
\mathbf{B}_k &= [\mathbf{b}_{k,1}, \mathbf{b}_{k,2}, \ldots, \mathbf{b}_{k,L_k}] \in \mathbb{C}^{N_{\mathrm{bs}} \times L_k}, \\
\mathbf{C}_k &= [\mathbf{c}_{k,1}, \mathbf{c}_{k,2}, \ldots, \mathbf{c}_{k,L_k}] \in \mathbb{C}^{K_{\mathrm{t}} \times L_k}.
\end{align}

\subsubsection{Rank-Controlling CPD for Component Extraction}
Direct CPD requires accurate knowledge of the number of paths $L_k$, a challenging task in practice. A rank-controlling approach regularizes the decomposition by penalizing the factor matrix norms as \cite{rankcpd}
\begin{align}
&\min_{\mathbf{A}_k,\mathbf{B}_k,\mathbf{C}_k} \Bigg\| \boldsymbol{\mathcal{H}}_k - \sum_{\ell=1}^{L_k} \mathbf{a}_{k,\ell} \circ \mathbf{b}_{k,\ell} \circ \mathbf{c}_{k,\ell} \Bigg\|_F^2 \\
&\qquad \quad + \mu_k \left( \operatorname{tr}\{\mathbf{A}_k\mathbf{A}_k^H\} + \operatorname{tr}\{\mathbf{B}_k\mathbf{B}_k^H\} + \operatorname{tr}\{\mathbf{C}_k\mathbf{C}_k^H\} \right),\notag
\end{align}
where $\mu_k$ is a regularization parameter controlling the effective rank. This formulation, known as rank-controlling CPD, allows using an overestimated $L_k$ while automatically suppressing irrelevant components through the trace penalty. Initialization is performed via direct trilinear decomposition\cite{DTLD}, which requires that at least two of the tensor dimensions exceed $L_k$, which is readily satisfied in MIMO-OFDM systems.

\subsubsection{AR Modeling of Temporal Components}
After obtaining the factor matrices, the temporal factor matrix $\mathbf{A}_k$ contains the time evolution of each path component. For the $\ell$-th component, define 
\begin{equation}
  g_{k,\ell}(t) = \alpha_{k,\ell}(t)e^{j2\pi\nu_{k,\ell}t}.  
\end{equation}
The time evolution can be approximately modeled as a finite-order random linear process, and the AR model captures its temporal correlation with minimal parameters, enabling linear prediction based on historical observations. The AR  process of order $P$ is characterized as
\begin{equation}
g_{k,\ell}(i-\delta) = \sum_{p=1}^{P} \lambda_{k,\ell}^{(p)} g_{k,\ell}(i-\delta-p) + \epsilon_{k,\ell}(i-\delta),
\label{eq:ar_model}
\end{equation}
with $\lambda_{k,\ell}^{(p)}$ being the AR coefficients and $\epsilon_{k,\ell}$ the innovation term. This model captures both amplitude variations and phase rotations induced by Doppler shifts without requiring explicit Doppler frequency estimation. To estimate the AR coefficients, form the data vector and regression matrix from the observed samples. Let
\begin{align}
\mathbf{g}_{k,\ell}(i) &= \big[ g_{k,\ell}(i\!-\!T\!+\!P), \ldots, g_{k,\ell}(i\!-\!1) \big]^T \in \mathbb{C}^{T-P},\\
\boldsymbol{\lambda}_{k,\ell} &= [\lambda_{k,\ell}^{(1)}, \ldots, \lambda_{k,\ell}^{(P)}]^T  \in \mathbb{C}^{P},
\end{align}
and $\mathbf{G}_{k,\ell}(i) \in \mathbb{C}^{(T-P) \times P}$ is given by
\[
\mathbf{G}_{k,\ell}(i) = 
\begin{bmatrix}
g_{k,\ell}(i-T+P-1) & \cdots & g_{k,\ell}(i-T) \\
\vdots & \ddots & \vdots \\
g_{k,\ell}(i-2) & \cdots & g_{k,\ell}(i-P-1)
\end{bmatrix}.
\]
The least squares estimate of the AR coefficient vector solves
\begin{equation}
\hat{\boldsymbol{\lambda}}_{k,\ell} = \arg\min_{\boldsymbol{\lambda}_{k,\ell}} \|\mathbf{g}_{k,\ell}(i) - \mathbf{G}_{k,\ell}(i)\boldsymbol{\lambda}_{k,\ell}\|^2,
\end{equation}
yielding the closed-form solution
\begin{equation}
 \hat{\boldsymbol{\lambda}}_{k,\ell} = (\mathbf{G}_{k,\ell}^H\mathbf{G}_{k,\ell})^{-1}\mathbf{G}_{k,\ell}^H\mathbf{g}_{k,\ell}.
\end{equation}
With the estimated AR coefficients, the future value of the $\ell$-th component at time $i$ is predicted as
\begin{equation}
\tilde{g}_{k,\ell}(i) = \sum_{p=1}^{P} \hat{\lambda}_{k,\ell}^{(p)} g_{k,\ell}(i-p).
\end{equation}
Collecting all predicted components into a vector
\begin{equation}
\tilde{\mathbf{g}}_k(i) = [\tilde{g}_{k,1}(i), \ldots, \tilde{g}_{k,L_k}(i)]^T,
\end{equation}
Let $\tilde{\mathbf{H}}_k(i) \in \mathbb{C}^{N_{\mathrm{bs}}\times K_{\mathrm{t}}}$ denote the predicted channel matrix, with rows indexing antennas and columns indexing subcarriers. Its column-wise vectorization $\tilde{\mathbf{h}}_k(i)=\operatorname{vec}(\tilde{\mathbf{H}}_k(i))$ is predicted as
\begin{equation}
\tilde{\mathbf{h}}_k(i) = ({\mathbf{C}}_k \odot {\mathbf{B}}_k) \tilde{\mathbf{g}}_k(i).
\end{equation}

\subsection{Space-Time-Frequency Blind Estimation}
In this subsection, we briefly introduce the technique for blindly estimating the symbol, channel, and spatial coding matrices by fitting a generalized PTD model to the received signal tensor in MIMO-OFDM systems. Unlike pilot-based methods that consume resources otherwise used for data transmission, and in contrast to conventional CPD-based approaches that may not explicitly capture the intrinsic structure of space-time-frequency (STF) coding, the PTD framework naturally incorporates such structural information, enabling joint blind estimation in a more structured and potentially more efficient manner.

\subsubsection{Fourth-Order PTD Model}
Recall from \eqref{eq:paratuck_slice} that for a third-order tensor $\boldsymbol{\mathcal{X}} \in \mathbb{C}^{I \times J \times K}$, the PTD model can be expressed in slice-wise form as
\begin{equation}\label{eq:ptd_third}
\boldsymbol{\mathcal{X}}_{:,:,k} = \mathbf{A} \, \mathbf{D}_k^A \, \mathbf{H} \, \mathbf{D}_k^B \, \mathbf{B}^T, \quad k = 1,\dots,K,
\end{equation}
where $\mathbf{A} \in \mathbb{C}^{I \times P}$, $\mathbf{B} \in \mathbb{C}^{J \times Q}$ are factor matrices, $\mathbf{H} \in \mathbb{C}^{P \times Q}$ is an interaction matrix, and $\mathbf{D}_k^A = \operatorname{diag}(\mathbf{c}_k^A) \in \mathbb{C}^{P \times P}$, $\mathbf{D}_k^B = \operatorname{diag}(\mathbf{c}_k^B) \in \mathbb{C}^{Q \times Q}$ are diagonal matrices constructed from the $k$-th rows of $\mathbf{C}^A \in \mathbb{C}^{K \times P}$ and $\mathbf{C}^B \in \mathbb{C}^{K \times Q}$, respectively.

To capture the full structure of MIMO-OFDM transmissions, we consider a fourth-order generalization of the PTD model. Let $\boldsymbol{\mathcal{X}} \in \mathbb{C}^{I_1 \times I_2 \times I_3 \times I_4}$ be a fourth-order tensor. The generalized fourth-order PTD model is defined in scalar form as \cite{de2013space}
\begin{equation}\label{eq:ptd_fourth_scalar}
x_{i_1,i_2,i_3,i_4} = \sum_{m=1}^{M} \sum_{r=1}^{R} a_{i_1,i_2,m} \, b_{i_3,r} \, g_{m,r} \, c_{i_1,i_4,m}^{(A)} \, c_{i_1,i_4,r}^{(B)},
\end{equation}
where $\boldsymbol{\mathcal{A}} \in \mathbb{C}^{I_1 \times I_2 \times M}$, $\mathbf{B} \in \mathbb{C}^{I_3 \times R}$, $\mathbf{G} \in \mathbb{C}^{M \times R}$, $\boldsymbol{\mathcal{C}}^{(A)} \in \mathbb{C}^{I_1 \times I_4 \times M}$, and $\boldsymbol{\mathcal{C}}^{(B)} \in \mathbb{C}^{I_1 \times I_4 \times R}$ are the factor tensors and matrices. This representation extends the third-order PTD by replacing the first factor matrix with a third-order tensor and allowing both interaction tensors to depend jointly on the first and fourth indices.

Eq. \eqref{eq:ptd_fourth_scalar} can be equivalently rewritten by grouping terms. Observing that the summation over $m$ and $r$ can be rearranged, we obtain
\begin{equation}\label{eq:ptd_fourth_grouped}
x_{i_1,i_2,i_3,i_4} = \sum_{r=1}^{R} \left( \sum_{m=1}^{M} a_{i_1,i_2,m} \, c_{i_1,i_4,m}^{(A)} \, g_{m,r} \right) c_{i_1,i_4,r}^{(B)} b_{i_3,r}.
\end{equation}
Let $\mathbf{A}_{i_1,i_2} \in \mathbb{C}^{1 \times M}$ denote the vector obtained by fixing the first two indices of $\boldsymbol{\mathcal{A}}$, and let $\mathbf{c}_{i_1,i_4}^{(A)} \in \mathbb{C}^{M}$, $\mathbf{c}_{i_1,i_4}^{(B)} \in \mathbb{C}^{R}$ denote the column vectors extracted from $\boldsymbol{\mathcal{C}}^{(A)}$ and $\boldsymbol{\mathcal{C}}^{(B)}$ by fixing their first two indices to $(i_1,i_4)$. We can then express \eqref{eq:ptd_fourth_grouped} in matrix form as
\begin{equation}\label{eq:ptd_fourth_matrix}
x_{i_1,i_2,i_3,i_4} = \mathbf{A}_{i_1,i_2} \left[ \operatorname{diag}(\mathbf{c}_{i_1,i_4}^{(A)}) \, \mathbf{G} \, \operatorname{diag}(\mathbf{c}_{i_1,i_4}^{(B)}) \right] \mathbf{b}_{i_3}^T,
\end{equation}
where $\mathbf{b}_{i_3} \in \mathbb{C}^{1 \times R}$ denotes the $i_3$-th row of $\mathbf{B}$.

Now define $\mathbf{X}_{i_1,i_4} \in \mathbb{C}^{I_2 \times I_3}$ as the matrix slice obtained by fixing the first and fourth dimensions of $\boldsymbol{\mathcal{X}}$, i.e.,
\begin{equation}\label{eq:slice_definition}
[\mathbf{X}_{i_1,i_4}]_{i_2,i_3} = x_{i_1,i_2,i_3,i_4}.
\end{equation}
Varying the indices $i_2$ and $i_3$ while keeping $i_1$ and $i_4$ fixed in \eqref{eq:ptd_fourth_matrix} yields the following expression for the matrix slice:
\begin{equation}\label{eq:ptd_slice_general}
\mathbf{X}_{i_1,i_4} = \mathbf{A}_{i_1,:,:} \left[ \operatorname{diag}(\mathbf{c}_{i_1,i_4}^{(A)}) \, \mathbf{G} \, \operatorname{diag}(\mathbf{c}_{i_1,i_4}^{(B)}) \right] \mathbf{B}^T,
\end{equation}
where $\mathbf{A}_{i_1,:,:} \in \mathbb{C}^{I_2 \times M}$ is the matrix obtained by fixing the first index of $\boldsymbol{\mathcal{A}}$. This slice-wise representation reveals that for each pair $(i_1,i_4)$, the corresponding matrix slice factorizes as a product of a factor extracted from $\boldsymbol{\mathcal{A}}$, a core matrix modulated by diagonal weightings, and a factor from $\mathbf{B}$.

\subsubsection{Space-Time-Frequency Coding Structure}
We now demonstrate how the received signal in a MIMO-OFDM system equipped with space-time-frequency coding conforms exactly to the fourth-order PTD model described above. Consider a point-to-point MIMO-OFDM system with $N_t$ transmit antennas, $N_r$ receive antennas, $F$ subcarriers, and $T$ time blocks. During each time block, $N$ symbol periods are transmitted. The transmitter employs $R$ independent data streams, which are spatially coded by a matrix $\mathbf{W} \in \mathbb{C}^{N_t \times R}$, assumed to be a full rank semi-unitary Vandermonde matrix with distinct generators to ensure identifiability\cite{de2009space}.

For each subcarrier $f = 1,\dots,F$ and time block $p = 1,\dots,T$, two binary allocation vectors $\mathbf{c}_{f,p}^{(r)} \in \{0,1\}^{N_t}$ and $\mathbf{c}_{f,p}^{(s)} \in \{0,1\}^{R}$ determine which transmit antennas and which data streams are active, respectively. These vectors implement a flexible resource allocation strategy that can, for instance, activate different subsets of antennas across frequency and time to exploit diversity. The coded signal transmitted on the $f$-th subcarrier, $p$-th time block, $m$-th transmit antenna, and $n$-th symbol period is given by
\begin{equation}\label{eq:coded_signal}
u_{f,m,n,p} = \sum_{r=1}^{R} w_{m,r} \, s_{n,r} \, c_{f,p,m}^{(r)} \, c_{f,p,r}^{(s)},
\end{equation}
where $w_{m,r}$ denotes the $(m,r)$-th entry of $\mathbf{W}$, and $s_{n,r}$ is the $(n,r)$-th entry of the symbol matrix $\mathbf{S} \in \mathbb{C}^{N \times R}$.

For each resource block $(f,p)$, define the matrix $\mathbf{U}_{f,p} \in \mathbb{C}^{N_t \times N}$ with entries $[\mathbf{U}_{f,p}]_{m,n} = u_{f,m,n,p}$. Then \eqref{eq:coded_signal} can be rewritten in compact matrix form as
\begin{equation}\label{eq:transmitted_matrix}
\mathbf{U}_{f,p} = \operatorname{diag}(\mathbf{c}_{f,p}^{(r)}) \, \mathbf{W} \, \operatorname{diag}(\mathbf{c}_{f,p}^{(s)}) \, \mathbf{S}^T.
\end{equation}
This expression clearly separates the spatial coding matrix $\mathbf{W}$, the allocation vectors, and the symbol matrix.

The MIMO-OFDM channel is assumed to be frequency-selective but time-invariant over the $T$ blocks. For each subcarrier $f$, the channel matrix $\mathbf{H}_f \in \mathbb{C}^{N_r \times N_t}$ contains the complex gains between all transmit and receive antennas. Under the assumption of no inter-carrier interference, the received signal matrix $\mathbf{X}_{f,p} \in \mathbb{C}^{N_r \times N}$ for the $(f,p)$-th resource block is
\begin{equation}\label{eq:received_matrix}
\mathbf{X}_{f,p} = \mathbf{H}_f \, \mathbf{U}_{f,p} = \mathbf{H}_f \left[ \operatorname{diag}(\mathbf{c}_{f,p}^{(r)}) \, \mathbf{W} \, \operatorname{diag}(\mathbf{c}_{f,p}^{(s)}) \right] \mathbf{S}^T.
\end{equation}
In element-wise form, the $(k,n)$-th entry of $\mathbf{X}_{f,p}$ reads
\begin{equation}\label{eq:received_element}
x_{f,k,n,p} = \sum_{m=1}^{N_t} \sum_{r=1}^{R} [\mathbf{H}_f]_{k,m} \, w_{m,r} \, s_{n,r} \, c_{f,p,m}^{(r)} \, c_{f,p,r}^{(s)},
\end{equation}
where $k = 1,\dots,N_r$ are the receive antenna indices.

To establish the connection with the fourth-order PTD model, we first map the abstract dimensions of \eqref{eq:ptd_fourth_scalar} to the physical dimensions of the MIMO-OFDM system by
\begin{equation}\label{eq:dimension_mapping}
(I_1, I_2, I_3, I_4, M, R) \longmapsto (F, N_r, N, T, N_t, R).
\end{equation}
Under this mapping, the factor tensors and matrices in the PTD model acquire concrete physical interpretations, i.e.,
\begin{itemize}
    \item $\boldsymbol{\mathcal{A}} \in \mathbb{C}^{I_1 \times I_2 \times M}$ becomes the channel tensor $\boldsymbol{\mathcal{H}} \in \mathbb{C}^{F \times N_r \times N_t}$, where $[\boldsymbol{\mathcal{H}}]_{f,k,m} = [\mathbf{H}_f]_{k,m}$.
    \item $\mathbf{B} \in \mathbb{C}^{I_3 \times R}$ becomes the symbol matrix $\mathbf{S} \in \mathbb{C}^{N \times R}$.
    \item $\mathbf{G} \in \mathbb{C}^{M \times R}$ becomes the spatial coding matrix $\mathbf{W} \in \mathbb{C}^{N_t \times R}$.
    \item $\boldsymbol{\mathcal{C}}^{(A)} \in \mathbb{C}^{I_1 \times I_4 \times M}$ becomes the allocation tensor $\boldsymbol{\mathcal{C}}^{(r)} \in \mathbb{C}^{F \times T \times N_t}$, with entries $[\boldsymbol{\mathcal{C}}^{(r)}]_{f,p,m} = c_{f,p,m}^{(r)}$.
    \item $\boldsymbol{\mathcal{C}}^{(B)} \in \mathbb{C}^{I_1 \times I_4 \times R}$ becomes the allocation tensor $\boldsymbol{\mathcal{C}}^{(s)} \in \mathbb{C}^{F \times T \times R}$, with entries $[\boldsymbol{\mathcal{C}}^{(s)}]_{f,p,r} = c_{f,p,r}^{(s)}$.
\end{itemize}
More precisely, for each frequency-time pair $(f,p)$, the allocation vectors $\mathbf{c}_{f,p}^{(r)}$ and $\mathbf{c}_{f,p}^{(s)}$ collect the entries of the corresponding third-mode fibers of $\boldsymbol{\mathcal{C}}^{(r)}$ and $\boldsymbol{\mathcal{C}}^{(s)}$, respectively. Comparing \eqref{eq:received_element} with the generalized PTD model in \eqref{eq:ptd_fourth_scalar} and using the dimension mapping above, we confirm the exact correspondence by
\begin{align}
a_{i_1,i_2,m} &\longleftrightarrow [\mathbf{H}_f]_{k,m}, \\
b_{i_3,r} &\longleftrightarrow s_{n,r}, \\
g_{m,r} &\longleftrightarrow w_{m,r}, \\
c_{i_1,i_4,m}^{(A)} &\longleftrightarrow c_{f,p,m}^{(r)}, \\
c_{i_1,i_4,r}^{(B)} &\longleftrightarrow c_{f,p,r}^{(s)}.
\end{align}
Thus, the received signal tensor $\boldsymbol{\mathcal{X}} \in \mathbb{C}^{F \times N_r \times N \times T}$ exactly follows the fourth-order PTD model. This structural alignment enables the application of tensor decomposition techniques for blind estimation, where the unknown factors $\mathbf{S}$ (symbols), $\boldsymbol{\mathcal{H}}$ (channel), and $\mathbf{W}$ (spatial coding) can be recovered by fitting the PTD model to the observed data without requiring pilot symbols. The allocation tensors $\boldsymbol{\mathcal{C}}^{(r)}$ and $\boldsymbol{\mathcal{C}}^{(s)}$ are known at the receiver by design, serving as side information that facilitates the decomposition and ensures identifiability under mild conditions.

\subsubsection{Blind Estimation by PTD}
The previous subsections have established that the received signal tensor $\boldsymbol{\mathcal{X}} \in \mathbb{C}^{F \times N_r \times N \times T}$ in the proposed STF-MIMO system conforms exactly to the fourth-order PTD model. Specifically, as shown in \eqref{eq:received_element} and the correspondences that follow, the received signal admits the factorization
\begin{equation}
\begin{aligned}
x_{f,k,n,p} = \sum_{m=1}^{N_t} \sum_{r=1}^{R} &[\boldsymbol{\mathcal{H}}]_{f,k,m} \, [\mathbf{S}]_{n,r} \, [\mathbf{W}]_{m,r} \\
&\qquad \quad \times [\boldsymbol{\mathcal{C}}^{(r)}]_{f,p,m} \, [\boldsymbol{\mathcal{C}}^{(s)}]_{f,p,r},   
\end{aligned}
\end{equation}
where $\boldsymbol{\mathcal{H}}$, $\mathbf{S}$, and $\mathbf{W}$ are the unknown channel, symbol, and spatial coding matrices to be estimated, while $\boldsymbol{\mathcal{C}}^{(r)}$ and $\boldsymbol{\mathcal{C}}^{(s)}$ are known allocation tensors that encode the resource mapping across subcarriers and time blocks.

This structural alignment implies that the problem of jointly recovering the symbol, channel, and spatial coding matrices can be reformulated as fitting the PTD model to the observed noisy received tensor. In other words, given the known allocation tensors $\boldsymbol{\mathcal{C}}^{(r)}$ and $\boldsymbol{\mathcal{C}}^{(s)}$, we seek estimates $(\hat{\boldsymbol{\mathcal{H}}}, \hat{\mathbf{S}}, \hat{\mathbf{W}})$ that minimize the discrepancy between the model and the observations. A fundamental prerequisite for any blind estimation approach is the identifiability of the unknown factors from the observed data. As established in \cite{stegeman2010uniqueness}, the PTD model admits a transformation into a constrained PARAFAC (CONFAC) model by fixing the frequency dimension. Leveraging this connection, sufficient conditions for the essential uniqueness of the symbol and channel matrices can be derived\cite{de2013space}. Given that the identifiability conditions are satisfied, the unknown factors can be recovered by PTD algorithms. 

Specifically, the well-known ALS algorithm can be employed to iteratively update each factor while fixing the others, exploiting the closed-form least squares solutions derived from the matrix unfoldings of the received tensor\cite{comon2009tensor}. Alternatively, the Levenberg–Marquardt (LM) algorithm \cite{ranganathan2004levenberg} can be utilized to achieve faster convergence and improved robustness against ill-conditioning\cite{de2013space}. For the space-time-frequency MIMO-OFDM system, a PTD-based LM receiver can be formulated to jointly estimate the symbol, channel, and spatial coding matrices in a fully blind manner, eliminating the need for pilot symbols and thereby enhancing spectral efficiency.

\subsection{Precoding Compression}
In MIMO-OFDM systems, precoding plays a pivotal role in enabling spatial multiplexing and beamforming gains by adapting transmissions to the channel conditions. The precoding information inherently exhibits a multidimensional structure, which naturally lends itself to representation as a higher-order tensor. However, the deployment of precoding in practical systems faces two fundamental bottlenecks that arise from the need to convey this high-dimensional information across constrained interfaces. The following subsections examine these two application scenarios in detail, highlighting how tensor-based compression can address the distinct constraints imposed by downlink codebook feedback in Frequency Division Duplex (FDD) systems and fronthaul transmission in time-division duplex (TDD) system architectures.

\subsubsection{Precoding Codebook in FDD}
In FDD MIMO-OFDM systems, the fundamental challenge for downlink transmission lies in the acquisition of channel state information (CSI) at the transmitter (CSIT). Due to the lack of channel reciprocity caused by frequency band asymmetry, the BS cannot directly estimate the downlink channel from uplink pilots. Consequently, the prevailing approach requires the user equipment (UE) to estimate the downlink channel, quantize this high-dimensional information, and feed it back to the BS via a limited-capacity feedback link\cite{ningcodebookwide}. To address this bottleneck, precoding matrix indicators (PMIs), also known as the precoding codebook, have been adopted as a pragmatic solution in 5G systems\cite{PMIning}. Instead of explicit CSI feedback, the UEs determine an effective precoding vector from a predefined codebook and feed back its corresponding indices. For example, the expression of the Enhanced Type II Regular Codebook for Predicted PMI in the 3GPP protocol is given by \eqref{R18} at the top of this page \cite{38.214}. In this codebook expression, several fundamental components constitute the precoding vector ${\bf{w}}^l_t$ on the $l$-th layer and the $t$-th subband. 
\begin{figure*}[ht]
\centering
\begin{align}\label{R18}
{\bf{w}}^l_{q_1,q_2,n_1,n_2,n_{3,l},n_{4,l},p^{(1)}_l,p^{(2)}_l,\varphi_l,t,\iota}
&=\frac{1}{\sqrt{N_1N_2\gamma_{t,\iota,l}}}
\begin{bmatrix}
\sum^{L-1}_{i=0}{\bf{v}}_{m_1^{(i)}m_2^{(i)}}p^{(1)}_{l,0}\sum^{M_v-1}_{f=0}y^{(f)}_{t,l}\sum^{Q-1}_{\tau=0}z^{(\tau)}_{\iota,l}p^{(2)}_{l,i,f,\tau}\varphi_{l,i,f,\tau}\\
\sum^{L-1}_{i=0}{\bf{v}}_{m_1^{(i)}m_2^{(i)}}p^{(1)}_{l,1}\sum^{M_v-1}_{f=0}y^{(f)}_{t,l}\sum^{Q-1}_{\tau=0}z^{(\tau)}_{\iota,l}p^{(2)}_{l,i+L,f,\tau}\varphi_{l,i+L,f,\tau}
\end{bmatrix}.
\end{align}
\end{figure*}

The spatial beam ${\bf{v}}_{m_1^{(i)}m_2^{(i)}}$ represents the $i$-th selected two-dimensional DFT beam from the $N_1O_1 \times N_2O_2$ oversampled grid, which is given by
\begin{equation}
{\bf{v}}_{m_1,m_2}=\left[ {\bf{u}}_{m_2},\; e^{j\frac{2\pi m_1}{O_1N_1}}{\bf{u}}_{m_2},\;\cdots, \;e^{j\frac{2\pi m_1(N_1-1)}{O_1N_1}}{\bf{u}}_{m_2} \right]^T,
\end{equation}
where $N_1$ and $N_2$ represent the number of antenna ports in the horizontal and vertical dimensions, respectively, while $O_1$ and $O_2$ denote the oversampling factors in the corresponding dimensions. The indices $m_1^{(i)}\in\{0,1,\ldots,N_1O_1-1\}$ and $m_2^{(i)}\in\{0,1,\ldots,N_2O_2-1\}$ denote the indices of the $i$-th selected beam in the horizontal and vertical dimensions, respectively. The vector ${\bf{u}}_{m_2}$ is defined as
\begin{equation}
{\bf{u}}_{m_2}=\left[ 1, \; e^{j\frac{2\pi m_2}{O_2N_2}},\; \cdots,\; e^{j\frac{2\pi m_2(N_2-1)}{O_2N_2}}\right].
\end{equation}
The parameter $L$ indicates the total number of selected spatial beams per polarization, with $i=0,1,\ldots,L-1$ indexing these beams. The codebook supports up to $v=4$ layers, where $l=1,2,3,4$ denotes the layer index.

The element of spectral basis $y_{t,l}^{(f)}$ captures the frequency-domain variations across subbands and is expressed as
\begin{equation}\label{spectral_basis}
y_{t,l}^{(f)} = e^{j\frac{2\pi t n_{3,l}^{(f)}}{N_3}},\quad t=0,1,\ldots,N_3-1,
\end{equation}
where $t$ represents the frequency domain index of the reported precoding matrix, $N_3$ denotes the total number of available taps in the delay domain (i.e., the number of frequency-domain subbands or reporting units), and $n_{3,l}^{(f)}\in\{0,1,\ldots,N_3-1\}$ indicates the index of the $f$-th selected tap for layer $l$. The parameter $M_v$ represents the total number of selected taps in the delay domain, with $f=0,1,\ldots,M_v-1$ indexing these taps. The complete spectral basis vector can be written in DFT form as
\begin{equation}
{\bf{y}}_f = \left[ 1,\; e^{j\frac{2\pi n_{3,l}^{(f)}}{N_3}},\; \ldots,\; e^{j\frac{2\pi (N_3-1)n_{3,l}^{(f)}}{N_3}} \right]^T.
\end{equation}

The element of temporal basis $z_{\iota,l}^{(\tau)}$ characterizes the time-domain variations across different time intervals, i.e.,
\begin{equation}\label{temporal_basis}
z_{\iota,l}^{(\tau)} = e^{j\frac{2\pi \iota n_{4,l}^{(\tau)}}{N_4}},\quad \iota=0,1,\ldots,N_4-1,
\end{equation}
where $\iota$ denotes the time-domain index of the reported precoding matrix, $N_4$ represents the number of consecutive time intervals considered in the time domain, and $n_{4,l}^{(\tau)}\in\{0,1,\ldots,N_4-1\}$ indicates the index of the $\tau$-th selected shift for layer $l$.  The complete temporal basis vector can also be expressed as a DFT vector
\begin{equation}
{\bf{z}}_{\tau} = \left[ 1,\; e^{j\frac{2\pi n_{4,l}^{(\tau)}}{N_4}},\; \ldots,\; e^{j\frac{2\pi (N_4-1)n_{4,l}^{(\tau)}}{N_4}} \right]^T.
\end{equation}
The amplitude coefficients $p_{l,0}^{(1)}$ and $p_{l,1}^{(1)}$ represent the wideband beam amplitudes for the two polarization directions, where $p_{l,0}^{(1)}$ corresponds to the first polarization and $p_{l,1}^{(1)}$ to the second. These coefficients are common across all selected beams within the same polarization. The coefficient $p_{l,i,f,\tau}^{(2)}$ denotes the subband amplitude coefficient associated with the $i$-th beam, $f$-th delay tap, and $\tau$-th Doppler shift for layer $l$, while $\varphi_{l,i,f,\tau}$ represents the corresponding phase coefficient. The normalization factor $\gamma_{t,\iota,l}$ ensures that the precoding vector has unit power and is defined as
\[
\gamma_{t,\iota,l}=\sum^{2L-1}_{i=0}\left(p_{l,\lfloor i/L\rfloor}^{(1)}\right)^2\left|\sum^{M_v-1}_{f=0}y^{(f)}_{t,l}\sum^{Q-1}_{\tau=0}z^{(\tau)}_{\iota,l}p^{(2)}_{l,i,f,\tau}\varphi_{l,i,f,\tau}\right|^2 .
\]
Note that the summation index $i$ runs from $0$ to $2L-1$, covering both polarizations, and $\lfloor i/L\rfloor$ takes the value $0$ for $i=0,\ldots,L-1$ (first polarization) and $1$ for $i=L,\ldots,2L-1$ (second polarization), correctly mapping to the wideband amplitude coefficients $p_{l,0}^{(1)}$ and $p_{l,1}^{(1)}$, respectively.

In PMI feedback, the UE only reports the indices along with quantized amplitudes and phases, thereby avoiding the transmission of high-dimensional precoding vectors.  Despite the seemingly complex formulation of the above codebook in the 3GPP protocol, \emph{its underlying mathematical structure can be elegantly interpreted through the lens of tensor decomposition}. Specifically, the precoding matrices across spatial, frequency, and temporal dimensions naturally form a three-dimensional tensor, and the codebook design essentially implements a TKD. To establish this connection, we first define the basis matrices in each domain.

The spatial domain employs oversampled DFT beams to capture the angular characteristics of the channel across channel state information reference signal (CSI-RS) ports. The full spatial basis matrix ${\bf{W}}_s \in \mathbb{C}^{P_{\text{CSI-RS}} \times P_{\text{CSI-RS}}}$ spans the complete space of $P_{\text{CSI-RS}}$ CSI-RS ports,\footnote{CSI-RS ports are logical antenna ports used for downlink channel measurement in 5G. Their number is typically smaller than the number of physical antenna ports. Interested readers are referred to Section III.B in \cite{PMIning}.} where $P_{\text{CSI-RS}} = 2N_1N_2$ accounts for dual polarization. For the regular codebook, this matrix takes the block-diagonal form
\begin{equation}
{\bf{W}}_s = \begin{bmatrix} {\bar{\bf{V}}_s} & {\bf{0}} \\ {\bf{0}} & {\bar{\bf{V}}_s} \end{bmatrix},
\end{equation}
where ${\bar{\bf{V}}_s} \in \mathbb{C}^{N_1N_2 \times N_1N_2}$ is the orthogonal DFT matrix obtained after selecting the oversampling factors $q_1$ and $q_2$, with each column given by 
\begin{equation}
{\bar{\bf{V}} _s} = \left[ {{{\bar{\bf{v}} }_{0,0}},{{\bar{\bf{v}} }_{0,1}}, \cdots {{\bar{\bf{v}} }_{{N_1} - 1,{N_2} - 1}}} \right],    
\end{equation}
where
\begin{equation}
{\bar{\bf{v}} _{i,j}} = {{\bf{v}}_{i{O_1} + {q_1},j{O_2} + {q_2}}},  
\end{equation}
for $i=0,\ldots,N_1-1$ and $j=0,\ldots,N_2-1$. The effective spatial basis matrix ${\hat{\bf{W}}_s} \in \mathbb{C}^{P_{\text{CSI-RS}} \times 2L}$ selects only $L$ beams per polarization from the full basis set, yielding
\begin{equation}
{\hat{\bf{W}}_s} = \begin{bmatrix} {\hat{\bf{V}}_s} & {\bf{0}} \\ {\bf{0}} & {\hat{\bf{V}}_s} \end{bmatrix},
\end{equation}
where 
\begin{equation}
{\hat{\bf{V}}_s} = [{\bf{v}}_{m_1^{(0)},m_2^{(0)}}, \ldots, {\bf{v}}_{m_1^{(L-1)},m_2^{(L-1)}}].
\end{equation}

The frequency domain bases capture the delay-domain characteristics of the channel across $N_3$ subbands. The full frequency basis matrix ${\bf{W}}_f \in \mathbb{C}^{N_3 \times N_3}$ consists of $N_3$ orthogonal DFT vectors as
\begin{equation}
{\bf{W}}_f = [{\bar{\bf{y}}}_0, {\bar{\bf{y}}}_1, \ldots, {\bar{\bf{y}}}_{N_3-1}],
\end{equation}
with each column defined as 
\begin{equation}
  {\bar{\bf{y}}}_n = [1, e^{j\frac{2\pi n}{N_3}}, \ldots, e^{j\frac{2\pi (N_3-1)n}{N_3}}]^T,  
\end{equation}
for $n=0,1,\ldots,N_3-1$. The effective frequency basis matrix ${\hat{\bf{W}}_f} \in \mathbb{C}^{N_3 \times M_v}$ selects $M_v$ dominant delay taps, taking the form of
\begin{equation}
{\hat{\bf{W}}_f} = [{\bf{y}}_0, {\bf{y}}_1, \ldots, {\bf{y}}_{M_v-1}],\;\; {\bf{y}}_n = {\bar{\bf{y}}}_{n_{3,l}^{(n)}},
\end{equation}
where each selected tap is determined by indices $n_{3,l}^{(n)}$.

The temporal domain bases characterize the variations across $N_4$ consecutive time intervals in the  Doppler domain. The full temporal basis matrix ${\bf{W}}_t \in \mathbb{C}^{N_4 \times N_4}$ comprises $N_4$ orthogonal DFT vectors as
\begin{equation}
{\bf{W}}_t = [{\bar{\bf{z}}}_0, {\bar{\bf{z}}}_1, \ldots, {\bar{\bf{z}}}_{N_4-1}],
\end{equation}
with each column given by
\begin{equation}
 {\bar{\bf{z}}}_n = [1, e^{j\frac{2\pi n}{N_4}}, \ldots, e^{j\frac{2\pi (N_4-1)n}{N_4}}]^T,   
\end{equation}
for $n=0,1,\ldots,N_4-1$. The effective temporal basis matrix ${\hat{\bf{W}}_t} \in \mathbb{C}^{N_4 \times Q}$ selects $Q=2$ Doppler shifts, expressed as
\begin{equation}
{\hat{\bf{W}}_t} = [{\bf{z}}_0, {\bf{z}}_1, \ldots, {\bf{z}}_{Q-1}],\;\;\;{\bf{z}}_n = {\bar{\bf{z}}}_{n_{4,l}^{(n)}},
\end{equation}
where each selected shift is determined by indices $n_{4,l}^{(n)}$.

With the above basis definitions, the unnormalized codebook admits a compact TKD representation. For a fixed layer $l$, let $\widetilde{\mathcal{W}} \in \mathbb{C}^{P_{\text{CSI-RS}} \times N_3 \times N_4}$ collect the precoding vectors before applying the normalization factor in \eqref{R18}, over all ports, subbands, and slot intervals. Then, the unnormalized tensor admits the TKD form
\begin{equation}\label{tkd_representation}
\widetilde{\mathcal{W}} = \mathcal{G} \times_1 {\hat{\bf{W}}_s} \times_2 {\hat{\bf{W}}_f} \times_3 {\hat{\bf{W}}_t},
\end{equation}
where the core tensor $\mathcal{G} \in \mathbb{C}^{2L \times M_v \times Q}$ captures all the reported magnitudes and phases, with its elements given by
\begin{equation}
\mathcal{G}(i, f, \tau) = p_{l,\lfloor i/L\rfloor}^{(1)} \cdot p_{l,i,f,\tau}^{(2)} \cdot \varphi_{l,i,f,\tau},
\end{equation}
for $i=0,\ldots,2L-1$, $f=0,\ldots,M_v-1$, and $\tau=0,\ldots,Q-1$. Here, $p_{l,\lfloor i/L\rfloor}^{(1)}$ represents the wideband amplitude coefficient for the corresponding polarization, $p_{l,i,f,\tau}^{(2)}$ denotes the subband amplitude coefficient, and $\varphi_{l,i,f,\tau}$ is the phase coefficient. Alternatively, using the full basis matrices, the same tensor can be expressed as
\begin{equation}\label{tkd_full}
\widetilde{\mathcal{W}} = \mathcal{G}_{\text{PMI}} \times_1 {\bf{W}}_s \times_2 {\bf{W}}_f \times_3 {\bf{W}}_t,
\end{equation}
where $\mathcal{G}_{\text{PMI}} \in \mathbb{C}^{P_{\text{CSI-RS}} \times N_3 \times N_4}$ is a sparse core tensor that contains non-zero values only at the positions corresponding to the selected beams, taps, and shifts.\footnote{This TKD interpretation reveals that the Enhanced Type II Regular Codebook fundamentally operates by projecting the high-dimensional precoding tensor onto lower-dimensional subspaces in each domain: $2L$ spatial beams, $M_v$ frequency-domain taps, and $Q$ temporal-domain shifts. The core tensor $\mathcal{G}$ contains all the information that needs to be reported, while the factor matrices are predefined in the protocol, achieving significant compression compared to the full $P_{\text{CSI-RS}} \times N_3 \times N_4$ precoding tensor.} The normalized precoding tensor $\mathcal{W}$ is obtained by applying the normalization in \eqref{R18} to each port-domain vector:
\begin{equation}
\mathcal{W}_{:,t,\iota}
=\frac{\widetilde{\mathcal{W}}_{:,t,\iota}}
{\sqrt{N_1N_2\gamma_{t,\iota,l}}}.
\end{equation}
Thus, \eqref{R18} consists of the TKD synthesis in \eqref{tkd_representation} or \eqref{tkd_full}, followed by normalization for each subband and slot interval. Since the normalization factor depends jointly on $t$ and $\iota$, the normalized tensor does not, in general, retain the same selected Tucker bases and low-dimensional core.

\subsubsection{Fronthaul Feedback in TDD}

In TDD systems, the BS can leverage channel reciprocity to estimate the uplink channel from sounding reference signals (SRS) and compute the downlink precoding matrices directly at the baseband unit (BBU)\cite{bbu}. However, this advantage introduces a different but equally critical challenge in the context of modern BS architectures, where the BBU and remote radio units (RRUs) are physically separated and interconnected via an optical fronthaul link based on eCPRI\cite{perez20195g}. The beamforming precoders calculated at the BBU must be transported across this capacity-limited fronthaul interface to the RRUs, where they are applied to the user data signals for actual over-the-air transmission. 
This requires fronthaul quantization and one option is to use a scalar codebook for each precoder entry, and fine-tune the quantization to enhance interference suppression \cite{Khorsandmanesh2023a}.
However, the precoding matrices across different OFDM subbands, time intervals, and data-stream layers naturally exhibit a tensor structure, suggesting that tensor decomposition can provide an effective framework for compressing this precoder as a whole prior to fronthaul transmission, thereby alleviating interface congestion while preserving beamforming performance.

Consider the downlink of a multi-user MIMO system with $P$ users, $K_{\mathrm{t}}$ subcarriers, a base station equipped with $N_{\mathrm{bs}}$ antennas, and each user equipped with $N_{\mathrm{ue}}$ antennas. Assuming no inter-carrier interference, the received signal $\mathbf{y}_p[j] \in \mathbb{C}^{N_{\mathrm{ue}}}$ for the $p$-th user on the $j$-th subcarrier ($j = 1,\dots,K_{\mathrm{t}}$) is given by
\begin{equation}
\mathbf{y}_p[j] = \sum_{i=1}^{P} \mathbf{H}_p[j]\mathbf{W}_i[j]\mathbf{s}_i[j] + \mathbf{n}_p[j],
\end{equation}
where $\mathbf{H}_p[j] \in \mathbb{C}^{N_{\mathrm{ue}} \times N_{\mathrm{bs}}}$ denotes the channel matrix from the BS to the $p$-th user on the $j$-th subcarrier, $\mathbf{W}_i[j] \in \mathbb{C}^{N_{\mathrm{bs}} \times r}$ is the precoding matrix for user $i$ that maps the $r$-parallel data streams to the transmit antennas, $\mathbf{s}_i[j] \in \mathbb{C}^r$ represents the data symbol vector for the $i$-th user, and $\mathbf{n}_p[j] \in \mathbb{C}^{N_{\mathrm{ue}}}$ is the additive complex Gaussian noise vector.

For the design of the precoding matrices, we assume that the eigen-based zero-forcing (ZF) beamforming is adopted, which offers a favorable balance between complexity and performance. The first step involves computing the single-user precoders by extracting the dominant eigenmodes of the channel. Let $\mathbf{V}_p[j] \in \mathbb{C}^{N_{\mathrm{bs}} \times r}$ denote the matrix containing the eigenvectors corresponding to the $r$ largest eigenvalues of $\mathbf{H}_p[j]^H\mathbf{H}_p[j]$. These matrices capture the spatial directions that maximize the signal power for each user individually.

To construct the multi-user precoder that manages inter-user interference, one can aggregate the single-user precoders across all users. Define the aggregated matrix for the $j$-th subcarrier as
\begin{equation}
\mathbf{V}[j] = [\mathbf{V}_1[j], \mathbf{V}_2[j], \ldots, \mathbf{V}_P[j]] \in \mathbb{C}^{N_{\mathrm{bs}} \times rP},
\end{equation}
which contains the combined single-user precoding information for all users. Assuming $N_{\mathrm{bs}}\geq rP$ and $\mathbf{V}[j]$ has full column rank, the eigen-based zero forcing (EZF) precoding matrix $\mathbf{W}[j] \in \mathbb{C}^{N_{\mathrm{bs}} \times rP}$ is given by \cite{PMIning}
\begin{equation}\label{ezf1}
\mathbf{W}[j] = \mathbf{V}[j]\left(\mathbf{V}[j]^H\mathbf{V}[j]\right)^{-1}.
\end{equation}
Let $\mathbf{U}_i[j]\in\mathbb{C}^{N_{\mathrm{ue}}\times r}$ contain the left singular vectors paired with $\mathbf{V}_i[j]$, and let $\boldsymbol{\Sigma}_i[j]$ contain the corresponding singular values. With receive combining by $\mathbf{U}_i[j]^H$, the effective channel is $\mathbf{U}_i[j]^H\mathbf{H}_i[j]=\boldsymbol{\Sigma}_i[j]\mathbf{V}_i[j]^H$. Since $\mathbf{V}[j]^H\mathbf{W}[j]=\mathbf{I}_{rP}$, we have $\mathbf{U}_i[j]^H\mathbf{H}_i[j]\mathbf{W}_l[j]=\mathbf{0}$ for $i\neq l$. Thus, EZF eliminates inter-user interference after this receive combining; interference in the discarded receive modes need not vanish.

For notational convenience and to reveal the tensor structure, we reorganize these matrices. The single-user precoders can be arranged into a tensor $\mathcal{V} \in \mathbb{C}^{r \times N_{\mathrm{bs}} \times K_{\mathrm{t}} \times P}$, where the element $(\mathcal{V})_{p,q,j,k}$ corresponds to the $p$-th eigenvector component at the $q$-th antenna, the $j$-th subcarrier, and the $k$-th user. Alternatively, for per-user processing, we define $\mathcal{V}_p \in \mathbb{C}^{r \times N_{\mathrm{bs}} \times K_{\mathrm{t}}}$ as the precoding tensor for user $p$. Similarly, the multi-user precoders form the tensor $\mathcal{W} \in \mathbb{C}^{r \times N_{\mathrm{bs}} \times K_{\mathrm{t}} \times P}$, and the EZF precoding can be expressed in terms of tensor unfoldings, i.e.,
\begin{equation}
\mathcal{W}_{(2)}[j] = \mathcal{V}_{(2)}[j]\left(\mathcal{V}_{(2)}[j]^H \mathcal{V}_{(2)}[j]\right)^{-1}.
\end{equation}

The BBU computes either $\mathcal{V}$ or $\mathcal{W}$ and faces the challenge of transmitting this high-dimensional tensor across the capacity-limited fronthaul link. Direct transmission would require conveying $r \times N_{\mathrm{bs}} \times K_{\mathrm{t}} \times P$ complex values, which becomes prohibitive as system dimensions scale. Let $\mathcal{V}_p \in \mathbb{C}^{r \times N_{\mathrm{bs}} \times K_{\mathrm{t}}}$ be the single-user precoding tensor to be compressed. The sparse TKD (STD) model has been shown to effectively compress the precoding tensor by representing it as the sum of a low-rank component and a sparse residual\cite{ecpri}
\begin{equation}
\mathcal{V}_p = \mathcal{S} + [\mathcal{G}; \mathbf{U}_1, \mathbf{U}_2, \mathbf{U}_3] + \mathcal{E},
\end{equation}
where $\mathcal{S} \in \mathbb{C}^{r \times N_{\mathrm{bs}} \times K_{\mathrm{t}}}$ is a sparse tensor capturing isolated significant coefficients, $\mathcal{G} \in \mathbb{C}^{r_1 \times r_2 \times r_3}$ is a sparse core tensor, $\mathbf{U}_1 \in \mathbb{C}^{r \times r_1}$, $\mathbf{U}_2 \in \mathbb{C}^{N_{\mathrm{bs}} \times r_2}$, $\mathbf{U}_3 \in \mathbb{C}^{K_{\mathrm{t}} \times r_3}$ are column-orthogonal factor matrices satisfying $\mathbf{U}_i^H\mathbf{U}_i = \mathbf{I}$, and $\mathcal{E}$ represents the approximation error. The TKD rank $(r_1, r_2, r_3)$ is chosen such that $r_1 \ll r$, $r_2 \ll N_{\mathrm{bs}}$, $r_3 \ll K_{\mathrm{t}}$, achieving dimensionality reduction.

Then, the STD optimization problem in fronthaul feedback compression is formulated as
\begin{equation}
\begin{aligned}
\min_{\mathcal{G}, \mathbf{U}_1, \mathbf{U}_2, \mathbf{U}_3, \mathcal{S}} &\; \frac{1}{2}\|\mathcal{V}_p - \mathcal{S} - [\mathcal{G}; \mathbf{U}_1, \mathbf{U}_2, \mathbf{U}_3]\|_F^2 \\
\text{s.t.} &\; \mathbf{U}_i^H\mathbf{U}_i = \mathbf{I}, \quad i = 1,2,3, \\
&\; \|\mathcal{G}\|_0 \leq \alpha_1, \quad \|\mathcal{S}\|_0 \leq \alpha_2,
\end{aligned}
\end{equation}
where $\|\cdot\|_0$ denotes the number of non-zero elements, and $\alpha_1, \alpha_2$ are sparsity parameters that control the compression ratio. These parameters are typically set as $\alpha_1 = \lfloor s_1 r_1 r_2 r_3 \rfloor$ and $\alpha_2 = \lfloor s_2 r N_{\mathrm{bs}} K_{\mathrm{t}} \rfloor$, where $s_1, s_2 \in [0,1]$ are the target sparsity ratios for the core tensor and sparse tensor, respectively.

Details of the STD optimization are provided in \cite{ecpri}. The resulting compression ratio achieved by this representation can be quantified as
\begin{equation}
\rho = \frac{s_1 r_1 r_2 r_3 + s_2 r N_{\mathrm{bs}} K_{\mathrm{t}} + r_1 r + r_2 N_{\mathrm{bs}} + r_3 K_{\mathrm{t}}}{r N_{\mathrm{bs}} K_{\mathrm{t}}},
\end{equation}
where the numerator accounts for the non-zero elements in $\mathcal{G}$ and $\mathcal{S}$, plus the parameters required to represent the factor matrices. Further compression of the factor matrices is possible by exploiting their orthogonality structure. The column phases of each factor matrix can be absorbed into the Tucker core: if $\mathbf{U}_n=\widetilde{\mathbf{U}}_n\mathbf{D}_n$, where $\mathbf{D}_n$ is diagonal with unit-modulus entries, replacing $\mathbf{U}_n$ by $\widetilde{\mathbf{U}}_n$ and $\mathcal{G}$ by $\mathcal{G}\times_n\mathbf{D}_n$ preserves the reconstruction, the core sparsity pattern, and its entry magnitudes. We therefore fix the column phases before factor encoding and use $\mathbf{U}\in\mathbb{C}^{n\times r}$ (with $n\geq r$) to denote the resulting semi-unitary representative. It can be parameterized as a product of Givens rotations\cite{givens} as
\begin{equation}
\mathbf{U} = \left(\prod_{p=1}^r \prod_{q=p+1}^n \mathbf{G}_{pq}\right) \bar{\mathbf{I}},
\end{equation}
where $\bar{\mathbf{I}} \in \mathbb{C}^{n \times r}$ is a matrix with ones on the diagonal, and each Givens matrix $\mathbf{G}_{pq}$ is given by
\begin{equation}
\mathbf{G}_{pq}([p,q], [p,q]) = \begin{pmatrix} \cos(\eta_k) & e^{i\theta_k}\sin(\eta_k) \\ -e^{-i\theta_k}\sin(\eta_k) & \cos(\eta_k) \end{pmatrix},
\end{equation}
requiring only two real parameters $\eta_k \in [0,\pi]$ and $\theta_k \in [0,2\pi]$. The factor matrix with fixed column phases can thus be represented using $(2n-r-1)r$ real parameters, and the resulting parameter sequences exhibit partial sparsity that can be exploited through bit-plane coding for additional compression gains\cite{bitplane}. This multi-stage compression approach enables efficient fronthaul transport of precoding information while preserving the fidelity required for subsequent multi-user MIMO transmission.

\subsection{MIMO-ISAC}
ISAC has emerged as one of the key new features of 6G networks, aiming to achieve cooperation and integrated design of communication and sensing functionalities through the sharing of spectrum, hardware resources, and signal waveforms \cite{isac1,isac3,isac4,isac5,isac2}. For MIMO-ISAC systems employing OFDM waveforms, a critical challenge lies in utilizing communication signals themselves for the efficient acquisition of target parameters, such as the angle, delay, and Doppler shift of targets\cite{ruoyu1,isac6,isac7,isac8,isac9}. In this subsection, we introduce a unified method for channel estimation and sensing based on tensor decomposition, highlighting its advantages and promising application prospects within MIMO-ISAC systems.

We consider a massive MIMO-ISAC system where a BS serves a UE while simultaneously sensing $Q$ surrounding targets. The BS is equipped with $N_{\mathrm{bs}}$ transmit antennas and $N_{\mathrm{re}}$ colocated receive antennas, which are spatially well-separated to avoid self-interference from the transmitted signal leakage. The UE is equipped with $N_{\mathrm{ue}}$ antennas. The transmitted signal occupies a wide bandwidth with carrier frequency $f_c$. Let $s_{n_{\mathrm{bs}}}(t)$ denote the baseband signal transmitted from the $n_{\mathrm{bs}}$-th BS antenna. The signal propagates through the environment and is received at both the UE (for communication) and the BS receive array (after reflection from targets, for sensing).

\subsubsection{Communication Channel Model}

For communication, the signal arrives at the UE via $P$ multipath components. The baseband received signal at the $n_{\mathrm{ue}}$-th UE antenna can be characterized by the time-varying frequency-domain channel response. The equivalent time-varying and frequency-selective communication channel matrix is given by
\begin{multline}
\mathbf{H}(t,f)=\sum_{p=1}^{P}\alpha_{p} \mathbf{a}_{\mathrm{ue}}(\theta_p,f)  \mathbf{a}_{\mathrm{bs}}^{T}(\phi_p,f) \\
\times e^{-j2\pi f \tau_p} e^{j2\pi \nu_{p}t}, \label{eq:comm_channel}
\end{multline}
where $\alpha_p$ is the complex baseband path gain of the $p$-th path; $\theta_p$ and $\phi_p$ denote the physical AoA at the UE and AoD from the BS, respectively; $\tau_p$ and $\nu_p$ represent the one-way propagation delay and Doppler shift associated with the $p$-th path; $\mathbf{a}_{\mathrm{bs}}(\phi_p,f) \in \mathbb{C}^{N_{\mathrm{bs}} \times 1}$ and $\mathbf{a}_{\mathrm{ue}}(\theta_p,f) \in \mathbb{C}^{N_{\mathrm{ue}} \times 1}$ are the array steering vectors at the BS and UE, respectively. For a ULA with antenna spacing $d$, the BS steering vector is
\begin{multline}
\mathbf{a}_{\mathrm{bs}}(\phi,f)=\Big[1, e^{-j2\pi (1+\frac{f}{f_c})\frac{d\sin\phi}{\lambda_c}},\ldots, \\
e^{-j2\pi (1+\frac{f}{f_c})\frac{(N_{\mathrm{bs}}-1)d\sin\phi}{\lambda_c}}\Big]^T, \label{eq:steering_bs}
\end{multline}
where $\lambda_c = c/f_c$ is the carrier wavelength. Similarly, the UE steering vector is
\begin{multline}
\mathbf{a}_{\mathrm{ue}}(\theta,f)=\Big[1, e^{-j2\pi (1+\frac{f}{f_c})\frac{d\sin\theta}{\lambda_c}},\ldots, \\
e^{-j2\pi (1+\frac{f}{f_c})\frac{(N_{\mathrm{ue}}-1)d\sin\theta}{\lambda_c}}\Big]^T. \label{eq:steering_ue}
\end{multline}

An important observation from \eqref{eq:steering_bs} and \eqref{eq:steering_ue} is that the steering vectors depend on both the angle and the frequency $f$.  A frequency-independent steering approximation requires the additional phase accumulated over each array aperture to be negligible. For a ULA of aperture $D$ and angle $\theta$, a sufficient condition is $2\pi\max_{f}|f|D|\sin\theta|/c\ll1$, where $c$ is the propagation speed and $f$ is the frequency offset from the carrier. This condition must hold for all relevant transmit and receive arrays and path directions. A small fractional bandwidth $B/f_c$ alone does not guarantee it for large apertures; otherwise, the frequency dependence must be retained. 

\subsubsection{Radar Sensing Channel Model}

For sensing, the BS transmits signals that illuminate the surrounding targets. The echoes reflected by the $Q$ targets are collected by the receive array. After down-conversion, the baseband received signal at the $n_{\mathrm{re}}$-th receive antenna can be modeled, leading to the equivalent sensing channel matrix
\begin{multline}
\mathbf{G}(t,f)=\sum_{q=1}^{Q}\beta_{q}   \mathbf{a}_{\mathrm{re}}(\theta_q,f)  \mathbf{a}_{\mathrm{bs}}^{T}(\phi_q,f) \\
\times e^{-j2\pi f \tau_q} e^{j2\pi \nu_{q} t}, \label{eq:sensing_channel}
\end{multline}
where $\beta_q$ is the complex reflection coefficient of the $q$-th target, proportional to its radar cross section. $\phi_q$ and $\theta_q$ denote the angles of the target relative to the BS transmit and receive arrays, respectively. $\tau_q = 2R_q/c$ is the round-trip time delay corresponding to target range $R_q$. $\nu_q = 2f_c V_q/c$ is the round-trip Doppler shift caused by target radial velocity $V_q$. $\mathbf{a}_{\mathrm{re}}(\theta_q,f) \in \mathbb{C}^{N_{\mathrm{re}} \times 1}$ is the receive array steering vector, defined as
\begin{multline}
\mathbf{a}_{\mathrm{re}}(\theta,f)=\Big[1, e^{-j2\pi (1+\frac{f}{f_c})\frac{d\sin\theta}{\lambda_c}},\ldots, \\
e^{-j2\pi (1+\frac{f}{f_c})\frac{(N_{\mathrm{re}}-1)d\sin\theta}{\lambda_c}}\Big]^T. \label{eq:steering_re}
\end{multline}

Comparing \eqref{eq:comm_channel} and \eqref{eq:sensing_channel}, we observe a striking similarity in their mathematical structure. However, the physical interpretation of these parameters differs between the two functionalities. In the communication channel, $\alpha_p$, $\tau_p$, and $\nu_p$ characterize the propagation paths in the wireless environment, representing path loss, one-way delay, and one-way Doppler. In the sensing channel, $\beta_q$, $\tau_q$, and $\nu_q$ describe the targets themselves, representing reflection intensity, round-trip delay, and round-trip Doppler. Despite these differences, the common mathematical foundation enables a unified signal processing framework for parameter estimation, as the same transmitted signals can be used to extract both sets of parameters.

\subsubsection{Unified Tensor Formulation for MIMO-ISAC}
 Let $M$ OFDM symbols and $K_{\mathrm{t}}$ subcarriers be dedicated to training. The transmitted signal for the $m$-th symbol at the $k$-th subcarrier from the BS during training is structured as $\mathbf{s}_{m,k} = \mathbf{p}_m x_k$, where $\mathbf{p}_m \in \mathbb{C}^{N_{\mathrm{bs}} \times 1}$ is a training precoder that varies across symbols, and $x_k \in \mathbb{C}$ is a pilot symbol satisfying $|x_k|^2 = 1$ that is common across symbols.

We assume that the CP is sufficiently long to cover the relevant delay spread, that Doppler-induced inter-carrier interference (ICI) is negligible, and that the array narrowband condition stated above holds. Thus, the steering vectors can be evaluated at the carrier frequency while retaining the symbol-to-symbol Doppler phase. At the BS receiver, after down-conversion, CP removal, and DFT, the echo signal at the $k$-th subcarrier of the $m$-th OFDM symbol is
\begin{equation}
\overline{\mathbf{y}}_{m,k} = \mathbf{G}_{m,k} \mathbf{s}_{m,k} + \overline{\mathbf{n}}_{m,k} \in \mathbb{C}^{N_{\mathrm{re}} \times 1}, \label{eq:echo_raw}
\end{equation}
where $\mathbf{G}_{m,k} = \mathbf{G}(t,f)|_{t=mT_{\mathrm{sym}}, f=k\Delta f}$ is the sampled sensing channel, $T_{\mathrm{sym}}$ is the OFDM symbol duration including CP, and $\Delta f$ is the subcarrier spacing.

Removing the pilot symbol $x_k$ and stacking observations across symbols, we obtain for each subcarrier $k$ a matrix $\mathbf{Y}_k \in \mathbb{C}^{N_{\mathrm{re}} \times M}$ whose $m$-th column is $\mathbf{y}_{m,k} = x_k^* \overline{\mathbf{y}}_{m,k}$. Collecting all $K_{\mathrm{t}}$ subcarriers, these matrices form a third-order tensor $\bm{\mathcal{Y}} \in \mathbb{C}^{N_{\mathrm{re}} \times M \times K_{\mathrm{t}}}$ that admits a CPD structure
\begin{equation} \label{eq:tensor_sensing}
\bm{\mathcal{Y}} = \sum_{q=1}^{Q} \mathbf{a}_{\mathrm{re}}(\theta_q) \circ \mathbf{b}_{\mathrm{bs}}(\phi_q, \nu_q) 
\circ \mathbf{c}(\beta_q, \tau_q) + \bm{\mathcal{N}},
\end{equation}
where $\bm{\mathcal{N}}$ is the noise tensor. It is worth noting that this tensor structure can also be readily extended to model uplink channel estimation. With hybrid precoding, the array steering vectors reduce to equivalent combining vectors, shrinking the first mode dimension from $N_{\mathrm{re}}$ to the number of radio-frequency (RF) chains $N_{\mathrm{RF}}$\cite{zhang2022Tensor}. The factor vectors for \eqref{eq:tensor_sensing} are defined as
\begin{align}
\mathbf{a}_{\mathrm{re}}(\theta_q) &= \mathbf{a}_{\mathrm{re}}(\theta_q, f)|_{f=0}, \label{eq:factor_re}\\
\mathbf{b}_{\mathrm{bs}}(\phi_q, \nu_q) &= \mathbf{\Gamma}(\nu_q) \mathbf{P}^{T} \mathbf{a}_{\mathrm{bs}}(\phi_q), \label{eq:factor_bs}\\
\mathbf{c}(\beta_q, \tau_q) &= \beta_q \left[e^{-j2\pi \tau_q B \frac{1}{K_0}}, \ldots, e^{-j2\pi \tau_q B \frac{K_{\mathrm{t}}}{K_0}}\right]^{T}, \label{eq:factor_tau}
\end{align}
where $\mathbf{a}_{\mathrm{re}}(\theta_q)\in \mathbb{C}^{N_{\mathrm{re}} \times 1}$, $\mathbf{b}_{\mathrm{bs}}(\phi_q, \nu_q)\in \mathbb{C}^{M \times 1}$, $\mathbf{c}(\beta_q, \tau_q) \in \mathbb{C}^{K_{\mathrm{t}} \times 1}$.  $\mathbf{\Gamma}(\nu_q)$ is an $M \times M$ diagonal matrix with diagonal entries $e^{j2\pi m \nu_q T_{\mathrm{sym}}}$, $\mathbf{P} = [\mathbf{p}_1, \ldots, \mathbf{p}_M] \in \mathbb{C}^{N_{\mathrm{bs}} \times M}$ is the training precoder matrix, and $\mathbf{a}_{\mathrm{bs}}(\phi_q) = \mathbf{a}_{\mathrm{bs}}(\phi_q, f)|_{f=0}$. $B$ is the system bandwidth and $K_0$ is the total number of subcarriers (with $K_{\mathrm{t}} \leq K_0$ used for training). Under the array narrowband and negligible-ICI assumptions stated above, the frequency-independent steering approximation yields the following sensing parameter estimation problem:
\begin{multline}
\min_{\{\theta_q, \phi_q, \nu_q, \tau_q, \beta_q\}_{q=1}^Q} \Bigg\|\bm{\mathcal{Y}} - \sum_{q=1}^{Q} \mathbf{a}_{\mathrm{re}}(\theta_q) \\
\circ \mathbf{b}_{\mathrm{bs}}(\phi_q, \nu_q) \circ \mathbf{c}(\beta_q, \tau_q) \Bigg\|_F^2. \label{eq:target_est}
\end{multline}
Under suitable uniqueness conditions, the factor matrices containing these parameters can be identified from the tensor observations up to scaling and permutation ambiguities. Specifically, the factor matrices are
\begin{align}
\mathbf{B}^{(1)} &= [\mathbf{a}_{\mathrm{re}}(\theta_1), \ldots, \mathbf{a}_{\mathrm{re}}(\theta_Q)] \in \mathbb{C}^{N_{\mathrm{re}} \times Q}, \label{eq:fm1}\\
\mathbf{B}^{(2)} &= [\mathbf{b}_{\mathrm{bs}}(\phi_1, \nu_1), \ldots, \mathbf{b}_{\mathrm{bs}}(\phi_Q, \nu_Q)] \in \mathbb{C}^{M \times Q}, \label{eq:fm2}\\
\mathbf{B}^{(3)} &= [\mathbf{c}(\beta_1, \tau_1), \ldots, \mathbf{c}(\beta_Q, \tau_Q)] \in \mathbb{C}^{K_{\mathrm{t}} \times Q}. \label{eq:fm3}
\end{align}
At the UE side, a similar processing yields the observation tensor $\bm{\mathcal{R}} \in \mathbb{C}^{N_{\mathrm{ue}} \times M \times K_{\mathrm{t}}}$. Using the same transmitted training signals, the channel estimation problem becomes
\begin{multline}
\min_{\{\theta_p, \phi_p, \nu_p, \tau_p, \alpha_p\}_{p=1}^P} \Bigg\|\bm{\mathcal{R}} - \sum_{p=1}^{P} \mathbf{a}_{\mathrm{ue}}(\theta_p) \\
\circ \mathbf{b}_{\mathrm{bs}}(\phi_p, \nu_p) \circ \mathbf{c}(\alpha_p, \tau_p) \Bigg\|_F^2. \label{eq:comm_est}
\end{multline}

The fundamental condition for CPD uniqueness, as established in \eqref{cpdunik}, provides a sufficient criterion that determines the maximum number of targets $Q$ that can be recovered. However, under certain special conditions that exploit the algebraic structures of the factor matrices, e.g., the Vandermonde structure discussed in \cite{sorensen2013blind}, this number can be further increased. In the sensing model, the receive steering vector $\mathbf{a}_{\mathrm{re}}(\theta_q)$ forms the first-mode factor, whereas the third-mode factor $\mathbf{B}^{(3)}$ is formed by the frequency-domain delay responses in \eqref{eq:factor_tau}. It is therefore a column-scaled Vandermonde matrix with generators $\big\{z_{\tau,q}=e^{-\mathrm{j}2\pi\tau_q B/K_0}\big\}_{q=1}^{Q}$; the scaling of column $q$ is $\beta_q z_{\tau,q}$ when the Vandermonde powers start at zero. The same delay-response structure applies to the communication model. By leveraging this structural information, one can obtain the following relaxed uniqueness condition.

\begin{lemma} \label{lemma:Lemma2_Vander}
Let $\mathbf{B}^{(1)} \in \mathbb{C}^{I_{1} \times Q}$, $\mathbf{B}^{(2)}\in \mathbb{C}^{I_{2} \times Q}$, and $\mathbf{B}^{(3)}\in \mathbb{C}^{I_{3} \times Q}$ be the factor matrices of $\bm{\mathcal{X}} \in \mathbb{C}^{I_{1} \times I_{2} \times I_{3}}$, where $\mathbf{B}^{(3)}$ possesses a Vandermonde structure with distinct generators.  
If 
\begin{align}
\begin{cases}
\mathrm{rank} \big(\mathbf{B}^{(K_3-1, 3)} \odot \mathbf{B}^{(2)} \big) = Q, \\
\mathrm{rank} \big(\mathbf{B}^{(L_3, 3)} \odot \mathbf{B}^{(1)} \big) = Q, \label{equ:Lemma2_Vander}
\end{cases}
\end{align}
with $K_{3} + L_{3} = I_{3} + 1$, then the $Q$-term decomposition of $\bm{\mathcal{X}}$ is essentially unique among decompositions whose third-mode factor is Vandermonde-constrained, up to scaling and permutation. 
In the generic case, condition \eqref{equ:Lemma2_Vander} reduces to
\begin{align}
\min \big( I_{2} (K_{3}-1),  I_{1}L_{3} \big) \geq Q. \label{equ:theoUniqueness}
\end{align}
\end{lemma}
\begin{IEEEproof}
The proof follows analogously to that of Theorem III.3 in \cite{sorensen2013blind} by considering the mode-1 unfolding of $\bm{\mathcal{Y}}$ in the noiseless setting, i.e., 
$\mathbf{Y}_{(1)}^{T} = \big( \mathbf{B}^{(3)} \odot \mathbf{B}^{(2)} \big) \mathbf{B}^{(1)T}$.
\end{IEEEproof}

Once these factor matrices are estimated from the tensor data, the physical parameters can be extracted from their structured columns\cite{ruoyu1}. The angles $\theta_q$ are obtained from $\mathbf{B}^{(1)}$, the Doppler shifts $\nu_q$ and angles $\phi_q$ from $\mathbf{B}^{(2)}$, and the time delays $\tau_q$ and reflection coefficients $\beta_q$ from $\mathbf{B}^{(3)}$. This unified tensor framework forms the foundation for developing efficient parameter estimation algorithms in MIMO-ISAC systems.

\section{Practical Algorithms and Software Tools for Tensor Decompositions}\label{Optimization}

Algorithms for tensor decompositions can be broadly divided into algebraic (matrix-based) schemes and optimization-based schemes. Algebraic methods compute the decomposition directly (e.g., via matrix factorizations), yielding exact solutions for noise-free data, but do not minimize the fitting error in the noisy case. They can be used as-is when accuracy suffices, or serve as initializations for optimization-based methods. Optimization-based methods, which by definition seek an optimum, can be further classified into ALS-type and all-at-once approaches (e.g., quasi-Newton, nonlinear least squares). Both algebraic and optimization-based algorithms are available for most tensor decomposition families.
\subsection{CPD Algorithms}
For a third-order tensor $\mathcal{X} \in \mathbb{C}^{I \times J \times K}$, the CPD with rank $R$ is expressed as
\begin{equation}
\mathcal{X} \approx \sum_{r=1}^{R} \mathbf{a}_r \circ \mathbf{b}_r \circ \mathbf{c}_r = [\![\mathbf{A}, \mathbf{B}, \mathbf{C}]\!],
\end{equation}
where $\mathbf{A} \in \mathbb{C}^{I \times R}$, $\mathbf{B} \in \mathbb{C}^{J \times R}$, $\mathbf{C} \in \mathbb{C}^{K \times R}$ are the factor matrices, and $\mathbf{a}_r$, $\mathbf{b}_r$, $\mathbf{c}_r$ are their $r$-th columns, respectively.

Algorithms for unconstrained CPD can be divided into two families: algebraic (EVD-based) schemes and optimization-based schemes (ALS and all-at-once methods). Algebraic methods reduce the CPD computation to a single matrix EVD \cite[Section IV]{sidiropoulos2017tensor}, which works exactly for noise-free data but ignores part of the available structure, leading to loss of accuracy and stability in practice. A recent improvement exploits multiple eigenstructures, extracting only what can be computed reliably (e.g., well-separated eigenspaces), yielding a ``hot start'' for subsequent optimization-based stages \cite{evert2022recursive}.

\subsubsection{CPD-ALS}
The ALS algorithm is widely used due to its simplicity \cite{comon2009tensor}. The core idea is to solve for one factor matrix at a time while fixing the others, leveraging the closed-form least squares solution provided by the Khatri-Rao product structure. For a third-order tensor $\mathcal{X} \in \mathbb{C}^{I \times J \times K}$ and a given rank $R$, the updates are given by
\begin{align}
\mathbf{A} &\leftarrow \mathbf{X}_{(1)} \bigl[ (\mathbf{C} \odot \mathbf{B})^{\dagger} \bigr]^T, \\
\mathbf{B} &\leftarrow \mathbf{X}_{(2)} \bigl[ (\mathbf{C} \odot \mathbf{A})^{\dagger} \bigr]^T, \\
\mathbf{C} &\leftarrow \mathbf{X}_{(3)} \bigl[ (\mathbf{B} \odot \mathbf{A})^{\dagger} \bigr]^T.
\end{align}
The pseudoinverse $(\cdot)^{\dagger}$ can be computed efficiently by exploiting the structure of the Khatri-Rao product. The algorithm iterates these updates until convergence. Note that the common practice of monitoring the reconstruction error can be misleading: factor matrix estimates may continue to improve while the reconstruction error seems to stagnate. Convergence of ALS is at most linear, and the algorithm may even fail to converge in some cases. ALS is straightforward to implement and often acceptable in practice, but it may suffer from slow convergence and can be sensitive to initialization and collinear factors. Its computational complexity per iteration is $\mathcal{O}(IJKR)$ for a dense tensor, which can become prohibitive for large-scale data \cite{tomasi2006comparison}. The general $N$-th order algorithm is summarized in Algorithm~\ref{alg:cpals}.

\begin{algorithm}[htbp]
\caption{CPD-ALS for $N$-th order CPD}
\label{alg:cpals}
\begin{algorithmic}[1]
\Require Tensor $\mathcal{X} \in \mathbb{C}^{I_1 \times I_2 \times \cdots \times I_N}$, rank $R$, maximum iterations $K_{\max}$, tolerance $\xi$.
\State Initialize $\mathbf{A}_0^{(n)}$ for $n = 1, 2, \ldots, N$ (e.g., using random entries or SVD-based initialization).
\For{$k = 1, 2, \ldots, K_{\max}$}
    \For{$n = 1, 2, \ldots, N$}
        \State $\mathbf{P} \leftarrow \mathbf{A}_{k-1}^{(N)} \odot \cdots \odot \mathbf{A}_{k-1}^{(n+1)} \odot \mathbf{A}_{k}^{(n-1)} \odot \cdots \odot \mathbf{A}_{k}^{(1)}$.
        \State $\mathbf{A}_{k}^{(n)} \leftarrow \mathbf{X}_{(n)} \left[ \mathbf{P}^{\dagger} \right]^T$.
    \EndFor
    \State Compute $\delta = \dfrac{\|\mathcal{X} - [\![\mathbf{A}_{k}^{(1)}, \mathbf{A}_{k}^{(2)}, \ldots, \mathbf{A}_{k}^{(N)}]\!]\|_F}{\|\mathcal{X}\|_F}$.
    \If{$\delta < \xi$}
        \State \textbf{break}
    \EndIf
\EndFor
\Ensure  $\mathbf{A}^{(n)} \in \mathbb{C}^{I_n \times R}$ for $n = 1, 2, \ldots, N$.
\end{algorithmic}
\end{algorithm}

Despite its popularity, ALS is not the only optimization-based approach. Sorber et al.~\cite{sorber2013optimization} introduced efficient quasi-Newton and nonlinear least squares algorithms for CPD, which offer higher asymptotic convergence rates with similar per-iteration cost, are inherently parallelizable, and tend to be more robust for challenging problems.
\subsubsection{Vandermonde-structured  CPD}

In many signal processing applications, one of the factor matrices exhibits a Vandermonde structure, which arises naturally from uniform sampling of complex exponentials. A prominent example is MIMO-OFDM channel estimation, where the channel frequency response at uniformly spaced subcarriers can be expressed as a sum of complex exponentials parameterized by the path delays. More specifically, in a MIMO-OFDM system with $I_1$ subcarriers, $I_2$ transmit antennas, and $I_3$ receive antennas, the received signal tensor often admits a CPD where the factor matrix along the subcarrier dimension is Vandermonde with generators $z_r = e^{-j2\pi \tau_r \Delta f}$, with $\tau_r$ denoting the $r$-th path delay and $\Delta f$ the subcarrier spacing. Similar structures appear in direction-of-arrival (DOA) estimation with uniform linear arrays, harmonic retrieval, and wireless channel modeling.

\paragraph{Structured Factor Matrices}
Consider a third-order tensor $\mathcal{X} \in \mathbb{C}^{I_1 \times I_2 \times I_3}$ that admits a CPD with factor matrices $\mathbf{A}^{(1)} \in \mathbb{C}^{I_1 \times R}$, $\mathbf{A}^{(2)} \in \mathbb{C}^{I_2 \times R}$, $\mathbf{A}^{(3)} \in \mathbb{C}^{I_3 \times R}$. In the Vandermonde-structured  CPD, the factor matrix $\mathbf{A}^{(1)}$ is assumed to be Vandermonde with distinct generators $z_1,\dots,z_R$, i.e.,
\begin{equation}
\mathbf{A}^{(1)} = \begin{bmatrix}
1 & 1 & \cdots & 1 \\
z_1 & z_2 & \cdots & z_R \\
z_1^2 & z_2^2 & \cdots & z_R^2 \\
\vdots & \vdots & \ddots & \vdots \\
z_1^{I_1-1} & z_2^{I_1-1} & \cdots & z_R^{I_1-1}
\end{bmatrix}.
\end{equation}
The remaining factor matrices $\mathbf{A}^{(2)}$ and $\mathbf{A}^{(3)}$ are unstructured in general. This structural constraint enables the use of spatial smoothing techniques to recover the generators in closed form.  The reader is referred to \cite{Sorensen2017a,Sorensen2017b} for recent advances in multivariate Vandermonde structures in the context of CPD.

\paragraph{Spatial Smoothing}
Spatial smoothing is a technique commonly applied in sensor array processing to overcome rank deficiency issues that may arise in certain matrix representations\cite{shan1985spatial}. When applied to tensors with Vandermonde-structured factor matrices, it constructs a matrix whose rank can reach $R$ under suitable conditions while preserving the underlying structure.

We choose a pair of integers $(K_1, L_1)$ such that $K_1 + L_1 = I_1 + 1$. Let $\mathbf{A}^{(K_1,1)} \in \mathbb{C}^{K_1 \times R}$ and $\mathbf{A}^{(L_1,1)} \in \mathbb{C}^{L_1 \times R}$ be submatrices of $\mathbf{A}^{(1)}$ defined by
\begin{align}
\mathbf{A}^{(K_1,1)} &= \begin{bmatrix} \mathbf{a}_1^{(K_1,1)} & \cdots & \mathbf{a}_R^{(K_1,1)} \end{bmatrix}, \\
\mathbf{a}_r^{(K_1,1)} &= \begin{bmatrix} 1, & z_r, & \dots, & z_r^{K_1-1} \end{bmatrix}^T,\\
\mathbf{A}^{(L_1,1)} &= \begin{bmatrix} \mathbf{a}_1^{(L_1,1)} & \cdots & \mathbf{a}_R^{(L_1,1)} \end{bmatrix}, \\
\mathbf{a}_r^{(L_1,1)} &= \begin{bmatrix} 1, & z_r, & \dots, & z_r^{L_1-1} \end{bmatrix}^T.
\end{align}

\begingroup
Define the spatially smoothed matrix $\mathbf{X}_S\in\mathbb{C}^{K_1I_2\times L_1I_3}$ of the observed tensor $\mathcal{X}$ by
\begin{equation}\label{eq:smoothed_observation}
[\mathbf{X}_S]_{(a-1)I_2+i_2,\,(b-1)I_3+i_3}
=x_{a+b-1,i_2,i_3},
\end{equation}
where $a=1,\ldots,K_1$, $b=1,\ldots,L_1$, $i_2=1,\ldots,I_2$, and $i_3=1,\ldots,I_3$. In the noiseless Vandermonde-constrained model, this construction has the factorization
\endgroup
\begin{equation}
\mathbf{X}_S = \bigl( \mathbf{A}^{(K_1,1)} \odot \mathbf{A}^{(2)} \bigr) \bigl( \mathbf{A}^{(L_1,1)} \odot \mathbf{A}^{(3)} \bigr)^T \in \mathbb{C}^{K_1 I_2 \times L_1 I_3}.
\label{eq:smoothed_structure}
\end{equation}
This formulation reveals that the smoothed matrix inherits a Khatri-Rao product structure, where the left factor involves the submatrix $\mathbf{A}^{(K_1,1)}$ and $\mathbf{A}^{(2)}$, and the right factor involves $\mathbf{A}^{(L_1,1)}$ and $\mathbf{A}^{(3)}$. The key advantage is that even if the original factor matrices are rank deficient, appropriate choices of $(K_1, L_1)$ can ensure that both Khatri-Rao products have full column rank $R$, provided that $\min(K_1 I_2, L_1 I_3) \ge R$.

\paragraph{Rotational Invariance}
The Vandermonde structure induces a rotational invariance property that is central to the ESPRIT framework\cite{roy2002esprit}. Let $\mathbf{A}^{(K_1-1,1)}$ denote the submatrix formed by the first $K_1-1$ rows of $\mathbf{A}^{(1)}$, and let $\widetilde{\mathbf{A}}^{(K_1,1)}$ denote the submatrix formed by deleting the first row of $\mathbf{A}^{(K_1,1)}$. Then, these submatrices are related by a diagonal matrix $\mathbf{\Phi} = \operatorname{diag}(z_1,\dots,z_R)$ as
\begin{equation}
\widetilde{\mathbf{A}}^{(K_1,1)} = \mathbf{A}^{(K_1-1,1)} \mathbf{\Phi}.
\end{equation}
This invariance, combined with the structure in \eqref{eq:smoothed_structure}, allows us to recover the generators via a subspace-based method.

\paragraph{Uniqueness Conditions}
Spatial smoothing exploits the Vandermonde constraint to establish uniqueness within the structured model under conditions weaker than those required for an unconstrained CPD. The following theorem concerns uniqueness among decompositions with a Vandermonde-constrained first-mode factor\cite{sorensen2013blind,lin2020tensor}.

\begin{theorem}
\label{thm:vandermonde_uniqueness}
Let $\mathcal{X} \in \mathbb{C}^{I_1 \times I_2 \times I_3}$ be a tensor with factor matrices $\mathbf{A}^{(1)}$, $\mathbf{A}^{(2)}$, $\mathbf{A}^{(3)}$, where $\mathbf{A}^{(1)}$ is Vandermonde with distinct generators. For a chosen pair $(K_1, L_1)$ satisfying $K_1 + L_1 = I_1 + 1$, if
\begin{equation}
\begin{aligned}
 &\operatorname{rank}\bigl( \mathbf{A}^{(K_1-1,1)} \odot \mathbf{A}^{(2)} \bigr) = R, \\
&\operatorname{rank}\bigl( \mathbf{A}^{(L_1,1)} \odot \mathbf{A}^{(3)} \bigr) = R,   
\end{aligned}
\label{eq:uniqueness_cond}
\end{equation}
then the $R$-term decomposition is essentially unique among decompositions with a Vandermonde-constrained first-mode factor, up to scaling and permutation. This is a structured uniqueness statement and does not assert that the unconstrained CP rank of $\mathcal{X}$ equals $R$. In the generic case, condition \eqref{eq:uniqueness_cond} reduces to
\begin{equation}
\min\bigl( (K_1-1) I_2,\; L_1 I_3 \bigr) \ge R.
\label{eq:generic_uniqueness}
\end{equation}
\end{theorem}

Theorem~\ref{thm:vandermonde_uniqueness} highlights a key advantage of exploiting the Vandermonde constraint: uniqueness within this structured class can hold even when $\operatorname{rank}(\mathbf{A}^{(2)}) = 1$ or $\operatorname{rank}(\mathbf{A}^{(3)}) = 1$, and even when $I_2 = 1$ or $I_3 = 1$. In particular, the condition $\min_{m \neq n} I_m I_n \ge R$, which is necessary for uniqueness in the unconstrained CPD~\cite{liu2001cramer}, need not hold for uniqueness within the Vandermonde-constrained class. When $I_2=1$ or $I_3=1$, the data reduce to a matrix; uniqueness here relies on the Vandermonde constraint and does not imply uniqueness of a general matrix factorization. This makes the Vandermonde-structured CPD particularly attractive for scenarios such as MIMO-OFDM channel estimation with coherent paths, where multiple channel taps share the same AoD or AoA, and for underdetermined setups where traditional CPD-ALS may fail. Algorithm~\ref{alg:exp_cpd} presents a closed-form method for computing the Vandermonde-constrained CPD via ESPRIT.\footnote{ As an algebraic algorithm, it does not attempt to fit the best possible Vandermonde-constrained CPD in the least-squares sense. Starting from the algebraic solution, the  Vandermonde-constrained CPD may be refined using optimization schemes, such as the framework in\cite{sorber2015structured}.}

\begin{algorithm}[htbp]
\caption{Vandermonde-structured  CPD via ESPRIT}
\label{alg:exp_cpd}
\begin{algorithmic}[1]
\Require Tensor $\mathcal{X} \in \mathbb{C}^{I_1 \times I_2 \times I_3}$, rank $R$, parameters $(K_1, L_1)$ satisfying $K_1 + L_1 = I_1 + 1$.
\State Form the mode-1 unfolding $\mathbf{X}_{(1)} \in \mathbb{C}^{I_1 \times I_2 I_3}$.
\State Construct the smoothed matrix $\mathbf{X}_S$ using \eqref{eq:smoothed_observation}.
\State Compute the truncated SVD $\mathbf{X}_S = \mathbf{U} \mathbf{\Sigma} \mathbf{V}^H$, retaining the $R$ dominant singular components.
\State Partition $\mathbf{U}$ into two submatrices:
\[
\mathbf{U}_1 = \mathbf{U}\bigl(1 : (K_1-1)I_2, :\bigr), \;
\mathbf{U}_2 = \mathbf{U}\bigl(I_2+1 : K_1 I_2, :\bigr).
\]
\State Compute the EVD $\mathbf{U}_1^\dagger \mathbf{U}_2 = \mathbf{M} \mathbf{Z} \mathbf{M}^{-1}$, where $\mathbf{Z} = \operatorname{diag}(z_1,\dots,z_R)$.
\State If the model constrains the generators to the unit circle, project each nonzero estimate as $z_r \leftarrow z_r / |z_r|$, $r = 1,\dots,R$; otherwise, retain the estimated generators.
\State Reconstruct the Vandermonde factor matrix:
\[
\mathbf{a}_r^{(1)} = \begin{bmatrix} 1, & z_r, & z_r^2, & \dots, & z_r^{I_1-1} \end{bmatrix}^T, \quad r = 1,\dots,R.
\]
\State Reconstruct $\mathbf{A}^{(2)}$ via least squares:
\[
\mathbf{a}_r^{(2)} = \left( \frac{\mathbf{a}_r^{(K_1,1)H}}{\|\mathbf{a}_r^{(K_1,1)}\|_2^2} \otimes \mathbf{I}_{I_2} \right) \mathbf{U} \mathbf{m}_r, \quad r = 1,\dots,R,
\]
where $\mathbf{m}_r$ denotes the $r$-th column of $\mathbf{M}$.

\State Compute $\mathbf{N} = \mathbf{M}^{-T}$.
\State For each $r = 1,\dots,R$, compute
\[
\mathbf{a}_r^{(3)} = \left( \frac{\mathbf{a}_r^{(L_1,1)H}}{\|\mathbf{a}_r^{(L_1,1)}\|^2} \otimes \mathbf{I}_{I_3} \right) \mathbf{V}^* \mathbf{\Sigma} \mathbf{n}_r,
\]
\Ensure $\mathbf{A}^{(1)} \in \mathbb{C}^{I_1 \times R}$, $\mathbf{A}^{(2)} \in \mathbb{C}^{I_2 \times R}$, $\mathbf{A}^{(3)} \in \mathbb{C}^{I_3 \times R}$.
\end{algorithmic}
\end{algorithm}

\subsection{TKD Algorithms}\label{tkdopt}

For an $N$-th order tensor $\mathcal{X} \in \mathbb{C}^{I_1 \times I_2 \times \cdots \times I_N}$, the TKD with multilinear rank  $\{R_n\}_{n=1}^N$ is given by
\begin{equation}
\begin{aligned}
\mathcal{X} &\approx \mathcal{G} \times_1 \mathbf{B}^{(1)} \times_2 \mathbf{B}^{(2)} \times_3 \cdots \times_N \mathbf{B}^{(N)} \\
&= [\![\mathcal{G}; \mathbf{B}^{(1)}, \mathbf{B}^{(2)}, \dots, \mathbf{B}^{(N)}]\!],    
\end{aligned}
\end{equation}
where $\mathcal{G} \in \mathbb{C}^{R_1 \times R_2 \times \cdots \times R_N}$ is the core tensor, and $\mathbf{B}^{(n)} \in \mathbb{C}^{I_n \times R_n}$ are the factor matrices.

\subsubsection{MLSVD (Multilinear Singular Value Decomposition)}
The MLSVD, also known as the HOSVD~\cite{de2000multilinear}, computes a TKD with orthogonal factor matrices and a core tensor that is all-orthogonal. The algorithm performs standard SVD on each mode-$n$ unfolding of the tensor to obtain the left singular vectors, which serve as the factor matrices $\mathbf{B}^{(n)}$. The core tensor $\mathcal{G}$ is given by
\begin{equation}
\mathcal{G} = \mathcal{X} \times_1 (\mathbf{B}^{(1)})^H \times_2 (\mathbf{B}^{(2)})^H \times_3 \cdots \times_N (\mathbf{B}^{(N)})^H.
\end{equation}

The MLSVD is computationally efficient and deterministic. It yields the low-rank approximation in the Frobenius norm when truncating the factor matrices to a given multilinear rank $(R_1, \dots, R_N)$, but it is not optimal in the least squares sense for a fixed multilinear rank, as the truncation is applied separately to each mode. Formally, one may compress mode $n$ immediately after obtaining $\mathbf{B}^{(n)}$, analogous to the TT-SVD procedure but with a single core \cite{vannieuwenhoven2012new}. Despite this sub-optimality, it provides a robust initialization for iterative Tucker algorithms like HOOI and Tucker-ALS. The algorithm is summarized in Algorithm~\ref{alg:mlsvd}.

\begin{algorithm}[htbp]
\caption{MLSVD for TKD}
\label{alg:mlsvd}
\begin{algorithmic}[1]
\Require Tensor $\mathcal{X} \in \mathbb{C}^{I_1 \times \cdots \times I_N}$, multilinear rank  $\{R_n\}_{n=1}^N$.
\For{$n = 1, 2, \ldots, N$}
    \State $[\mathbf{U}, \mathbf{\Sigma}, \mathbf{V}] \leftarrow \text{SVD}(\mathbf{X}_{(n)})$.
    \State $\mathbf{B}^{(n)} \leftarrow \mathbf{U}(:, 1:R_n)$.
\EndFor
\State $\mathcal{G} \leftarrow \mathcal{X} \times_1 (\mathbf{B}^{(1)})^H \times_2 (\mathbf{B}^{(2)})^H \times_3 \cdots \times_N (\mathbf{B}^{(N)})^H$.
\Ensure Factor matrices $\mathbf{B}^{(1)}, \dots, \mathbf{B}^{(N)}$, core tensor $\mathcal{G}$.
\end{algorithmic}
\end{algorithm}

\subsubsection{HOOI (Higher-Order Orthogonal Iteration)}
HOOI improves upon MLSVD by iteratively optimizing the factor matrices to minimize the reconstruction error for a given multilinear rank~\cite{de2000best}. Starting from an initial guess (often from MLSVD), HOOI alternates between fixing $N-1$ factor matrices and updating the remaining one by computing the SVD of a mode-$n$ unfolding that is projected onto the subspace spanned by the other factors. For a third-order tensor $\mathcal{X}$ and target multilinear rank $(R_1, R_2, R_3)$, the sequential updates, using the latest available factors, are
\begin{align}
\mathbf{A} &\leftarrow \text{SVD}_{R_1}\bigl( \mathbf{X}_{(1)} (\mathbf{C}^{*} \otimes \mathbf{B}^{*}) \bigr), \\
\mathbf{B} &\leftarrow \text{SVD}_{R_2}\bigl( \mathbf{X}_{(2)} (\mathbf{C}^{*} \otimes \mathbf{A}^{*}) \bigr), \\
\mathbf{C} &\leftarrow \text{SVD}_{R_3}\bigl( \mathbf{X}_{(3)} (\mathbf{B}^{*} \otimes \mathbf{A}^{*}) \bigr),
\end{align}
where $\text{SVD}_{R_n}(\cdot)$ returns the left singular vectors corresponding to the $R_n$ largest singular values. This alternating scheme monotonically reduces the reconstruction error and usually converges to a local minimum in practice. HOOI is a popular algorithm for computing a TKD with orthogonal factor matrices, balancing accuracy and computational efficiency. An important precursor to this approach is the work of \cite{kroonenberg1980principal}, which laid the foundation for iterative Tucker decomposition methods. For applications demanding higher accuracy, all-at-once optimization schemes (e.g., the Riemannian trust-region method~\cite{ishteva2011best,savas2010quasi}) offer an alternative. Algorithm~\ref{alg:hooi} outlines the HOOI procedure.

\begin{algorithm}[htbp]
\caption{HOOI for TKD}
\label{alg:hooi}
\begin{algorithmic}[1]
\Require Tensor $\mathcal{X} \!\in\! \mathbb{C}^{I_1 \times \cdots \times I_N}$, multilinear rank $\{R_n\}_{n=1}^N$, maximum iterations $K_{\max}$, tolerance $\xi$.
\State Initialize $\mathbf{B}^{(1)}_0, \dots, \mathbf{B}^{(N)}_0$ with orthonormal columns (e.g., via MLSVD).
\For{$k = 1, 2, \ldots, K_{\max}$}
    \State Set $\mathbf{B}^{(m)}_k \leftarrow \mathbf{B}^{(m)}_{k-1}$ for all $m=1,\ldots,N$; overwrite each factor as it is updated.
    \For{$n = 1, 2, \ldots, N$}
        \State $\mathbf{Y} \leftarrow \mathbf{X}_{(n)} \bigl( \bigotimes_{m=N, m \neq n}^{1} (\mathbf{B}^{(m)}_k)^{*} \bigr)$.
        \State $[\mathbf{U}, \mathbf{\Sigma}, \mathbf{V}] \leftarrow \text{SVD}(\mathbf{Y})$.
        \State $\mathbf{B}^{(n)}_k \leftarrow \mathbf{U}(:, 1:R_n)$.
    \EndFor
    \State Compute reconstruction error: \\
    $\qquad e_k = \|\mathcal{X} - [\![\mathcal{G}_k; \mathbf{B}^{(1)}_k, \dots, \mathbf{B}^{(N)}_k]\!]\|_F$, where\\
      $\qquad \mathcal{G}_k = \mathcal{X} \times_1 (\mathbf{B}^{(1)}_k)^H \times_2 \cdots \times_N (\mathbf{B}^{(N)}_k)^H$.
    \If{$e_k = 0$}
        \State \textbf{break}
    \EndIf
    \If{$k > 1$}
        \If{$\dfrac{|e_k - e_{k-1}|}{e_{k-1}} < \xi$}
            \State \textbf{break}
        \EndIf
    \EndIf
\EndFor
\Ensure Factor matrices $\mathbf{B}^{(1)}, \dots, \mathbf{B}^{(N)}$, core tensor $\mathcal{G}$.
\end{algorithmic}
\end{algorithm}

\subsection{PTD Algorithms}\label{ptdalgri}

For a third-order tensor $\mathcal{X} \in \mathbb{C}^{I \times J \times K}$, the PTD, i.e., PARATUCK2 decomposition, is given in slice-wise form as
\begin{equation}
\mathcal{X}_{:,:,k} \approx \mathbf{A} \mathbf{D}_k^A \mathbf{H} \mathbf{D}_k^B \mathbf{B}^T,\quad k = 1, \ldots, K,
\end{equation}
where $\mathbf{A} \in \mathbb{C}^{I \times P}$, $\mathbf{B} \in \mathbb{C}^{J \times Q}$, $\mathbf{H} \in \mathbb{C}^{P \times Q}$ is the interaction matrix, and $\mathbf{D}_k^A = \operatorname{diag}(\mathbf{c}_k^A)$, $\mathbf{D}_k^B = \operatorname{diag}(\mathbf{c}_k^B)$ with $\mathbf{C}^A \in \mathbb{C}^{K \times P}$, $\mathbf{C}^B \in \mathbb{C}^{K \times Q}$.

\subsubsection{ALS for PTD}

The PTD model is commonly fitted using an ALS approach, which leverages the bilinear structure of the model. Let $\mathbf{X}_k = \mathcal{X}_{:,:,k} \in \mathbb{C}^{I \times J}$ denote the $k$-th frontal slice of $\mathcal{X}$. The loss function to be minimized is
\begin{equation}
\min_{\mathbf{A}, \mathbf{B}, \mathbf{C}^A, \mathbf{C}^B, \mathbf{H}} \sum_{k=1}^K \|\mathbf{X}_k - \mathbf{A} \mathbf{D}_k^A \mathbf{H} \mathbf{D}_k^B \mathbf{B}^T\|_F^2.
\end{equation}

The ALS algorithm proceeds by sequentially updating each factor matrix while fixing all others, solving a linear least squares problem at each step.

\paragraph{Update of $\mathbf{A}$}
For each slice $k$, define
\begin{equation}
\mathbf{F}_k = \mathbf{D}_k^A \mathbf{H} \mathbf{D}_k^B \mathbf{B}^T \in \mathbb{C}^{P \times J}.
\end{equation}
The model for the $k$-th slice becomes
\begin{equation}
\mathbf{X}_k = \mathbf{A} \mathbf{F}_k + \mathbf{E}_k, \quad k = 1, \ldots, K,
\end{equation}
where $\mathbf{E}_k \in \mathbb{C}^{I \times J}$ denotes the corresponding residual matrix. Since $\mathbf{A}$ is common across all slices, the simultaneous least squares solution is obtained by concatenating all slices, i.e.,
\begin{equation}
[\mathbf{X}_1, \mathbf{X}_2, \ldots, \mathbf{X}_K] = \mathbf{A} [\mathbf{F}_1, \mathbf{F}_2, \ldots, \mathbf{F}_K] + [\mathbf{E}_1, \mathbf{E}_2, \ldots, \mathbf{E}_K].
\end{equation}
Let $\mathbf{X}_{\text{cat}} = [\mathbf{X}_1, \mathbf{X}_2, \ldots, \mathbf{X}_K] \in \mathbb{C}^{I \times JK}$ and $\mathbf{F}_{\text{cat}} = [\mathbf{F}_1, \mathbf{F}_2, \ldots, \mathbf{F}_K] \in \mathbb{C}^{P \times JK}$. The least squares estimate of $\mathbf{A}$ is then given by
\begin{equation}
\mathbf{A} = \mathbf{X}_{\text{cat}} \mathbf{F}_{\text{cat}}^+.
\end{equation}
Alternatively, this update can be expressed using the mode-1 unfolding $\mathbf{X}_{(1)} \in \mathbb{C}^{I \times JK}$ of $\mathcal{X}$, which yields $\mathbf{X}_{(1)} = \mathbf{A} \mathbf{F}_{\text{cat}} + \mathbf{E}_{(1)}$, where $\mathbf{E}_{(1)}$ is the mode-1 unfolding of the residual tensor. The least squares solution is therefore
\begin{equation}
\mathbf{A} = \mathbf{X}_{(1)} \mathbf{F}_{\text{cat}}^+.
\end{equation}

\paragraph{Update of $\mathbf{C}^A$}
The $k$-th row of $\mathbf{C}^A$, denoted $\mathbf{c}_k^A \in \mathbb{C}^{1 \times P}$, corresponds to the diagonal entries of $\mathbf{D}_k^A$. To estimate $\mathbf{c}_k^A$, observe that the model can be rewritten as
\begin{equation}
\mathbf{X}_k = \mathbf{A} \mathbf{D}_k^A \mathbf{H} \mathbf{D}_k^B \mathbf{B}^T + \mathbf{E}_k.
\end{equation}
Define $\mathbf{F}_k' = \mathbf{B} \mathbf{D}_k^B \mathbf{H}^T \in \mathbb{C}^{J \times P}$. Then
\begin{equation}
\mathbf{X}_k = \mathbf{A} \mathbf{D}_k^A (\mathbf{F}_k')^T + \mathbf{E}_k.
\end{equation}
Vectorizing both sides yields
\begin{equation}
\operatorname{vec}(\mathbf{X}_k) = \bigl(\mathbf{F}_k' \odot \mathbf{A}\bigr) (\mathbf{c}_k^A)^T + \operatorname{vec}(\mathbf{E}_k).
\end{equation}
Let $\mathbf{Z}_A^{(k)} = \mathbf{F}_k' \odot \mathbf{A} \in \mathbb{C}^{IJ \times P}$. The least squares solution for the $k$-th row of $\mathbf{C}^A$ is
\begin{equation}
\mathbf{c}_k^A = \bigl((\mathbf{Z}_A^{(k)})^+ \operatorname{vec}(\mathbf{X}_k)\bigr)^T.
\end{equation}

\paragraph{Update of $\mathbf{C}^B$ and $\mathbf{B}$}
The estimation of $\mathbf{C}^B$ and $\mathbf{B}$ is symmetric to the estimation of $\mathbf{C}^A$ and $\mathbf{A}$, with all arrays and matrices arranged accordingly. Specifically, the update for $\mathbf{B}$ follows the same form as the update for $\mathbf{A}$ using the mode-2 unfolding $\mathbf{X}_{(2)} \in \mathbb{C}^{J \times IK}$, and the update for $\mathbf{C}^B$ follows the same form as the update for $\mathbf{C}^A$ with the roles of the modes appropriately swapped.

\paragraph{Update of $\mathbf{H}$}
To update the interaction matrix $\mathbf{H}$, vectorize each slice:
\begin{align}
\operatorname{vec}(\mathbf{X}_k) &= \operatorname{vec}(\mathbf{A} \mathbf{D}_k^A \mathbf{H} \mathbf{D}_k^B \mathbf{B}^T + \mathbf{E}_k) \\
&= (\mathbf{B} \mathbf{D}_k^B \otimes \mathbf{A} \mathbf{D}_k^A) \operatorname{vec}(\mathbf{H}) + \operatorname{vec}(\mathbf{E}_k).
\end{align}
Stacking all slices gives
\begin{equation}
\begin{bmatrix}
\operatorname{vec}(\mathbf{X}_1) \\
\operatorname{vec}(\mathbf{X}_2) \\
\vdots \\
\operatorname{vec}(\mathbf{X}_K)
\end{bmatrix}
=
\begin{bmatrix}
\mathbf{B} \mathbf{D}_1^B \otimes \mathbf{A} \mathbf{D}_1^A \\
\mathbf{B} \mathbf{D}_2^B \otimes \mathbf{A} \mathbf{D}_2^A \\
\vdots \\
\mathbf{B} \mathbf{D}_K^B \otimes \mathbf{A} \mathbf{D}_K^A
\end{bmatrix}
\operatorname{vec}(\mathbf{H}) +
\begin{bmatrix}
\operatorname{vec}(\mathbf{E}_1) \\
\operatorname{vec}(\mathbf{E}_2) \\
\vdots \\
\operatorname{vec}(\mathbf{E}_K)
\end{bmatrix}.
\end{equation}
Define $\mathbf{Z}_H \in \mathbb{C}^{IJK \times PQ}$ as the stacked matrix above. Then the least squares estimate of $\mathbf{H}$ is given by
\begin{equation}
\operatorname{vec}(\mathbf{H}) = \mathbf{Z}_H^+ \operatorname{vec}(\mathcal{X}),
\end{equation}
where $\operatorname{vec}(\mathcal{X}) \in \mathbb{C}^{IJK}$ denotes the vectorization of the entire tensor $\mathcal{X}$.

Unless prior estimates are available, initialization can be performed using
\begin{itemize}
    \item Random initialization, with multiple runs to check for non-uniqueness and convergence.
    \item Unfolded principal component analysis (PCA) on each mode \cite{lu2006multilinear}, where the mode-1 and mode-2 unfoldings provide the first $P$ and $Q$ principal components to initialize $\mathbf{A}$ and $\mathbf{B}$, respectively, and the mode-3 unfolding provides the first $P$ and $Q$ loading vectors to initialize $\mathbf{C}^A$ and $\mathbf{C}^B$, respectively.
    \item The interaction matrix $\mathbf{H}$ can be initialized as the identity if $P = Q$, or as a random matrix otherwise.
\end{itemize}

Algorithm~\ref{alg:ptd_als} summarizes the ALS procedure.

\begin{algorithm}[htbp]
\caption{ALS for PTD}
\label{alg:ptd_als}
\begin{algorithmic}[1]
\Require Tensor $\mathcal{X} \in \mathbb{C}^{I \times J \times K}$, dimensions $P$, $Q$, maximum iterations $K_{\max}$, tolerance $\xi$.
\State Initialize $\mathbf{A}_0$, $\mathbf{B}_0$, $\mathbf{C}^A_0$, $\mathbf{C}^B_0$, $\mathbf{H}_0$ (e.g., via Tucker1 initialization).
\For{$k = 1, 2, \ldots, K_{\max}$}
    \State Update $\mathbf{A}_k$ using $\mathbf{A} = \mathbf{X}_{(1)} \mathbf{F}_{\text{cat}}^+$ with current estimates of $\mathbf{B}$, $\mathbf{C}^A$, $\mathbf{C}^B$, $\mathbf{H}$.
    \State Update $\mathbf{C}^A_k$ row-wise using $\mathbf{c}_k^A = \bigl((\mathbf{F}_k' \odot \mathbf{A})^+ \operatorname{vec}(\mathbf{X}_k)\bigr)^T$.
    \State Update $\mathbf{B}_k$ symmetrically to $\mathbf{A}$ using the mode-2 unfolding.
    \State Update $\mathbf{C}^B_k$ symmetrically to $\mathbf{C}^A$.
    \State Update $\mathbf{H}_k$ using $\operatorname{vec}(\mathbf{H}) = \mathbf{Z}_H^+ \operatorname{vec}(\mathcal{X})$.
    \State Compute reconstruction error $e_k = \|\mathcal{X} - \hat{\mathcal{X}}_k\|_F$.
    \If{$\dfrac{|e_k - e_{k-1}|}{|e_{k-1}|} < \xi$}
        \State \textbf{break}
    \EndIf
\EndFor
\Ensure  $\mathbf{A}$, $\mathbf{B}$, $\mathbf{C}^A$, $\mathbf{C}^B$, and interaction matrix $\mathbf{H}$.
\end{algorithmic}
\end{algorithm}

\subsubsection{Other Algorithms}
The traditional ALS approach sequentially updates each factor matrix by minimizing a loss function while keeping the others fixed. Although this strategy is effective for CPD, its application to PTD tends to be less stable and is prone to getting trapped in local minima. To address these challenges, a recently proposed stochastic algorithm in \cite{zniyed2025stochastic} introduces stochastic updates within the ALS framework, helping mitigate common issues such as swamps and local minima that are often encountered in the traditional ALS method. In \cite{usevich2024algebraic}, the authors focus on the case where $P \leq I$, $Q \leq J$, and $K$ is sufficiently large. They propose an algebraic algorithm for computing the PTD under mild assumptions that hold generically. Their method relies solely on linear algebraic operations and leverages nonlinearly structured matrices constructed from the tensor.
\subsection{TTD Algorithms}

For an $N$-th order tensor $\mathcal{X} \in \mathbb{C}^{I_1 \times I_2 \times \cdots \times I_N}$, the TTD with TT-rank $(R_1, R_2, \dots, R_{N-1})$ is given by
\begin{align}
x_{i_1 i_2 \cdots i_N} \approx \sum_{r_1=1}^{R_1} \sum_{r_2=1}^{R_2} \cdots \! \sum_{r_{N-1}=1}^{R_{N-1}} &\mathbf{G}^{(1)}_{i_1, r_1} \mathcal{G}^{(2)}_{r_1, i_2, r_2} \cdots\\
&\times\mathcal{G}^{(N-1)}_{r_{N-2}, i_{N-1}, r_{N-1}} \mathbf{G}^{(N)}_{r_{N-1}, i_N},\notag    
\end{align}
where $\mathbf{G}^{(1)} \in \mathbb{C}^{I_1 \times R_1}$, $\mathcal{G}^{(n)} \in \mathbb{C}^{R_{n-1} \times I_n \times R_n}$ for $n=2,\dots,N-1$, and $\mathbf{G}^{(N)} \in \mathbb{C}^{R_{N-1} \times I_N}$ are the TTD cores.
\subsubsection{TT-SVD}

The TT-SVD algorithm \cite{oseledets2011tensor} is a standard method for computing a TTD from a full tensor. Given an $N$-th order tensor $\mathcal{X} \in \mathbb{C}^{I_1 \times \cdots \times I_N}$ and a prescribed tolerance $\varepsilon$, it constructs TTD cores sequentially via a series of SVDs and reshapings. As with other SVD-based compression methods (e.g., MLSVD), the approximation error can be controlled by a tolerance, and the ranks are determined adaptively based on the singular value decay.

The algorithm processes the tensor mode by mode. At step $n$, the current tensor is reshaped into a matrix by combining the previous TT-rank $R_{n-1}$ and the $n$-th mode dimension $I_n$ into rows, and all remaining modes into columns. A truncated SVD is then performed with threshold
\begin{equation}
\delta = \frac{\varepsilon}{\sqrt{N-1}} \|\mathcal{X}\|_F,
\end{equation}
choosing the smallest positive rank $R_n$ such that the discarded singular values satisfy $\sum_{i>R_n}\sigma_i^2\leq\delta^2$, with the singular values ordered nonincreasingly. This automatically determines the TT-ranks $R_1,\dots,R_{N-1}$ without requiring them as input. The left singular vectors form the $n$-th TT core, while the product of the truncated singular values and right singular vectors is passed to the next iteration. The algorithm yields an approximation $\mathcal{B}$ satisfying
\begin{equation}
\|\mathcal{X} - \mathcal{B}\|_F \leq \varepsilon \|\mathcal{X}\|_F,
\end{equation}
which is analogous in spirit to the error bounds achievable by truncated SVD-based methods for other tensor formats. In fact, this deterministic algorithm is quasi-optimal, with an error bound within a factor of $\sqrt{N-1}$ of the optimal approximation error. Algorithm~\ref{alg:ttsvd_adaptive} summarizes the procedure, in which $\text{numel}(\cdot)$ denotes the total number of entries in the tensor.

\begin{algorithm}[htbp]
\caption{TT-SVD with Adaptive Truncation}
\label{alg:ttsvd_adaptive}
\begin{algorithmic}[1]
\Require Tensor $\mathcal{X} \in \mathbb{C}^{I_1 \times \cdots \times I_N}$, tolerance $\varepsilon$
\State $\delta \leftarrow \dfrac{\varepsilon}{\sqrt{N-1}} \|\mathcal{X}\|_F$
\State $\mathbf{C} \leftarrow \mathcal{X}$, $R_0 \leftarrow 1$
\For{$n = 1, 2, \ldots, N-1$}
    \State $\mathbf{C} \leftarrow \text{reshape}\big(\mathbf{C},\; [R_{n-1} I_n,\; \text{numel}(\mathbf{C}) / (R_{n-1} I_n)]\big)$
    \State $[\mathbf{U}, \mathbf{\Sigma}, \mathbf{V}] \leftarrow \text{SVD}(\mathbf{C})$
    \State Choose the smallest $R_n\geq 1$ such that $\sum_{i>R_n}\sigma_i^2\leq\delta^2$, where $\sigma_i$ are ordered nonincreasingly.
    \State $\mathbf{G}^{(n)} \leftarrow \text{reshape}\big(\mathbf{U}(:,1:R_n),\; [R_{n-1}, I_n, R_n]\big)$
    \State $\mathbf{C} \leftarrow \mathbf{\Sigma}(1:R_n,1:R_n) \, \mathbf{V}(:,1:R_n)^{H}$
\EndFor
\State $\mathbf{G}^{(N)} \leftarrow \text{reshape}\big(\mathbf{C},\; [R_{N-1}, I_N]\big)$
\Ensure TT cores $\mathbf{G}^{(1)}, \mathbf{G}^{(2)}, \dots, \mathbf{G}^{(N)}$. 
\end{algorithmic}
\end{algorithm}

\subsubsection{DMRG}
For large-scale problems, iterative methods such as the DMRG \cite{schollwock2011density} are employed to optimize the TTD cores. DMRG sweeps back and forth along the tensor train, optimizing two adjacent cores at a time while keeping the others fixed. At each step, the problem reduces to a linear least-squares problem, which can be solved efficiently via a linear system solver or, when performing low-rank approximation, via a singular value decomposition. DMRG can naturally incorporate constraints such as orthogonality or symmetry. Two-site DMRG can adapt the TT-ranks through SVD truncation when splitting the optimized core pair. AMEn \cite{dolgov2014alternating} provides another rank-adaptive approach through subspace enrichment. DMRG is central to many applications in quantum physics and is increasingly used in machine learning and signal processing. In the language of quantum many-body physics, DMRG is essentially an optimization algorithm variant for MPS.

\subsection{BTD Algorithms}
For a third-order tensor $\mathcal{X} \in \mathbb{C}^{I \times J \times K}$, the rank-$(L_r, L_r, 1)$ BTD is given by
\begin{equation}\label{btdmodel}
\mathcal{X} \approx \sum_{r=1}^{R} (\mathbf{A}_r \mathbf{B}_r^T) \circ \mathbf{c}_r,
\end{equation}
where $\mathbf{A}_r \in \mathbb{C}^{I \times L_r}$, $\mathbf{B}_r \in \mathbb{C}^{J \times L_r}$ are full column rank matrices, and $\mathbf{c}_r \in \mathbb{C}^{K}$ is a nonzero vector.

\subsubsection{BTD-ALS}
Define $\mathbf{A} = [\mathbf{A}_1 \cdots \mathbf{A}_R]$, $\mathbf{B} = [\mathbf{B}_1 \cdots \mathbf{B}_R]$, $\mathbf{C} = [\mathbf{c}_1 \cdots \mathbf{c}_R]$. In terms of the standard matrix representations of $\mathcal{X}$, the decomposition can be written as
\begin{equation}
\begin{aligned}
\mathbf{X}_{(1)} &= \mathbf{A} \bigl( \mathbf{C} \diamond \mathbf{B} \bigr)^T,\;\;\;\mathbf{X}_{(2)} = \mathbf{B} \bigl( \mathbf{C} \diamond \mathbf{A} \bigr)^T,\\
\mathbf{X}_{(3)} &= \mathbf{C} \bigl[ (\mathbf{B}_1 \odot \mathbf{A}_1)\mathbf{1}_{L_1} \cdots (\mathbf{B}_R \odot\mathbf{A}_R)\mathbf{1}_{L_R} \bigr]^T,
\end{aligned}
\end{equation}
where $\mathbf{X}_{(1)} \in \mathbb{C}^{I \times JK}$, $\mathbf{X}_{(2)} \in \mathbb{C}^{J \times KI}$, $\mathbf{X}_{(3)} \in \mathbb{C}^{K \times IJ}$, and $\mathbf{1}_{L_r}$ denotes a column vector of ones of length $L_r$.

Here, $\mathbf{C}\diamond\mathbf{B}=[\mathbf{c}_1\otimes\mathbf{B}_1,\ldots,\mathbf{c}_R\otimes\mathbf{B}_R]$, and $\mathbf{C}\diamond\mathbf{A}$ is defined analogously. The BTD is typically computed using an ALS framework that generalizes the approach used for CPD. For the rank-$(L_r, L_r, 1)$ BTD, the ALS algorithm alternates between updating the factor matrices $\mathbf{A}$, $\mathbf{B}$, and $\mathbf{C}$. The update for each factor is obtained by solving a least squares problem using the other two factors, leveraging the block-wise Khatri-Rao product structure\cite{LathauwerN08}. Algorithm~\ref{alg:btd} outlines the procedure.

\begin{algorithm}[htbp]
\caption{ALS for the rank-$(L_r, L_r, 1)$ BTD}
\label{alg:btd}
\begin{algorithmic}[1]
\Require Tensor $\mathcal{X} \in \mathbb{C}^{I \times J \times K}$, number of blocks $R$, block ranks $\{L_r\}_{r=1}^R$, maximum iterations $K_{\max}$, tolerance $\xi$.
\State Initialize $\mathbf{B}$, $\mathbf{C}$.
\For{$k = 1, 2, \ldots, K_{\max}$}
    \State $\mathbf{A} \leftarrow \mathbf{X}_{(1)} \left[ (\mathbf{C} \diamond \mathbf{B})^\dagger \right]^T$
    \State $\tilde{\mathbf{B}} \leftarrow \mathbf{X}_{(2)} \left[ (\mathbf{C} \diamond \mathbf{A})^\dagger \right]^T$
    \For{$r = 1, \ldots, R$}
        \State QR-factorization: $\tilde{\mathbf{B}}_r = \mathbf{Q}\mathbf{R}$, $\mathbf{B}_r \leftarrow \mathbf{Q}$, $\mathbf{A}_r \leftarrow \mathbf{A}_r\mathbf{R}^T$
    \EndFor
    \State $\tilde{\mathbf{C}} \leftarrow \mathbf{X}_{(3)} \left\{ \left[ (\mathbf{B}_1 \odot \mathbf{A}_1)\mathbf{1}_{L_1} \cdots (\mathbf{B}_R \odot \mathbf{A}_R)\mathbf{1}_{L_R} \right]^\dagger \right\}^T$
    \For{$r = 1, \ldots, R$}
        \State $s_r\leftarrow\|\tilde{\mathbf{c}}_r\|_2$, $\mathbf{c}_r\leftarrow\tilde{\mathbf{c}}_r$.
        \If{$s_r>0$}
            \State $\mathbf{c}_r\leftarrow\tilde{\mathbf{c}}_r/s_r$, $\mathbf{A}_r\leftarrow s_r\mathbf{A}_r$.
        \EndIf
    \EndFor
    \State Compute reconstruction error:\\
    $\qquad e_k = \|\mathcal{X} - \sum_{r=1}^R (\mathbf{A}_r \mathbf{B}_r^T) \circ \mathbf{c}_r\|_F$.
    \If{$e_k=0$}
        \State \textbf{break}
    \EndIf
    \If{$k>1$}
        \If{$|e_k-e_{k-1}|/e_{k-1}<\xi$}
            \State \textbf{break}
        \EndIf
    \EndIf
\EndFor
\Ensure Factor matrices $\mathbf{A}$, $\mathbf{B}$, $\mathbf{C}$.
\end{algorithmic}
\end{algorithm}

Beyond the standard ALS approach, various alternative methods have been developed for computing the BTD. The algebraic state of the art for the rank-$(L_r, L_r, 1)$ BTD, including uniqueness conditions and computation, is given in \cite{domanov2020uniqueness}. For optimization-based algorithms, we refer to\cite{sorber2013optimization}. More recently, decompositions into multilinear-rank-$(M_r, N_r, \cdot)$ block terms, which encompass joint block diagonalization of matrix slices, have been investigated in \cite{Domanov2024} and references therein. Advances include regularized ALS that incorporates $\ell_2$ norm penalties on the factor matrices to prevent over-fitting~\cite{zhang2020spectrum} or to enforce low-rank structure~\cite{xiong2019hyperspectral}, as well as tensor block diagonalization that directly aims to diagonalize the tensor into block structures~\cite{tichavsky2017non}.

\subsubsection{Vandermonde-Structured  BTD}
As a case study, consider DOA estimation with an $I\times J$ uniform planar array receiving $R$ sources, where source $r$ has $L_r$ coherent paths\cite{gong2}. The observation tensor $\mathcal{X}\in\mathbb{C}^{I\times J\times K}$ follows the BTD model in \eqref{btdmodel}, with Vandermonde factors $\mathbf{A}_r$ and $\mathbf{B}_r$.

Hankelization exploits this structure by defining
\begin{equation}
[\mathcal{Y}]_{i_1,i_2,j_1,j_2,k}
=[\mathcal{X}]_{i_1+i_2-1,j_1+j_2-1,k},
\end{equation}
where $I_1+I_2=I+1$ and $J_1+J_2=J+1$. Merging modes $(1,3)$ and $(2,4)$ gives $\mathcal{H}\in\mathbb{C}^{I_1J_1\times I_2J_2\times K}$ with
\begin{equation}
\mathcal{H}=\sum_{r=1}^{R}(\mathbf{P}_r\mathbf{Q}_r^T)\circ\mathbf{c}_r,
\end{equation}
where $\mathbf{P}_r$ and $\mathbf{Q}_r$ have $L_r$ columns. Estimate $\mathbf{C}$ by algebraic block recovery\cite{domanov2020uniqueness} or a BTD fit\cite{sorber2013optimization}. The algebraic route requires full-column-rank concatenated factors $\mathbf{P},\mathbf{Q}$ and pairwise nonproportional nonzero $\mathbf{c}_r$; it recovers block subspaces, not individual CP columns.

\begin{algorithm}[htbp]
\caption{Vandermonde-structured  BTD}
\label{alg:exp_btd}
\begin{algorithmic}[1]
\Require Tensor \(\mathcal{X} \in \mathbb{C}^{I \times J \times K}\), number of blocks \(R\), block ranks \(\{L_r\}_{r=1}^R\), Hankel parameters \(I_1,I_2,J_1,J_2\).
\State Construct Hankelized tensor \(\mathcal{H} \in \mathbb{C}^{I_1J_1 \times I_2J_2 \times K}\) from \(\mathcal{X}\).
\State Estimate $\hat{\mathbf{C}}$ by algebraic block recovery or a BTD fit to $\mathcal{H}$.
\State Compute \(\hat{\mathbf{F}} = \mathbf{X}_{(3)}^T (\hat{\mathbf{C}}^\dagger)^T\).
\For{$r = 1,\ldots,R$}
    \State \(\mathbf{E}_r \leftarrow \text{reshape}(\hat{\mathbf{f}}_r)\).
    \State Compute truncated SVD: \(\mathbf{E}_r = \mathbf{U} \mathbf{\Sigma} \mathbf{V}^H\) with rank \(L_r\).
    \State Absorb \(\mathbf{\Sigma}\) into \(\mathbf{U}\) and \(\mathbf{V}\) (or work with \(\mathbf{U}\mathbf{\Sigma}^{1/2}\) and \(\mathbf{V}\mathbf{\Sigma}^{1/2}\)).
    \State Form \(\mathbf{Y}_1 = \underline{\mathbf{U}}^\dagger \overline{\mathbf{U}}\), \(\mathbf{Y}_2 = \overline{\mathbf{V}}^H (\underline{\mathbf{V}}^H)^{\dagger}\).
    \State Build tensor \(\mathcal{J} \in \mathbb{C}^{L_r \times L_r \times 3}\) with slices \(\mathbf{Y}_1, \mathbf{Y}_2, \mathbf{I}_{L_r}\).
    \State Perform CPD on \(\mathcal{J}\); normalize each third-mode factor column by its third entry to obtain paired generators $\{(z^{(A)}_{r,l},z^{(B)}_{r,l})\}_{l=1}^{L_r}$.
    \State Construct \(\hat{\mathbf{A}}_r\) and \(\hat{\mathbf{B}}_r\) from $z^{(A)}_{r,l}$ and $z^{(B)}_{r,l}$, respectively.
\EndFor
\Ensure Factor matrices \(\hat{\mathbf{A}}_r\), \(\hat{\mathbf{B}}_r\), and \(\hat{\mathbf{c}}_r\) for \(r=1,\ldots,R\).
\end{algorithmic}
\end{algorithm}

With $\hat{\mathbf{C}}$ of full column rank (requiring $K\geq R$), recover the original blocks through
\begin{equation}
\hat{\mathbf{F}}=\mathbf{X}_{(3)}^T(\hat{\mathbf{C}}^\dagger)^T,
\qquad \mathbf{E}_r=\operatorname{reshape}(\hat{\mathbf{f}}_r,I,J).
\end{equation}
Each block has the form $\mathbf{E}_r=\mathbf{A}_r\operatorname{diag}(\mathbf{s}_r)\mathbf{B}_r^T$. Compute its rank-$L_r$ SVD $\mathbf{E}_r\approx\mathbf{U}_0\mathbf{\Sigma}\mathbf{V}_0^H$ and set $\mathbf{U}=\mathbf{U}_0\mathbf{\Sigma}^{1/2}$, $\mathbf{V}=\mathbf{V}_0\mathbf{\Sigma}^{1/2}$. An overline removes the first row and an underline removes the last row. The joint EVD uses
\begin{equation}
\mathbf{Y}_1=\underline{\mathbf{U}}^\dagger\overline{\mathbf{U}},\qquad
\mathbf{Y}_2=\overline{\mathbf{V}}^H(\underline{\mathbf{V}}^H)^\dagger.
\end{equation}
This step requires the row-truncated factors to have full column rank, hence $\min(I,J)\geq L_r+1$.
Both \(\mathbf{Y}_1\) and \(\mathbf{Y}_2\) share the same eigenvectors; their paired eigenvalues are the generators of \(\mathbf{A}_r\) and \(\mathbf{B}_r\), respectively. To solve this joint eigenvalue problem robustly, we form a third-order tensor \(\mathcal{J} \in \mathbb{C}^{L_r \times L_r \times 3}\) with slices
\begin{equation}
\mathcal{J}_{:,:,1} = \mathbf{Y}_1,\quad
\mathcal{J}_{:,:,2} = \mathbf{Y}_2,\quad
\mathcal{J}_{:,:,3} = \mathbf{I}_{L_r}.
\end{equation}
The rank-$L_r$ CPD of $\mathcal{J}$ has third-mode columns proportional to $[z^{(A)}_{r,l},z^{(B)}_{r,l},1]^T$. Dividing each column by its third entry recovers the paired generators, from which \(\hat{\mathbf{A}}_r\) and \(\hat{\mathbf{B}}_r\) are reconstructed. For full reconstruction, estimate the path coefficients by least squares after fixing the source-vector scales.

\subsection{Numerical Results for Channel Estimation and Sensing}
\label{subsec:numerical_mimo_ofdm}

Combining several representative settings discussed in Section~\ref{application}, we consider integrated channel estimation and sensing in a near-field multi-user MIMO-OFDM system with hybrid analog--digital combining. Here, sensing refers to user localization from the geometric information embedded in uplink pilots. The same tensor observations are used to reconstruct the communication channels under line-of-sight (LoS) and non-line-of-sight (NLoS) propagation and, in the LoS case, estimate user positions. This example thus brings together near-field propagation, hybrid beamforming, multi-user scenario, and sensing within a common tensor framework.

Let $\mathbf{Q}=[\mathbf{q}_1,\ldots,\mathbf{q}_M]\in\mathbb{C}^{N_{\mathrm{BS}}\times M}$ denote the analog combining matrix, and let $\mathbf{s}_p=[s_p[1],\ldots,s_p[T]]^T$ denote the pilot sequence of user $p$, repeated across the training subcarriers. Under the frequency-independent array-response approximation, define the delay and compressed spatial factors of its $i$-th path as
\begin{align}
\mathbf{g}_{p,i}
&=\bigl[e^{-j2\pi f_1\tau_{p,i}},\ldots,e^{-j2\pi f_{K_t}\tau_{p,i}}\bigr]^T,
\label{eq:numerical_delay_factor}\\
\mathbf{a}_{p,i}
&=\alpha_{p,i}\mathbf{Q}^H\mathbf{a}_{R}(\theta_{p,i},r_{p,i}),
\label{eq:numerical_spatial_factor}
\end{align}
where $\mathbf{a}_{R}(\theta,r)$ is the spherical-wave steering vector introduced in Section~\ref{sssec:ce_nf}, and $r_{p,i}$ is the distance from the array reference point to the user or scatterer associated with that path. Stacking the observations over frequency, RF chains, and pilot symbols gives
\begin{equation}
\boldsymbol{\mathcal{Y}}=
\sum_{p=1}^{P}\sum_{i=1}^{L_p}
\mathbf{g}_{p,i}\circ\mathbf{a}_{p,i}\circ\mathbf{s}_p
+\boldsymbol{\mathcal{N}}
\in\mathbb{C}^{K_t\times M\times T}.
\label{eq:numerical_received_tensor}
\end{equation}
Each path thus contributes a rank-one tensor coupling its delay response, beamformed near-field response, and user pilot. The communication task is to recover the channel vectors $\{\mathbf{h}_{k,p}\}$ from these compressed observations. In the considered parametric approach, this is accomplished by estimating the path parameters and reconstructing
\begin{equation}
\hat{\mathbf{h}}_{k,p}=
\sum_{i=1}^{L_p}\hat{\alpha}_{p,i}
e^{-j2\pi f_k\hat{\tau}_{p,i}}
\mathbf{a}_{R}(\hat{\theta}_{p,i},\hat{r}_{p,i}).
\label{eq:numerical_channel_reconstruction}
\end{equation}

In the LoS case, $L_p=1$ for every user, so \eqref{eq:numerical_received_tensor} reduces to a $P$-term CPD. Its three factor matrices encode the user delays, spatial responses, and distinct pilot sequences, respectively. If the delay and spatial factors both have full column rank $P$, pairwise linearly independent pilot sequences suffice to satisfy Kruskal's condition in \eqref{cpdunik}, even when $T<P$. This explains why the tensor formulation can separate users without requiring mutually orthogonal pilots. For sensing, the recovered angle and distance determine the user position relative to the array reference point as
\begin{equation}
\hat{\boldsymbol{\ell}}_p=
\hat{r}_p[\cos\hat{\theta}_p,\sin\hat{\theta}_p]^T.
\label{eq:numerical_user_localization}
\end{equation}
With synchronized transmission and reception, the direct-path relation $r_p=c\tau_p$ further allows range to be obtained from delay. The Vandermonde delay factor therefore supports both range estimation for localization and a reduction of the spatial parameter search from two dimensions to one.

\begin{table}[t]
\centering
\caption{Main Simulation Parameters}
\label{tab:near_field_simulation}
\small
\begin{tabular}{lcc}
\toprule
Parameter & LoS & NLoS \\
\midrule
Carrier frequency $f_c$ & $100$ GHz & $30$ GHz \\
Bandwidth $B$ & $0.1$ GHz & $0.1$ GHz \\
Training subcarriers $K_t$ & $64$ & $64$ \\
BS antennas $N_{\mathrm{BS}}$ & $256$ & $128$ \\
RF chains $M$ & $32$ & $64$ \\
Users $P$ & $8$ & $8$ \\
Pilot length $T$ & $4$ & $4$ \\
Distance range & $[20,80]$ m & $[20,80]$ m \\
Angle range & $[-60^{\circ},60^{\circ}]$ & $[-60^{\circ},60^{\circ}]$ \\
\bottomrule
\end{tabular}
\vspace{-10pt}
\end{table}

\begin{figure*}[t]
\centering
\includegraphics[width=7in]{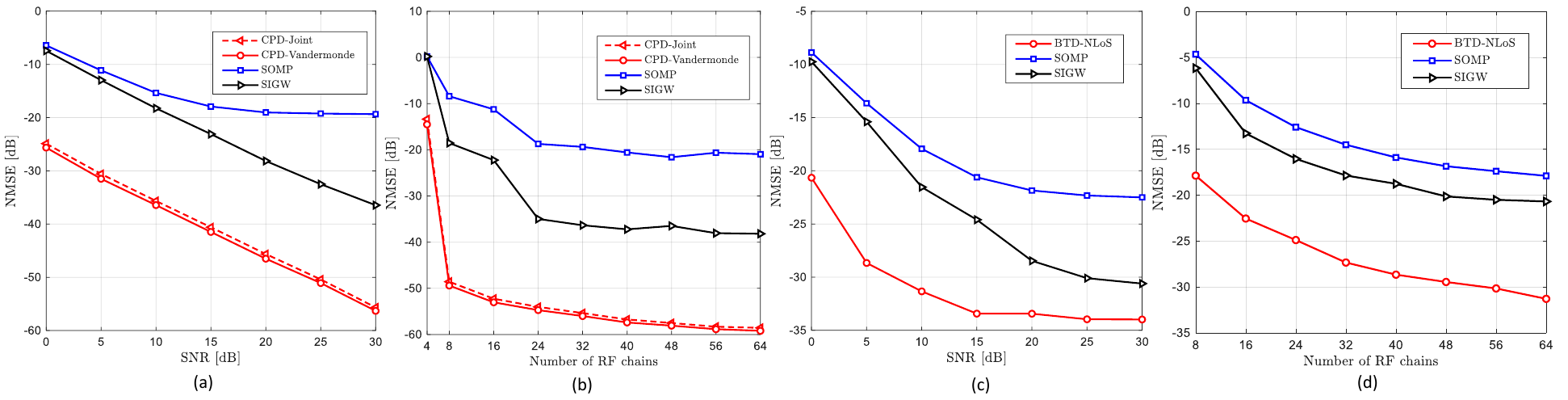}
\caption{Normalized mean square error (NMSE) performance of near-field multi-user MIMO-OFDM channel estimation: (a) LoS, versus signal-to-noise ratio (SNR) with $T=4$ and $M=32$; (b) LoS, versus the number of RF chains $M$ with $T=4$ and SNR $=30$ dB; (c) NLoS, versus SNR with $T=4$ and $M=64$; (d) NLoS, versus $M$ with $T=4$ and SNR $=10$ dB. The remaining parameters are listed in Table~\ref{tab:near_field_simulation}.}\label{figsimulation}
\vspace{-8pt}
\end{figure*}

In the NLoS case, paths belonging to the same user share $\mathbf{s}_p$, producing repeated columns in the pilot factor of a path-wise CPD. Consequently, arbitrary nonsingular transformations of the paired delay and spatial factors within that user preserve its contribution, preventing unique recovery of the individual paths by unconstrained CPD. Grouping these paths instead yields
\begin{equation}
\boldsymbol{\mathcal{Y}}=
\sum_{p=1}^{P}(\mathbf{G}_p\mathbf{A}_p^T)\circ\mathbf{s}_p
+\boldsymbol{\mathcal{N}}\in\mathbb{C}^{K_t\times M\times T},
\label{eq:numerical_btd}
\end{equation}
where $\mathbf{G}_p=[\mathbf{g}_{p,1},\ldots,\mathbf{g}_{p,L_p}]$ and $\mathbf{A}_p=[\mathbf{a}_{p,1},\ldots,\mathbf{a}_{p,L_p}]$. When both have full column rank $L_p$, each user contributes a rank-$(L_p,L_p,1)$ block. BTD therefore targets user-specific multipath blocks; separating their internal paths further requires physical structure to resolve the remaining transformation ambiguity. For uniformly spaced subcarriers, the columns of $\mathbf{G}_p$ are scaled Vandermonde vectors, enabling delay recovery to be separated from spatial parameter estimation.

The main parameters are listed in Table~\ref{tab:near_field_simulation}, using the notation of Section~\ref{sssec:ce_mu}. The BS serves $P=8$ single-antenna users with non-orthogonal pilots of length $T=4$. In the NLoS case, the direct path is blocked and each user has one or two reflected paths. Fig.~\ref{figsimulation} evaluates the channel estimation component of this integrated framework using the normalized mean square error (NMSE), i.e.,
\begin{equation}
\mathrm{NMSE} =
\frac{\displaystyle\sum_{k=1}^{K_t}\sum_{p=1}^{P}
\|\mathbf{h}_{k,p}-\hat{\mathbf{h}}_{k,p}\|_2^2}
{\displaystyle\sum_{k=1}^{K_t}\sum_{p=1}^{P}
\|\mathbf{h}_{k,p}\|_2^2},
\label{eq:numerical_nmse}
\end{equation}
where $\mathbf{h}_{k,p}$ and $\hat{\mathbf{h}}_{k,p}$ are the true and estimated channel vectors of user $p$ on subcarrier $k$, respectively. The results are expressed as $10\log_{10}(\mathrm{NMSE})$. The SNR is defined as $\|\boldsymbol{\mathcal{Y}}-\boldsymbol{\mathcal{N}}\|_F^2/\|\boldsymbol{\mathcal{N}}\|_F^2$, where $\boldsymbol{\mathcal{N}}$ denotes the noise tensor.

Two CPD-based parameter extraction strategies are compared in the LoS case. After CPD-ALS, \emph{CPD-Joint} estimates the angle and distance jointly from the recovered spatial factor using a two-dimensional search. In contrast, \emph{CPD-Vandermonde} first estimates the delay from the Vandermonde factor, obtains the distance as $\hat{r}_p=c\hat{\tau}_p$, and then performs a one-dimensional angle search. For NLoS propagation, the \emph{BTD-NLoS} method recovers user-specific multipath blocks as in \eqref{eq:numerical_btd}. The channel estimation baselines are simultaneous orthogonal matching pursuit (SOMP) and simultaneous iterative gridless weighted (SIGW) \cite{cui2022channel}. Both formulate channel estimation as a multiple-measurement-vector sparse recovery problem using a near-field polar-domain dictionary. SOMP selects angle--distance grid points, whereas SIGW refines the parameters off the grid to alleviate discretization errors.

In the LoS case, Fig.~\ref{figsimulation}(a) shows that both CPD-based methods substantially outperform SOMP and SIGW over the tested SNR range. At an SNR of $30$ dB, their NMSE reaches approximately $-56$ dB, compared with $-20$ dB for SOMP and $-36$ dB for SIGW. While SOMP exhibits an error floor, the CPD-based methods continue to improve by exploiting the coupled space--frequency--pilot structure. CPD-Vandermonde offers a modest further gain by obtaining distance from delay, reducing reliance on the weak range sensitivity of near-field steering vectors. In Fig.~\ref{figsimulation}(b), increasing $M$ from $4$ to $8$ sharply reduces the CPD-based NMSE to approximately $-49$ dB, using only $8$ RF chains for $256$ BS antennas. Further increasing $M$ reduces the NMSE toward $-60$ dB, demonstrating accurate estimation under substantial spatial compression. For NLoS propagation, Fig.~\ref{figsimulation}(c) shows that BTD-NLoS markedly outperforms SOMP and has a clear advantage over SIGW at low SNR. Its NMSE decreases rapidly but approaches an error floor near $-34$ dB when the SNR exceeds approximately $15$ dB. This floor is attributed in \cite{wang2026integrated} to numerical ill-conditioning during refinement. SIGW continues to improve at high SNR, narrowing the performance gap, while SOMP saturates at a higher error level. In Fig.~\ref{figsimulation}(d), with $T=4$ and an SNR of $10$ dB, increasing $M$ from $8$ to $64$ reduces the BTD-NLoS NMSE by approximately $14$ dB. BTD-NLoS remains more accurate than both baselines, illustrating the benefit of additional spatial observations for multipath recovery. These results demonstrate accurate channel estimation with fewer pilot symbols than users; the recovered LoS parameters also enable user localization.

\subsection{Software Tools and Libraries}
For classic decomposition formats and methods, several toolkits are available that allow for rapid implementation of tensor decompositions or serve as valuable resources for further learning. For learning purposes, we recommend implementing these algorithms from scratch in MATLAB or Python. Some of the most popular toolkits currently available are:

\subsubsection{MATLAB Ecosystem}
\begin{itemize}
    \item \emph{Tensor Toolbox} \cite{tensortoolbox}: Provides comprehensive support for tensor decompositions, including CPD with methods such as ALS, weighted optimization for missing data, Poisson factorization, and generalized CPD; TKD via HOSVD and HOOI; and tensor eigen-problem solvers.
\item \emph{Tensorlab} \cite{tensorlab3.0,tensorlabplus,hendrikx2023tensorlabplus}: Provides basic as well as advanced numerical optimization-based algorithms for a variety of decompositions, including CPD, TKD, BTD and low multilinear rank approximation. Version 2.0 introduced a domain-specific language that allowed users to easily impose coupling between decompositions and/or very general types of constraints. Moreover, support for dense, sparse, and incomplete tensors was added. Tensorlab 3.0 added various numerical mechanisms (randomization, sampling, exploitation of compact tensor formats) for scaling up to larger problem sizes and it provided a framework for the exploitation of Hankel and other types of structures.
\end{itemize}

\subsubsection{Python Ecosystem}
\begin{itemize}
    \item \emph{TensorLy} \cite{TensorLy}: A general-purpose tensor computation library in Python. It features a user-friendly application programming interface (API) with backends supporting NumPy, PyTorch, TensorFlow, and others. It implements CPD, TKD, TTD, PCA, and their non-negative variants. Additionally, using the deep learning backends, it is easy to combine tensor methods with deep learning.
    \item \emph{Scikit-tensor} \cite{scikit-tensor}: An earlier Python module for multilinear algebra and tensor factorizations. It supports basic tensor operations such as folding/unfolding, tensor-matrix and tensor-vector products, as well as CPD, TKD, and relational scaling (RESCAL).
    \item \emph{pyTensorlab} \cite{pytensorlab}: Provides a variety of algorithms for computing CPD, TKD and TTD for dense, sparse, incomplete or structured tensors, as well as various auxiliary functions such as tensorization techniques and visualization tools.
\end{itemize}

\section{Conclusion}\label{conclusion}
This paper has presented a systematic exposition of tensor fundamentals, five major decomposition models, and their applications in MIMO-OFDM systems. Practical algorithms and software tools are provided, together with a representative numerical example of integrated near-field multi-user channel estimation and sensing. The central message is that tensor methods preserve the natural multidimensional structure of wireless signals across space, frequency, time, and their sub-dimensions (e.g., transmit/receive, vertical/horizontal, dual-polarization). By preserving intrinsic couplings among these dimensions, tensor-based methods achieve parameter identifiability with demonstrated applications in channel modeling, parameter estimation, channel denoising and prediction, precoding compression, and ISAC. 

Several practical challenges warrant further investigation. First, reliable estimation of unknown tensor ranks and path numbers is needed to balance model complexity and estimation accuracy. Second, robust algorithms should address model mismatch as well as numerical ill-conditioning. The latter can arise from highly correlated propagation paths and impair parameter recovery even under a correct and theoretically identifiable model. Third, practical implementations must balance estimation accuracy with computational and memory costs through efficient initialization, adaptive stopping, and hardware-aware or distributed computation.  

We hope this paper provides a solid foundation for researchers and engineers to advance tensor-based signal processing in next-generation wireless communications.

\begin{appendices}

\end{appendices}

\bibliography{main}
\bibliographystyle{IEEEtran}

\end{document}